\documentclass[11pt,a4paper]{article}
\usepackage[margin=2.4cm]{geometry}
\usepackage[T1]{fontenc}
\usepackage{amsmath,amssymb,booktabs,array}
\usepackage{graphicx}
\usepackage{xcolor}
\usepackage{microtype}
\usepackage[round,authoryear]{natbib}
\usepackage[colorlinks=true,linkcolor=blue!50!black,citecolor=blue!50!black]{hyperref}

\newcommand{\E}{\mathbb E}
\newcommand{\Fhat}{\hat F}

\newcommand{\Preg}{\textsf{P}}
\newcommand{\Desc}{\textsf{D}}
\newcommand{\Post}{\textsf{H}}
\newcommand{\dd}{\hat D}
\title{Model-free barrier hedges under daily execution and finite strikes}
\author{Wanyu Zhang\thanks{Imperial College London. Email: \texttt{zwy314159@gmail.com}.}}
\date{Working draft, \today}

\begin{document}
\maketitle

\begin{abstract}
Model-free bounds price a barrier event from quoted vanilla options alone, but a listed chain quotes
finitely many strikes, and on daily data a hedge trades once a day. This paper measures that cost on twelve Chinese
exchange-traded option chains, with every confirmatory comparison frozen before it ran. The executed
one-touch superhedge loses nothing on the median touched episode and about a fifth of its premium in
the tail, whose timing part is no larger than daily execution of a continuous model produces.
Charged the same premium, a Black--Scholes delta hedge cannot be told apart from it; charged its
own, lower, model price it has the thicker tail, and that advantage does not survive a benchmark
that prices the skew. On the finite-strike double-no-touch bounds the grid premise holds on most
cells, and the two upper bounds nest on every repaired chain but not on raw settlement chains.
\end{abstract}



\section{Introduction}
\label{sec:intro}

A model-free bound on a barrier payoff is the cost of the cheapest portfolio of listed vanilla
options that dominates the payoff on every path, with a trade in the underlying at the barrier. With
a continuum of strikes it is a Skorokhod embedding problem, sharp once the call curve fixes the
terminal law \citep{Hobson2011PP, Obloj2004survey}. On a listed chain it identifies much less, and
what that costs is disputed. \citet{CoxObloj2011DNT} call their double-no-touch bounds ``typically \dots\ too wide to be
of any use for pricing'', for example in foreign exchange. \citet{Chen2026empirical} measure realized hedging
gaps on seven S\&P~500 names, find them close to a Heston or local-volatility hedge, and read that
as contrary to the intuition that model-free hedges are overly conservative. Neither measured a
barrier hedge on realized paths.

Two features shape what a bound delivers here, and both are measurable. Finitely many
strikes identify $\mu$ only up to a convex set, so every bound splits into a \emph{sharp} value,
computed at one marginal consistent with the quotes, and a \emph{conservative} value valid for all
of them. And this paper's data are daily, so the dynamic trade a bound prescribes is made once a day
on the paths the market actually produced, against the classical Black--Scholes benchmark charged the
same premium.

This paper measures what those two facts cost, on twelve Chinese exchange-traded option chains,
through three questions. \emph{Execution:} what does a model-free barrier superhedge lose when it is
executed on realized daily
paths, and how does it compare with a classical hedge on the same paths? \emph{Premises:} on what share
of a real chain do the hypotheses of the finite-strike theorems hold, and why do they fail?
\emph{Width:} where a bound is conservative, is the width the failure to recover the marginal, or
uncertainty that remains once a marginal is fixed? Each answer is a measured rate or distribution on
the twelve chains, tagged by the design that produced it.

Barrier exposure in China is carried, for example, in over-the-counter autocallable notes on the CSI~500 and
CSI~1000 indices, with knock-in and knock-out barriers (``snowball'' products), while the exchanges
list no barrier option at all. A desk that hedges or reserves against those payoffs has only listed
vanilla options to work with, and a model-free price is then the one price of the barrier event that
does not depend on a model for the underlying. We cannot size that exposure from public data. Our
barriers ($0.90$--$1.10$ of the forward, expiries of a few months) are nearer the money and shorter-dated
than a typical note, so the numbers below do not carry over to such notes, although the procedure does.

\paragraph{Main result.}
At settlement prices, the finite-strike model-free one-touch superhedge executed on realized daily
paths has a median shortfall of zero and a 90th percentile of $0.192$ of the premium, pooled over the
twelve chains, against the $10\%$ the frozen tail criterion allowed. On the nine chains held out until the
benchmark comparison was run, a Black--Scholes (BS) daily delta hedge \citep{BlackScholes1973} charged
the same premium cannot be told apart from it in the tail, although the point estimate leans towards
the delta hedge. Charged its own, lower, model price, the delta hedge has the thicker tail. That second
difference depends on how the benchmark prices the skew. A post hoc delta hedge priced at the
barrier-strike implied volatility makes it inconclusive. At equal premium that hedge's tail is
lower than the model-free one by a point estimate of $0.037$. Its $90\%$ interval excludes zero, but no $95\%$
interval was computed, so the five-state rule cannot call the difference nonzero. Table~\ref{tab:glance} answers the three questions, with the label of each
reading; the intervals are in Sections~\ref{sec:r1}--\ref{sec:r3}.

\begin{table}[t]
\centering
\footnotesize
\caption{Results at a glance. Labels: \Preg\ pre-registered confirmatory, \Desc\ pre-registered
descriptive, \Post\ post hoc (Section~\ref{sec:data}); ``\Post/\Desc'' is a post hoc point estimate
with a pre-registered descriptive interval. ES10 is the mean of the worst tenth of shortfalls \citep{AcerbiTasche2002}, in
payoff units.}
\label{tab:glance}
\setlength{\tabcolsep}{3pt}
\begin{tabular}{@{}>{\raggedright\arraybackslash}p{4.6cm}>{\raggedright\arraybackslash}p{8.6cm}>{\raggedright\arraybackslash}p{1.3cm}l@{}}
\toprule
question & answer & label & \S \\
\midrule
\emph{Execution.} What does the one-touch superhedge lose on realized daily paths? &
  Median zero; p90 $0.192$ of the premium at settlement prices, above the frozen $10\%$ ($0.181$ with
  the cheapest hedge); $0.261$ when
  each leg pays its venue's 75th-percentile close-minus-settlement difference &
  \Post/\Desc; \Post; \Desc & \ref{sec:r1}, \ref{sec:r1exec} \\
Is its tail thinner than a delta hedge's at equal premium? &
  Inconclusive: ES10 difference $-0.025$ (studentized $90\%$ CI $-0.049$ to $0.002$), leaning towards
  the delta hedge &
  \Preg & \ref{sec:r1bench} \\
\ldots\ at the delta hedge's own model price? &
  Yes, by $0.037$ ($0.012$ to $0.065$); the model-free bound is a median $14.4\%$ higher; a
  smile-consistent delta hedge makes this inconclusive &
  \Preg; \Desc; \Post & \ref{sec:r1bench} \\
Is the timing tail larger than what daily execution of a continuous model produces? &
  No: below the GBM null and inside the Merton null, for ETF and index chains &
  \Preg & \ref{sec:r1tail} \\
\midrule
\emph{Premises.} Does the grid premise (A) of the double-no-touch bounds hold? &
  On $72.9\%$ of cells ($36.7$--$91.0\%$ by chain); it fails where a barrier is within two strikes of a
  chain end or too few strikes lie between the barriers &
  \Post/\Desc & \ref{sec:r2} \\
Do the two finite-strike routes to the double-no-touch upper bound nest? &
  Yes on every repaired chain, as weak duality requires; on raw settlement chains on $54.3\%$ of
  cells, with the failure ordered by how much repair the chain needs &
  \Preg\ (order) & \ref{sec:r2} \\
\midrule
\emph{Width.} Where is the upper bound on ``upper touched, lower not'' conservative? &
  In one case of the theorem ($5.75\%$ of cells), where on $87\%$ of those cells it measures the extrapolation of the marginal
  beyond the last listed strike &
  \Desc & \ref{sec:r3} \\
Does fixing a marginal narrow the double-touch interval? &
  Barely: the sharp width is a median $98.3\%$ of the
  conservative one for a positive-density marginal and $100\%$ for the atomic one; mostly a statement about the upper bound &
  \Post & \ref{sec:r3} \\
\bottomrule

\end{tabular}
\end{table}

\paragraph{Contributions.}
\emph{(1) A model-free barrier hedge executed on listed data, against a benchmark.} We are not aware of
an earlier measurement of a barrier-triggered model-free superhedge executed on listed data (S2.1). Its
tail splits into an execution-timing term, which dominates on the ETF chains and on the index downside,
and a spot--forward basis on the index upside whose sign a deterministic cost of carry predicts. Against
a delta hedge it has no detectably thinner tail at equal premium; its advantage at the delta hedge's model price
goes with the higher premium it charges and does not survive a smile-consistent benchmark (post
hoc).

\emph{(2) The domain of a finite-strike theorem, and the arbitrage content of settlement chains.}

Assumption~(A) of the finite-strike double-no-touch (DNT) bounds of \citet{CoxObloj2011DNT} holds on
$72.9\%$ of cells. It fails when a barrier sits within two strikes of a chain end or too few strikes lie
between the barriers. On 510050, the one chain with substantial data before 2020 ($97.7\%$ of the early
cells), the rate rises from $23.6\%$ to $51.3\%$, consistent with a widening listed range. On chains
repaired to no arbitrage the closed-form and the linear-programming upper bounds nest, as weak duality
requires; on raw settlement chains they nest on only $54.3\%$ of cells, and the failure grows with how much repair the chain needs (rank
correlation $0.864$, pre-registered).

\emph{(3) Where the conservatism lives.}
 For the event ``upper barrier touched, lower barrier not''
the conservative upper bound equals the sharp one on $94.25\%$ of cells, by construction in two of the
theorem's three cases (in one of them provided the relevant quantile lands on a listed strike). The
remaining gap mostly measures how the marginal is extrapolated beyond the last listed strike, and the
lower-bound gap is only an upper bound on the price of not identifying the marginal.

\paragraph{Design.}
Every verdict in this paper reads a difference against a threshold through two intervals, a $90\%$ one and
a $95\%$ one. It is called \emph{inconclusive} when the two disagree: the $90\%$ interval is too wide
to sit inside the threshold while the $95\%$ one still contains zero, so a point estimate leaning one way is
not read as a result (Section~\ref{sec:data}). Each pre-registered comparison froze its sample, statistic, threshold and verdict rule, in a document
carrying a timestamp and a SHA-256 digest, before its confirmatory run. A freeze protects a verdict from
tuning. It cannot make data unseen, which is why only five of the ten experiments could carry confirmatory
verdicts (four do, after the effective-cluster rule) and why the benchmark comparison was run on nine
chains that had not been inspected. Readings
are labeled pre-registered confirmatory (\Preg), pre-registered descriptive (\Desc) or post hoc
(\Post), and intervals are clustered on the calendar expiry month; Section~\ref{sec:data} gives the
rules and how the post hoc readings were specified and registered.

\paragraph{Related literature.}
The theory is the Skorokhod-embedding and martingale-optimal-transport line: \citet{Hobson2011PP} and
\citet{BrownHobsonRogers2001} for the one-touch bound, \citet{CoxObloj2011DNT} for the finite-strike
double no-touch, \citet{CoxObloj2011DT} and \citet{CoxObloj2015SPA} for the joint law of the maximum
and minimum, and \citet{BHP2013}, \citet{DolinskySoner2014} and \citet{GalichonHLTouzi2014} for the
duality that underlies it: discrete-time in the first, and continuous-time with
Lipschitz or uniformly continuous payoffs in the other two, so the indicator payoffs here fall outside
their continuity assumptions. We use the duality results
for orientation only; the bounds we compute come from the explicit embedding constructions, which give
closed forms at finitely many strikes and take the chain as given. Assumption~(A) is stated on the strike
grid, the price conditions on the quoted calls, and absence of arbitrage is posited; on a settlement-price
chain that absence fails at a rate we can count.
The Shanghai settlement rule checks monotonicity across strikes but not convexity
(Section~\ref{sec:data}), which leaves room for butterfly violations. On the one chain where we compared
closing and settlement prices, closing prices carry static-arbitrage violations too (Section~\ref{sec:r2}).

Empirical work on barrier hedges has either simulated the market or tested static and
parameter-robust hedges on real data: \citet{Engelmann2006static} and
\citet{MaruhnNalholmFengler2011}, respectively, on DAX data, and \citet{OblojUlmer2012} for digital double-barrier
options in a simulated market calibrated to one day's foreign-exchange surface. A simulated market can
rank hedges, but it cannot say what finitely many listed strikes and settlement prices do to a bound.
Model-free bounds themselves have been computed on real data by \citet{Chen2026empirical}, who study
two-date payoffs on seven large S\&P~500 names with bid--ask quotes and describe their exercise as
``the first systematic empirical analysis of the conservativeness of model-free price bounds
themselves''; by \citet{LutkebohmertSester2019} with variance information and by
\citet{Sester2023intermediate} with an intermediate marginal; by \citet{CoxGrass2023} for variance options; and in single-day
examples by \citet{GuyonMenegauxNutz2017} and \citet{BHP2013}. \citet{DavisOblojRaval2014} and
\citet{Zhuang2026crash} compute finite-strike linear-programming bounds over all consistent marginals,
for payoffs that are not path events. Chen et al.\ execute semi-static superhedges along realized paths,
but their dynamic trades fall on expiry dates only, which keeps them away from what a barrier
raises: what the hedge loses when it must trade on the day a path first reaches a level. That trigger
separates this paper. To our knowledge no earlier study, on listed data, computes a
finite-strike model-free bound on a running-extremum touching event or executes a barrier-triggered model-free hedge.
The claim rests on an English-language search and a Chinese-language web search, the latter judged
from titles and abstracts only (S2.1). For the general question of how conservative
model-free bounds are on real data, this is not the first study.

\paragraph{Layout.}
Section~\ref{sec:notation} fixes the objects and units, Section~\ref{sec:theory} the four results
used and their premises, and Section~\ref{sec:data} the data, design and inference.
Sections~\ref{sec:r1}--\ref{sec:r3} report the one-touch superhedge on realized paths, the
finite-strike double no-touch, and the location of conservatism; Section~\ref{sec:rob} covers
robustness and limitations, and Section~\ref{sec:concl} concludes. Proofs are in
Appendix~\ref{app:proofs}. The supplementary material is cited as S1--S12.

\section{Setting: chains, carry, events and hedges}
\label{sec:notation}

\paragraph{Units, normalization and the cost of carry.}
A \emph{pricing day} $t$ is a trading day on which an option chain is quoted, and an \emph{expiry
month} has an expiry date $T$. A \emph{unit} is a pricing-day/expiry pair that passes the screen of
Section~\ref{sec:data} and expires before the panel ends; its path is the underlying's daily open,
high, low and close on $t+1,\dots,T$. For each unit we estimate the discount factor $\dd$ and the
forward $\Fhat$ from put--call parity across the month's strikes, taking the median pairwise slope for
$\dd$ and the median intercept for $\dd\Fhat$. Prices are exchange settlement prices, and a contract
enters only if it traded. We work in units of the pricing day's forward: strikes $k=K/\Fhat$, calls
$c(k)=C(K)/(\dd\Fhat)$, the forward-normalized underlying $Y_s=F_s(T)/\Fhat$ with $Y_0=1$, and the
spot $X_s=S_s/\Fhat$, with $x_0=X_0$. A barrier quoted as a number $b$ is the currency level
$B=b\Fhat$. The screen checks parity and the discount factor only; it imposes no monotonicity or
convexity on the call curve, although the theorems need a convex chain. How far a settlement chain is
from a convex one is measured in Section~\ref{sec:r2}.

The theory is written for an underlying that \emph{is} a forward price, while a listed market supplies
a spot; one standing assumption connects the two.

\begin{quote}
\textbf{Assumption (C) (deterministic carry).} The interest rate and the cost of carry are
deterministic, so that $F_s(T)=S_se^{c(T-s)}$ for a constant $c$ over the life of the unit.
\end{quote}

Under (C), $Y$ is a martingale under any consistent pricing measure and $X_s=Y_se^{-c(T-s)}$, and since
$c(k)$ is then a positive rescaling of the chain, the static no-arbitrage results we cite carry over
without change \citep{DavisHobson2007range}. One consequence runs through the paper. \emph{A constant
barrier on the spot is a moving barrier on the forward}: $X$ touches $b$ if and only if $Y$ touches
$b\,e^{c(T-s)}$. All processes are c\`adl\`ag, and each theorem's continuity assumption is stated with
it. An optimum may be \emph{attained} by one model or only \emph{approached} by a sequence of models;
we say which.

\paragraph{Chain-consistent marginals.}
Let $\mathcal K=\{0=k_0<k_1<\dots<k_N\}$ be the listed strikes, with $c(k_0)=1$. A probability measure
$\mu$ on $[0,\infty)$ is \emph{chain-consistent} if $\int y\,\mu(dy)=1$ and
$\int(y-k_i)^+\mu(dy)=c(k_i)$ for every listed $k_i$ \citep[(2.1)--(2.2)]{DavisHobson2007range}. We
write $\mathcal M(c)$ for the set of them, which is convex and, with finitely many strikes, far from a
singleton, and $C_\mu(k)=\int(y-k)^+\mu(dy)$ for the call function of $\mu$. A \emph{market model} is a
continuous martingale $Y$ on $[0,T]$ with $Y_0=1$ and $Y_T\sim\mu$ for some $\mu\in\mathcal M(c)$. A
chain is free of arbitrage in the sense of \citet[Thm.~3.1]{DavisHobson2007range} if $\mathcal
M(c)\neq\emptyset$ (\emph{DH no-arbitrage}); \emph{weak arbitrage} is a separate and weaker failure
that enters other theorems. Vertical-spread and butterfly conditions suffice for no static arbitrage on
an infinite strike grid when call prices vanish as the strike grows \citep{CarrMadan2005}; with finitely many strikes they are necessary, and sufficient only together with strict
monotonicity where the prices are positive \citep[Thm.~3.1]{DavisHobson2007range}, which is why the object we use is $\mathcal M(c)$. Where one marginal is needed we use
$\hat\mu$, the atomic measure implied by the convexified chain: interior atoms carry the changes of
slope, and the wing beyond the last listed strike is the last chord extended to the axis. The wing rule
is part of the object, because one case of the double-barrier theorem evaluates a call price above the
highest listed strike (Section~\ref{sec:r3}).

\paragraph{Events, cells and episodes.}
For a double barrier $\underline b<\bar b$ we use the three events of \citet[(36)--(38)]{CoxObloj2015SPA}
and the mirror of the second: $p$ (neither barrier touched), $q$ (the upper touched and the lower not,
with mirror $\tilde q$), and $r$ (both touched). With $\overline Y_T=\sup_{s\le T}Y_s$ and $\underline Y_T=\inf_{s\le T}Y_s$, the DNT
event is $\{\overline Y_T<\bar b,\ \underline Y_T>\underline b\}$ \citep{CoxObloj2011DNT}, a path
event strict at both barriers. One-touch barriers lie on $b\in\{1.01,1.02,1.03,1.05,1.08\}$ above the
forward and $b\in\{0.99,0.98,0.97,0.95,0.92\}$ below it; the double-barrier events use
$\underline b\in\{0.90,0.92,0.95\}$ and $\bar b\in\{1.05,1.08,1.10\}$, with $p$ on the three diagonal
pairs only. A \emph{cell} is a unit
together with a barrier or barrier pair, and an \emph{episode} is a cell whose window contains a
touch. It is \emph{closed} when the expiry price is observable, which for a CFFEX index option is the
cash-settlement price, recovered exactly from the settlement prices of that month's in-the-money
contracts.

\paragraph{The one-touch superhedge, and the units of shortfall.}
For an upper barrier the superhedge buys $\lambda=1/(B-K^*)$ calls at a listed strike $K^*<B$ and sells
$\lambda$ forwards at the touch, at no cost on entry. In forward units the bound and the premium are
\[
  \overline\pi_{\mathrm{fwd}}=\min_{k_i<b}\frac{c(k_i)}{b-k_i},
  \qquad
  \pi=\dd\Fhat\,\lambda\,c(k^*)=\dd\,\overline\pi_{\mathrm{fwd}},
\]
and the lower barrier mirrors this with puts. The payoff is one unit of cash at $T$. A shortfall can be
measured against either end of the trade, in \emph{premium units}, as a fraction of $\pi$, or in
\emph{payoff units}, as a $T$-time amount per unit of payoff. The choice is not innocent: premium
units describe a single hedge well, but they make two arms that charge different premiums
incomparable, because the same loss is a larger fraction of a smaller premium. Every comparison between
arms here is therefore in payoff units. Dividing by the premium compounded to $T$ instead of by $\pi$
would multiply every premium-unit reading by $\dd$, whose median over units is $0.996$.

\paragraph{What was executed.}
The bound above minimizes over every listed strike below the barrier, $k_0=0$ included (on a lower
barrier, cash plays that role), and so is never worth more than cash. The implementation departs from
it on both counts. It chooses $K^*$ among the positive listed strikes only and, although it records the
bound as $\min(\cdot,1)$, charges and hedges with the uncapped $\lambda c(k^*)$, so the recorded bound
and the premium charged disagree where the cap binds. On $10.0\%$ of touched episodes the selected hedge
costs more than cash, and on a further $1.0\%$ (upside) more than the zero-strike term $1/b$. Of the
$11.0\%$ so affected, $87\%$ lie at the two barriers nearest the forward on each side. We kept the registered readings
and recomputed every episode with the cheapest of three hedges, the $K^*$ hedge, the zero-strike hedge
and cash (\Post; S1.2). Section~\ref{sec:r1} reports both for the headline distribution, the two
held-out contrasts and the all-cell block; the other readings of Section~\ref{sec:r1} use the
registered hedge.

\paragraph{Double-barrier families and the conservative end.}
A double-barrier superhedge costs only its static leg, because its dynamic legs are forwards entered at
zero cost at a barrier. The family $\overline H^{II}$ sells $1/(K-\underline b)$ forwards, for a listed
$K>\underline b$, when the lower barrier is touched, and $\overline H^{III}$ buys $1/(\bar b-K)$
forwards, for a listed $K<\bar b$, when the upper barrier is touched \citep[eq.~(3.2) and the display
following it]{CoxObloj2011DNT}. Unlisted points need a convention. At a barrier or any other unlisted
strike, a term entering a \emph{minimum} over upper bounds is priced at the end of its feasible
interval that makes it largest, and a term entering a \emph{maximum} over lower bounds at the end that
makes it smallest. The other end would be unsafe, since it can place a nominal upper bound below a value an
explicit consistent model attains. We use the conservative end throughout, and the machine checks of
S3 test it against explicit models.

\paragraph{The linear program.}
Where the grid premise of the DNT theorem fails, the closed form has no domain, yet a tradable
super-replication price still exists. We compute it as a finite-strike linear program, in the spirit
of \citet{DavisOblojRaval2014} and \citet{Zhuang2026crash}: the cheapest portfolio of listed calls and
puts and forward legs entered at the barriers that dominates the payoff at the knots
$\{0\}\cup\mathcal K\cup\{\underline b,\bar b\}\cup\{1.5K_{\max}\}$, with an asymptotic-slope
constraint and a cap of $200$ contracts on each leg's signed position. The cap is a modeling choice,
and the bound depends on it. Without it the program is unbounded on $39\%$ of the cells of
510050, which then fall back to the trivial bound (S5.1). The indicator also jumps at the barriers, so dominance at the knots does not imply dominance on
every path. The program is therefore run
against the payoff's upper semicontinuous envelope, which lies above the payoff; its value, the
cheapest such portfolio, is an upper bound on the event's super-replication price, and dominance
between the knots is verified by dense sampling (S3).

\paragraph{Monitoring and execution (S11).}
Barriers are continuously monitored and daily executed: a touch is a day whose high or low
reaches the barrier, and the hedge's forward leg is executed at that day's settlement prices.
A touch is therefore never missed between closes, and daily data delay only the trade. Episodes whose
window is already through at the pricing day are screened out. The gap-day convention and both
screens, with the counts they remove, are in S11 and S1.

\section{What the theory guarantees, and under which premises}
\label{sec:theory}

The empirical sections lean on four results. For each we separate what the data must supply: a
strike-grid condition, price conditions, a path condition and a carry condition. Table~\ref{tab:t1} is
the map. Theorem and equation numbers are those of the published versions; the working papers number
them differently, and S10 gives the crosswalk.

\begin{table}[t]
\centering
\scriptsize
\caption{Theory map. ``Attained'' means a consistent model reaches the bound; ``approached'' that a
sequence does and no single model need; ``sharp given $\mu$'' that the value is exact for the stated
marginal.}
\label{tab:t1}
\setlength{\tabcolsep}{2.2pt}
\begin{tabular}{@{}>{\raggedright\arraybackslash}p{2.6cm}>{\raggedright\arraybackslash}p{3.3cm}>{\raggedright\arraybackslash}p{3.6cm}>{\raggedright\arraybackslash}p{2.9cm}>{\raggedright\arraybackslash}p{1.6cm}>{\raggedright\arraybackslash}p{1.5cm}@{}}
\toprule
Object & Source & Strike-grid and price premises & Path premise & Carry & Optimum \\
\midrule
One-touch $\sup_Q Q(\overline Y_T\ge b)$ &
  \citet[eq.~(2)]{Hobson2011PP}; \citet[Lemma~2.4, Cor.~2.6]{BrownHobsonRogers2001} &
  $\mathcal M(c)\neq\emptyset$; minimum over traded $k<b$ &
  right-continuous paths; the superhedge is pathwise; a jump across the barrier favors the hedger &
  zero ($b$ is a barrier on the forward) &
  attained \\
DNT lower bound &
  \citet[Thm.~4.6, eq.~(4.10)]{CoxObloj2011DNT} &
  (A); no weak arbitrage on the calls, nor on the calls with the DNT claim &
  survives a jump across either barrier (\S6, informal) &
  zero &
  attained \\
DNT upper bound &
  \citet[Thm.~4.8, eq.~(4.16)]{CoxObloj2011DNT} &
  (A); no weak arbitrage on the calls; no model-independent arbitrage on the calls, barrier digitals and
  DNT claim; barriers not listed; barrier digitals interval-valued, extremes (4.12)--(4.15) &
  no jump \emph{across} a barrier; with no path hypothesis it collapses to $T_1$ &
  zero; with carry the barrier moves &
  approached \\
Double touch $r$ &
  \citet[Prop.~2.1/2.3, Thm.~2.2/2.4]{CoxObloj2011DT} &
  sharp value for a positive-density $\mu$; lower bound needs barrier digitals &
  upper bound robust to a jump; lower degenerates to $0$ &
  zero (\S3.2: worst-case moving barrier) &
  sharp given $\mu$ \\
$q$, $\tilde q$ &
  \citet[Prop.~2.1/2.3, Thm.~2.2/2.4]{CoxObloj2015SPA} &
  pathwise inequalities at listed strikes; atoms allowed; barrier digitals and puts interval-valued &
  per event and direction (Table~\ref{tab:path}) &
  zero &
  sharp given $\mu$ \\
\bottomrule
\end{tabular}
\end{table}

\paragraph{Proposition 1 (weak duality).}
Work in forward units, that is, with every price divided by its discount factor to $T$. If a
portfolio of listed options and forwards costs $V_0$ and dominates a payoff $\Phi$ on every
continuous path, then $\E_Q[\Phi]\le V_0$ for every model $Q$ that prices the listed claims at the
observed prices, and hence $\sup\{\E_Q[\Phi]:Q\text{ consistent}\}\le V_0$. The proof
(Appendix~\ref{app:proofs}) needs neither strong duality nor an attained supremum. On a DH
no-arbitrage chain the closed-form bounds are suprema over consistent models and so cannot exceed any
tradable superhedge, in particular the linear-programming value; when the closed form's own superhedge
is a feasible point of the program, the two coincide (A.3). The nesting of the two routes on
repaired chains, and their coincidence wherever the closed form's own portfolio lies within the cap
(Section~\ref{sec:r2}), are therefore consequences of this proposition and serve as checks of the
computation.

\paragraph{Proposition 2 (one-touch).}
For a barrier $b>1$ and a chain with $\mathcal M(c)\neq\emptyset$,
\[
  \sup_{Q}Q\bigl(\overline Y_T\ge b\bigr)=\min_{k_i<b}\frac{c(k_i)}{b-k_i},
\]
the supremum running over market models and the minimum over the listed strikes below the barrier
together with $k_0=0$, whose term is $1/b<1$. The supremum is attained. The attaining model is the
Az\'ema--Yor embedding of a marginal whose call function interpolates the listed prices linearly
\citep{AzemaYor1979, Obloj2004survey}, and A.2 gives the proof for a finite chain. \citet{Hobson2011PP}
states the bound with the infimum over traded strikes, and \citet[Lemma~2.4, eq.~(2.2),
Cor.~2.6]{BrownHobsonRogers2001} give the pathwise inequality and the hedge for right-continuous paths,
with the finite-strike digital case in their \S5 \citep[Lemma~5.1, eq.~(5.1)]{BrownHobsonRogers2001}.
Because the superhedge is pathwise --- calls bought and held, the forward sold at the touch --- it needs
no martingale property, and a jump \emph{across} the barrier favors the superhedger. The hypothesis $b>1$
is a condition on the forward. When the carry is non-zero the spot can lie on either side of $b$,
which is how the episodes already through at the pricing day arise (Section~\ref{sec:notation}).

\paragraph{Proposition 3 (double no touch).}
Under Assumption~(A) below and no weak arbitrage on the listed calls, nor on the calls together with
the DNT claim, the quantity $\underline P$ of \citet[Thm.~4.6, eq.~(4.10)]{CoxObloj2011DNT} is a lower
bound on $\E_Q[\mathbf 1\{\overline Y_T<\bar b,\ \underline Y_T>\underline b\}]$ over consistent models,
attained by an explicit model. Under (A), no weak arbitrage on the listed calls and no
model-independent arbitrage on the calls, barrier digitals and DNT claim, $\overline P$ of
\citet[Thm.~4.8, eq.~(4.16)]{CoxObloj2011DNT} is an upper bound on the same quantity, approached by a
sequence of consistent models and in general not attained. The
barriers must not be listed strikes, and cells where one is are reported separately.

\begin{quote}
\textbf{Assumption (A).} $\underline b>k_2$; at least two listed strikes lie strictly between
$\underline b$ and $\bar b$; $\bar b<k_{N-1}$; and $1>c(k_1)>c(k_{N-1})>0$.
\end{quote}

The variant of the upper bound that uses traded digitals needs listed barriers and digital options
\citep[Thm.~4.7]{CoxObloj2011DNT}, which this market does not have, so we compute (4.16). There the
barrier digitals are not determined by the chain. Write $\overline D(\underline b)$ for the
\emph{largest} value of the digital at the lower barrier and $\underline D(\bar b)$ for the
\emph{smallest} value at the upper barrier, given by the smallest convex extension of the call curve,
(4.12)--(4.15); the source decorates the two the other way round (S9.1). The first term of (4.16) is $T_1=\overline D(\underline b)-\underline D(\bar b)$, and
\[
  T_1=\sup_{\mu\in\mathcal M(c)}\mu\bigl((\underline b,\bar b)\bigr),
\]
a supremum over consistent marginals of a probability that the chain bounds but does not pin down;
it is approached,
and attained only in some configurations of the grid (proof in S9.1, where (A) is what lets the two
barrier ends be approached at once). With no path hypothesis at all, the upper bound collapses to
$T_1$. The source's argument for the path hypothesis is informal and written for the all-strikes
bound \citep[\S6]{CoxObloj2011DNT}, so we treat continuity as a modeled hypothesis and measure both the
gap rate and how often the continuity terms bind.

\paragraph{Proposition 4 ($q$ and $r$).}
For the event $q$ the upper families are $\overline G^{I},\overline G^{II},\overline G^{III}$, and the
lower bound is the larger of the two non-trivial subhedges $\underline G^{II},\underline G^{III}$ and
zero \citep[Prop.~2.3, eq.~(21)]{CoxObloj2015SPA}; the sharp values given a marginal are their
Theorems~2.2 and~2.4, which allow atoms and have three cases. For $r$ the bounds are the minimum of four
families and the maximum of three and zero, with sharp values constructed for a positive-density
marginal \citep[Prop.~2.1, 2.3 and Thm.~2.2, 2.4]{CoxObloj2011DT}. Here the lower $r$ bound is weak by
construction. It needs digital options at the barriers, and in this market those are only
interval-valued. The $q$ bounds are proved for continuous paths, and the source states without proof
that continuous crossing of the barriers suffices \citep[Rem.~2.5]{CoxObloj2015SPA}.

\begin{table}[t]
\centering
\small
\caption{The path hypothesis is per event and per direction; for $q$ the source proves the bound for
continuous paths and states that continuous crossing suffices \citep[Rem.~2.5]{CoxObloj2015SPA}, \citep[\S3.2]{CoxObloj2011DT},
\citep[\S6]{CoxObloj2011DNT}.}
\label{tab:path}
\begin{tabular}{@{}lll@{}}
\toprule
Event & Upper bound if a barrier is jumped & Lower bound if a barrier is jumped \\
\midrule
$p$ (DNT) & fails (collapses to $T_1$) & robust \\
$r$ (double touch) & robust & fails (degenerates to $0$) \\
$q$ (upper touched, lower not) & continuous crossing (stated) & continuous crossing (stated) \\
\bottomrule
\end{tabular}
\end{table}

\paragraph{Remark (carry, and a sign prediction).}
The envelope $\beta_\pm=b\max/\min(1,1/x_0)$ turns the moving forward barrier of
Section~\ref{sec:notation} back into a constant-barrier problem at the cost of conservatism: $\beta_-$ on an upper barrier and $\beta_+$ on a lower one. The reduction is discussed by \citet[\S3.2, p.~163]{CoxObloj2011DT}, who note
that no model need attain the worst-case barrier; by \citet[\S6, pp.~597--598]{CoxObloj2011DNT}; and by
\citet[\S6, pp.~306--307]{BrownHobsonRogers2001}, who show that the forward-based digital bound holds
for a spot barrier when rates are non-negative, which (with no dividends, our gloss) puts the forward at
or above the spot. The remark also gives a sign. Suppose monitoring and
execution are perfect, so that the only source of shortfall is the basis: when the spot touches $B$
at time $\rho$ the forward sold is worth $Be^{c(T-\rho)}$, and the upside shortfall is at most
$\lambda B(1-e^{c(T-\rho)})^{+}$, positive exactly when $c<0$; the downside mirror
$\lambda B(e^{c(T-\rho)}-1)^{+}$ is positive exactly when $c>0$. Measured on units, $68.3\%$ of the
index units have a forward below the spot ($x_0>1$), with a median implied carry of $-1.9\%$ a
year, against $36.2\%$ of the ETF units with a median of $+0.8\%$ (S4). The index chains should
therefore show an upside basis shortfall larger than their downside one, while the ETFs, whose
contracts the exchange adjusts on the ex-dividend date, should show at most a small downside basis.
The prediction concerns signs and an asymmetry and is close to an accounting identity once the carry
is measured. It does not separate dividends from the futures basis or from hedging demand.

\section{Data, design and inference}
\label{sec:data}

\paragraph{Data.}
Twelve underlyings, 2015--2026: nine ETFs (510050, 510300, 510500, 588000, 588080, 159901, 159915,
159919, 159922) and three index-option chains (000016 SSE~50, 000300 CSI~300, 000852 CSI~1000),
traded on the Shanghai and Shenzhen exchanges and on CFFEX. Prices, contract data and the
underlying's daily bars come from the Tushare data service. The data have no intraday
quotes, so trading once a day is this study's design, not a feature of the market. We use exchange settlement prices: for ETF
options the closing-auction price where a contract traded in the auction and the exchange's formula
price otherwise, for CFFEX index options the exchange's settlement price. About half of the traded
contract-days have a settlement price equal to the closing price within half a tick ($48.9\%$ pooled,
from $33.3\%$ on 000016 to $63.7\%$ on 588000; \Post, S5.21), and Section~\ref{sec:r1exec} measures
the gap between the two. ETF option contracts are adjusted on the ex-dividend date by the rule
$K_{\text{new}}U_{\text{new}}=K_{\text{old}}U_{\text{old}}$ \citep{Merton1973, SSE2015rules,
SZSE2019rules}, so a quoted contract is a claim on an adjusted unit; index options are written on a
price index and are not adjusted, which is the asymmetry the carry remark turns on. Index options
settle in cash against the exchange's delivery settlement price \citep{CFFEX2019rules}. The Shanghai
exchange's settlement rule checks monotonicity across strikes but not convexity, and rounds to the
minimum increment \citep{SSECSDC2015settle}. That notice applies from 2016; we did not check the rule
it replaced, which governs the 2015 prices. Nothing in the rule prevents a butterfly violation in the
settlement chain; Section~\ref{sec:r2} finds that closing prices carry static-arbitrage violations as
well.

\paragraph{Corporate actions and dividends.}
Splits, dividends and index reconstitutions are handled as in S11, which lists every action the
screen corrected and how.

\paragraph{Sample and screen.}
Table~\ref{tab:t2} lists the sample by chain. Screening is applied to each pricing-day/expiry pair before any bound is computed. The screen fits put--call parity by Theil--Sen regression on the strikes at which both legs
traded at least ten contracts, requires at least three such strikes, and keeps the unit if the
implied discount factor lies in $[0.95,1.02]$ and every parity residual is within twenty minimum
ticks (S7). It passes $27.9\%$ of the $67{,}320$ pairs screened ($18{,}774$ units). A parity residual
above twenty ticks accounts for $79\%$ of the exclusions ($88\%$ with the units that also fail the
discount-factor check), and the pass rate is lowest on two chains listed in 2022, $5.0\%$ on 510500 and
$5.3\%$ on 159922 (S7). Since the screen removes most pricing days on some chains, results are stated
per cell, with per-chain rates beside the pooled ones.

\begin{table}[t]
\centering
\scriptsize
\caption{Sample. ``Units'' are pricing-day/expiry pairs that pass the screen; ``episodes'' the closed
touched one-touch episodes they produce; ``exp.\ clusters'' the calendar expiry months of those
episodes; ``DNT cells'' the barrier-pair cells (three diagonal pairs per unit) on which Assumption~(A) is
evaluable, and ``(A)'' the
share satisfying it. Only units that expired before the panel ends enter. First and last pricing days are taken over all
touched cells, including the touches later discarded for lack of a synthetic forward, so the last day
with a kept episode can be earlier (on 159919, 2026-04-09). The chains inspected before
the benchmark comparison was run are 510050, 000300 and 159919. The premise panel has $53{,}361$ cells on
$17{,}787$ units; the linear program and the dynamic-leg audit use $53{,}592$ cells on $17{,}864$ units,
the difference being $77$ more units on 510050.}
\label{tab:t2}
\setlength{\tabcolsep}{4pt}
\begin{tabular}{@{}llrrrrrrl@{}}
\toprule
& underlying & first pricing day & last pricing day & units & episodes & exp.\ clusters & DNT cells & (A) (\%) \\
\midrule
ETF & 510050 & 2015-02-10 & 2026-08-24 & 3{,}143 & 14{,}900 & 134 & 8{,}856 & 36.7 \\
ETF & 510300 & 2019-12-30 & 2026-08-21 & 790 & 3{,}925 & 77 & 2{,}307 & 60.9 \\
ETF & 159919 & 2019-12-23 & 2026-08-25 & 1{,}194 & 6{,}290 & 74 & 3{,}510 & 65.0 \\
Index & 000300 & 2019-12-23 & 2026-08-14 & 4{,}981 & 27{,}633 & 79 & 14{,}022 & 86.5 \\
Index & 000852 & 2022-07-22 & 2026-08-14 & 1{,}576 & 9{,}869 & 49 & 4{,}548 & 82.6 \\
ETF & 510500 & 2022-10-11 & 2025-12-19 & 194 & 1{,}080 & 29 & 582 & 89.5 \\
ETF & 159915 & 2022-09-19 & 2026-07-14 & 834 & 4{,}353 & 46 & 2{,}460 & 65.1 \\
ETF & 159922 & 2022-10-12 & 2026-08-20 & 206 & 910 & 36 & 576 & 82.5 \\
ETF & 159901 & 2022-12-12 & 2026-08-10 & 1{,}144 & 5{,}962 & 44 & 3{,}297 & 54.7 \\
Index & 000016 & 2022-12-19 & 2026-08-17 & 2{,}436 & 10{,}281 & 44 & 6{,}567 & 86.3 \\
ETF & 588000 & 2023-06-05 & 2026-05-08 & 1{,}020 & 5{,}349 & 37 & 3{,}009 & 91.0 \\
ETF & 588080 & 2023-06-05 & 2026-07-01 & 1{,}256 & 6{,}603 & 39 & 3{,}627 & 90.7 \\
\midrule
& pooled & & & 18{,}774 & 97{,}155 & 136 & 53{,}361 & 72.9 \\
\bottomrule
\end{tabular}
\end{table}

\paragraph{Pre-registration, and what is post hoc.}
Ten experiments, E1--E10, were pre-registered. Each froze its design (sample, statistic, threshold
and verdict rule) in a document carrying a timestamp and a SHA-256 digest before its confirmatory
run. Only five (E1, E3, E7, E8, E9) had a sample not yet seen, and so only they carry confirmatory
verdicts; the effective-cluster rule below turns E7's verdict into a descriptive one. The other five had no
unseen sample and report descriptive or post hoc readings. S1 lists, with dates and reasons, every
revision written after a pilot and before a confirmatory run, every deviation from a frozen design, and
one incident in which a confirmatory sample was touched early (a linear-program run on 000300, which
left E7 with ten chains). Two of the deviations change what a reading measures. The one-touch
criterion moved from a median to a tail quantile once the median proved uninformative, and the
volatility estimator was replaced after the frozen one was seen to be poorly scaled; S5.13 reports the
frozen estimator's reading beside the new one. Others concern labeling; for example, a reading the code tags confirmatory is read as
descriptive under the common downgrade rule. A further departure, found while this paper was
written, also changes what a reading measures: the one-touch implementation omits the zero-strike
and cash hedges and charges an uncapped premium, whereas the frozen E1 design takes the premium to be
$\dd$ times the recorded bound. Every episode was recomputed with the cheapest hedge: neither E1 verdict
changes and the tail criterion still fails on every chain, while the E3 nulls were not recomputed
(Section~\ref{sec:notation}, S1.2).

Post hoc readings (\Post) arise in four ways. The frozen designs of E1--E10 contain some whose data
had been seen when the design was written (S1.1). Earlier, unregistered analyses on which those designs
were built supply others, such as the tail decomposition and the double-touch widths. A third group
was added once the confirmatory results were known: the analyses E11--E14 (the spot envelope, the
realized-volatility nulls, the smile-consistent benchmark and a provenance script) and six groups of
readings on existing result files. These were specified in the same working session as their first
computation, or after it; their specifications were then frozen and the analyses re-run from the
frozen text, and every value reported from them comes from such a re-run. E11--E13 were specified again after an internal review of those first results and re-run, and E12
and E14 once more after all earlier results had been seen; S1.3 records each version, its readings and
the reason for each change. A freeze of this kind certifies that a reported value is what its written
specification produces. It does not make the specification blind. A fourth group, also added after the results were known,
was never frozen: readings added while this paper was written (the cheapest-hedge recomputation and the cap counts of S1.2, the CNY~15 fee, the
corrections of S12.2) were computed once from their scripts, which S4 lists. Section~\ref{sec:r1tail} reports
the one analysis in which a change of specification changed a reading (the annualization convention
and the population of the realized-volatility null).

Two comparisons held out whole chains: the benchmark (nine chains) and the linear-program cost arm
(ten chains, later downgraded to descriptive). Nine of the twelve chains had not been inspected when the
benchmark was run, and its confirmatory verdicts use those nine alone, while the three chains inspected earlier
(510050, 000300, 159919), on which the machinery was built, enter a verdict only as post hoc readings.
Held out is not the same as independent. 510300 and 000300 track the same index, as do 510050 and
000016. The other experiments have their own confirmatory samples; the design-and-verdict map, one row per
registered reading, is Table~S1.1 of the supplementary material. The case for
registering a design whose data are partly seen is set out by \citet{Nosek2018}.

\paragraph{Inference.}
Intervals and verdicts are clustered on the calendar expiry month ($136$ clusters in the one-touch
panel); quantiles and expected shortfalls use a percentile bootstrap over whole clusters
\citep{CameronGelbachMiller2008, CameronMiller2015}, raised to $10{,}000$ replications where an endpoint
lies near a decision boundary \citep{EfronNarasimhan2020}, and shares use a wild cluster restricted
bootstrap \citep{MacKinnonNielsenWebb2023} with the six-point weights of \citet{Webb2023} below twelve
clusters. Kish's effective count \citep{Kish1965} and the score-based one decide which verdicts stay
confirmatory \citep{CarterSchnepelSteigerwald2017}. S8 carries the bootstrap taxonomy and the coverage simulation
behind it.

A difference is read against a threshold $\delta$ through two intervals. Its $90\%$ interval may lie
inside $(-\delta,\delta)$, wholly beyond $+\delta$ or $-\delta$, or straddle a boundary; its $95\%$
interval may or may not exclude zero. The five states combine the two \citep{Lakens2017}. A difference is
\emph{equivalent} when the $90\%$ interval lies inside $(-\delta,\delta)$ and the $95\%$ interval
contains zero \citep{Schuirmann1987}; \emph{equivalent and nonzero} when the first holds and the $95\%$ interval excludes zero;
\emph{nonzero, not beyond $\delta$} when the $95\%$ interval excludes zero and the $90\%$ interval
straddles $\pm\delta$; \emph{beyond $\pm\delta$} when the whole $90\%$ interval lies beyond $+\delta$
or $-\delta$; and \emph{inconclusive} otherwise. The main
threshold $\delta=0.02$ in payoff units is $7.6\%$ of the model-free ES10 on the nine held-out
chains, $0.264$; $\delta=0.05$ is used for execution variants. Confirmatory verdicts are read one at
a time with no multiplicity correction, so the intervals are narrower than a simultaneous statement
would give. \citet[p.~1433]{Harvey2017} recommends controlling for multiple testing, which we do not
do; we follow only his call that researchers ``reveal the full extent of all hypotheses tested''
(p.~1412).
The asymmetry is deliberate: an equivalence reading needs the wider interval to sit inside the
threshold, while a nonzero reading needs the stricter one to exclude zero. Where the two conventions
disagree the reading is reported under both.

\subsection{Validity of the measured object, before any reading}
\label{sec:validity}

Every reading below is computed on the same finite object: a screened chain, a consistent marginal, and
the price of a feasible portfolio of listed claims. Three checks say that this object is the one the
theory bounds. First, the value does not depend on how the chain is
repaired: the closed form of Proposition~2 and the capped program, run on three repairs of the
settlement chain, agree on $96.8$, $96.8$ and $97.0\%$ of the $38{,}919$ cells
where both are computed (S9). On the remaining cells the capped program is the higher of the two, and
Section~\ref{sec:r2} reports the nesting of the pair as a reading in its own right. Second, the value is
a superhedging price: the portfolio the program returns dominates the payoff on every path and costs
the reported amount, so the reading is an upper bound on the event's price under every model consistent
with the chain (Proposition~1). At $C_0=200$ the cap binds at the reported optimum on
$99.8\%$ of the $53{,}592$ repaired cells, which limits the candidate portfolios but not that
inequality (Appendix~\ref{app:proofs}). Third, the population is fixed before any bound is computed: the
screen passes $27.9\%$ of the $67{,}320$ pricing-day/expiry pairs, and its exclusions are parity
residuals rather than tail readings (S7).

\paragraph{AI in the research process.} AI assistants (Anthropic Claude models, among them Claude
Opus 5.5, and DeepSeek models, accessed through terminal agents) wrote and reviewed the analysis
code under the author's direction; the author designed the experiments and verified all results.
The printed numbers are recomputed from the result files, and the citation keys checked, by
automated checks, the scripts for which are listed in S4.

\section{The one-touch superhedge on realized paths}
\label{sec:r1}

This section tests the executed hedge's shortfall against the frozen criterion, against a
Black--Scholes delta hedge on the same paths, and against a continuous model monitored the same way.

\subsection{The distribution, and what the frozen criterion measures}

The pre-registered criterion was a median shortfall-to-premium ratio of at most $10\%$. It passes ---
the pooled median is $0.0000$ --- and it is uninformative, because the distribution is zero-inflated:
$51.5\%$ of the touched episodes have no shortfall ($90\%$ CI $0.492$--$0.540$), $47.9\%$ being clean
crossings and $3.6\%$ hedges whose terminal value already exceeds the payoff. The tail criterion
registered in its place once this distribution was seen, a p90 of at most $10\%$, fails on all twelve
chains (S1). We report the pooled p90 as the headline number.

On the touched panel of $97{,}155$ episodes, the ratio has median $0$, p75 $0.081$ ($0.074$--$0.088$),
p90 $0.192$ ($0.178$--$0.211$) and p95 $0.309$ ($0.279$--$0.344$); in payoff units the p90 is $0.148$
($0.140$--$0.158$) and the ES10 is $0.265$ ($0.248$--$0.284$). Half of the touched episodes cost nothing. The worst tenth carries about half of the total
shortfall in payoff units. These are post hoc point estimates with
pre-registered descriptive intervals (\Post/\Desc): the p90 criterion was registered after the pilot
distribution had been seen, and the sample includes the $6{,}036$ episodes already through at
pricing, a registered deviation (S1.2). A further $1{,}781$ touches ($1.8\%$)
are discarded because the touch day has no admissible call/put pair for the synthetic forward
(Section~\ref{sec:r1exec}). On every kept episode the shortfall stays below its upper bound, an inequality proved in Lean (S3)
and used here as a check on the implementation.

The headline depends on which episodes are counted, but only a little. On the benchmark sample of
$91{,}119$ episodes the pooled p90 is $0.186$, the zero-shortfall share $0.538$ and the payoff-unit ES10
$0.251$ (\Post, S5.11); the two samples differ by composition, most of the removed episodes ($4{,}419$
of $6{,}036$) sitting on the index upside. The largest chain does not drive it:
dropping 000300 ($28.4\%$ of the episodes) gives $0.199$ ($0.183$--$0.217$), dropping the CSI~300 family
$0.206$, and equal-weighting the seven index families $0.196$. Switching hedges
moves the headline further than excluding the episodes through at pricing does. With the cheapest of
the three hedges of Section~\ref{sec:notation} on every episode, the pooled p90 falls from $0.192$ to
$0.181$, against $0.186$ when the registered hedge drops the episodes through at pricing; the
zero-shortfall share rises to $0.538$ and the payoff-unit ES10 falls to $0.243$ (\Post).

Across barriers the tail is far from uniform. It rises with the distance of the barrier from the
\begin{figure}[t]
\centering
\includegraphics[width=0.72\textwidth]{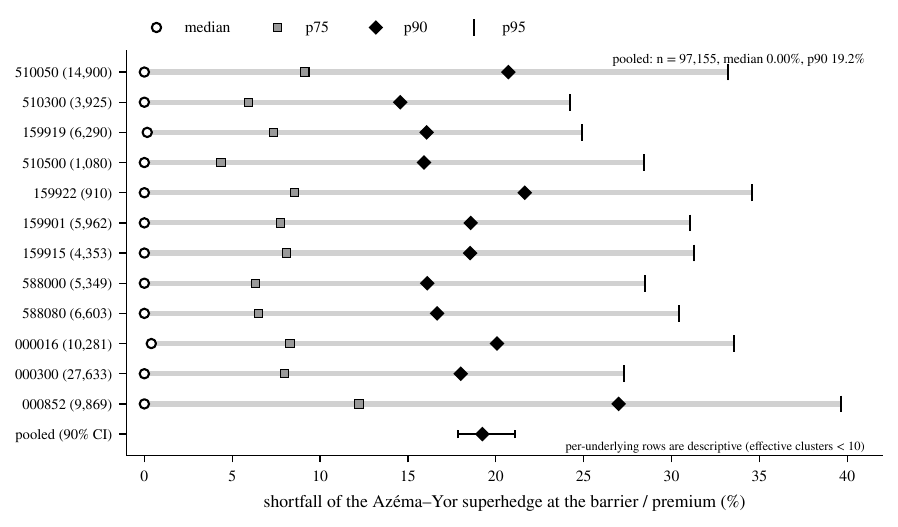}
\caption{Shortfall of the Az\'ema--Yor superhedge at the barrier, premium units, over the closed
touched episodes of each underlying (median, p75, p90, p95), with the pooled p90 and its $90\%$
interval. Per-underlying quantiles are descriptive (most chains have fewer than ten effective
clusters). The frozen criterion used the median, which has no power on this zero-inflated
distribution.}
\label{fig:r1}
\end{figure}

forward, from $0.132$ at $b=1.01$ to $0.429$ at $1.08$ on the upside and from $0.103$ at $0.99$ to
$0.305$ at $0.92$ on the downside, partly because a far barrier has a small premium.
Figure~\ref{fig:r1} shows the quantiles by underlying; these are descriptive, since most chains have
fewer than ten effective clusters (S5.10).

\subsection{Benchmark: the same paths, a delta hedge}
\label{sec:r1bench}

Whether this tail is the price of model independence can be judged only against a hedge that does
not have it. We compare the superhedge with the standard alternative on the same paths, with the
comparison frozen before the run and executed on the nine held-out chains. Both arms are short the
same one-touch payoff on the same touched episodes of the benchmark sample and execute their forward
legs at the same synthetic forward prices. They differ only in the hedge. The BS arm prices the
one-touch with the pricing day's at-the-money implied volatility and rebalances a forward position at
every close, closing it at the touch. The pricing formula is the cash-at-expiry one-touch with a
cost of carry of \citet{RubinsteinReiner1991}, the drift $\nu=c-\sigma^2/2$ chosen so that the model's
forward matches the chain's, and the barrier applied to a spot path starting at $x_0$. The arm is charged one of two premiums. Its own model price is what a desk using the model would
charge; the model-free premium follows the equal-premium convention of \citet{OblojUlmer2012}, who credit every arm with the same premium for the option sold (in their case
the Black--Scholes price), so that strategies with different prices are compared on their hedging. The statistic is the difference in ES10, delta hedge minus model-free, in payoff units. Equal premium
is exact except where the registered hedge costs more than cash (Section~\ref{sec:notation}): on those
$5.9\%$ of the held-out episodes the delta hedge starts from the capped bound, about $5\%$ less than
the model-free arm spends. With the cheapest hedge equal premium is exact; its readings follow the
registered ones below.

\begin{figure}[t]
\centering
\includegraphics[width=0.84\textwidth]{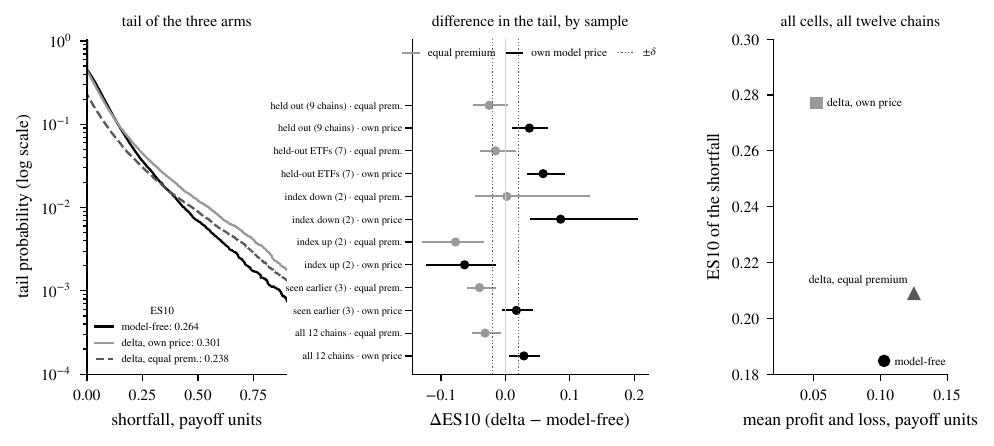}
\caption{Left: tail of the shortfall distribution in payoff units for the three arms on the held-out
chains (log scale), with each arm's ES10 in the legend. Middle: difference in ES10 (delta hedge minus
model-free) by group and pricing convention, with $90\%$ studentized cluster intervals; the dotted lines
are $\pm\delta$. Right: all cells, mean payoff-unit profit and loss against ES10 for the same three
arms.}
\label{fig:e1}
\end{figure}

At equal premium the difference is $-0.025$ (Table~\ref{tab:t4}), with studentized
$90\%$ interval $[-0.049, 0.002]$: \emph{inconclusive} (pre-registered, confirmatory). Both $95\%$
intervals contain zero, so the rule does not call it nonzero, although the percentile $90\%$ interval
$[-0.049,-0.001]$ does not. The interval excludes a model-free advantage larger than $0.002$ and does
not exclude a delta-hedge advantage of up to $0.049$. Equivalence could not be reached: the interval, of width
$0.051$, is wider than $2\delta$, as the design's power note had warned it might be. At its own model price the delta hedge has the thicker tail:
$+0.037$, $90\%$ interval $[0.012, 0.065]$, \emph{nonzero, not beyond $\delta$} (pre-registered,
confirmatory). Recomputed with the cheapest hedge, the two differences become $-0.021$ (studentized
$90\%$ interval $-0.045$ to $0.006$, inconclusive) and $+0.041$ ($0.016$ to $0.069$, nonzero, not
beyond $\delta$): the verdicts do not change (\Post). The equal-premium and model-price readings are one comparison seen at two
premiums. Over the $170{,}796$ cells
of the panel not through at the pricing day, the model-free bound is a median $0.074$ in payoff units
above the BS price of the same contract, $14.4\%$ of that price at the median per cell (\Desc). The
all-cell tail difference at the model price, $0.0925$, divided by the all-cell mean premium gap,
$0.0729$, gives $1.27$ units of tail advantage per unit of premium paid, a post hoc ratio of two
descriptive quantities with no interval. These gaps use the recorded bound, which is capped at one
(Section~\ref{sec:notation}). Against the premium the registered implementation actually charges, the
median relative gap is $14.9\%$ and the ratio $1.20$; with the cheapest hedge the median relative gap
is $14.4\%$ and the ratio $1.38$ (\Post), so the gap stays within half a point and the ratio between $1.20$ and $1.38$. Under
the registered hedge the all-cell equal-premium arm below is not exactly at equal premium on the
$5.0\%$ of cells where the cap binds. A desk short the barrier receives the model-free premium, so the equal-premium comparison is the
one that speaks to its profit and loss, while the own-price comparison says only which hedge is cheaper
to buy. Both are reported for that reason. Figure~\ref{fig:e1} shows the
three arms.

A hedge's own profit and loss depends on every path, including those that never touch. Over the
$170{,}796$ cells (\Desc) the model-free arm earns a mean of $0.103$ per unit of payoff with ES10
$0.185$, and the delta hedge at equal premium $0.125$ with $0.209$. The ES10 difference is $+0.024$
($-0.003$ to $0.056$): of the opposite sign to the touched-episode reading, and with an interval
containing zero. At its own price the delta hedge earns $0.052$ with ES10 $0.277$, a difference of
$+0.092$ ($0.065$ to $0.124$). With the cheapest hedge (\Post) the model-free arm's ES10 falls to
$0.177$ and the two differences become $+0.032$ ($0.004$ to $0.063$) and $+0.100$ ($0.072$ to $0.131$).
At equal premium the delta hedge earns more over all cells; whether its tail is distinguishable from
the model-free one depends on the implementation, since the percentile $90\%$ interval contains zero under
the registered hedge and excludes it, narrowly, under the cheapest. At the delta hedge's lower price the model-free
hedge is better in both mean and tail under either hedge. The ranking turns on the premium charged. We have
not, however, decomposed the difference into a premium part and a hedge part.

\begin{table}[t]
\centering
\scriptsize
\caption{The one-touch superhedge against a Black--Scholes delta hedge. ES10 differences are delta
hedge minus model-free, payoff units; positive means the delta hedge has the thicker tail. Upper block:
the nine held-out chains, $45{,}338$ episodes in $77$ clusters. Group rows are descriptive (the ETF and
index-down rows have $4.3$ and $3.6$ effective clusters); the three seen chains are post hoc. Lower
block: all $170{,}796$ cells not through at the pricing day, descriptive. Registered hedge throughout;
the cheapest-hedge values are in the text. $g_{\rm eff}$ is the effective number of clusters and
CVaR$_{99}$ the $99\%$ conditional value at risk.}
\label{tab:t4}
\setlength{\tabcolsep}{2.8pt}
\begin{tabular}{@{}>{\raggedright\arraybackslash}p{2.6cm}p{1.2cm}p{2.4cm}p{2.4cm}p{2.4cm}>{\raggedright\arraybackslash}p{2.3cm}p{0.8cm}@{}}
\toprule
reading & point & studentized 90\% & studentized 95\% & percentile 90\% & five-state & $g_{\rm eff}$ \\
\midrule
equal premium, held-out & $-0.0252$ & $[-0.0490,0.0019]$ & $[-0.0534,0.0082]$ & $[-0.0492, -0.0010]$ & inconclusive & 11.8 \\
own model price, held-out & $+0.0372$ & $[0.0119, 0.0651]$ & $[0.0068, 0.0707]$ & $[0.0109, 0.0632]$ & nonzero, not beyond $\delta$ & 12.1 \\
\midrule
\multicolumn{7}{@{}l@{}}{\emph{group readings at the delta hedge's own model price}}\\
ETF, 7 held-out chains & $+0.0586$ & $[0.0356, 0.0902]$ & & & beyond $+\delta$ & 4.3 \\
index, downside & $+0.0857$ & $[0.0391, 0.2047]$ & & & beyond $+\delta$ & 3.6 \\
index, upside & $-0.0634$ & $[-0.1221, -0.0156]$ & & & nonzero, not beyond $\delta$ & 4.9 \\
three seen chains (\Post) & $+0.0170$ & $[-0.0033, 0.0419]$ & & & inconclusive & 15.3 \\
all twelve chains & $+0.0287$ & $[0.0078, 0.0522]$ & & & nonzero, not beyond $\delta$ & 11.6 \\
\emph{index, upside, equal premium} & $-0.0775$ & $[-0.1274, -0.0342]$ & & & beyond $-\delta$ & 4.6 \\
\midrule
\multicolumn{7}{@{}l@{}}{\emph{all cells, twelve chains}}\\
& mean P\&L & ES10 & CVaR$_{99}$ & & & \\
model-free superhedge & $0.103$ & $0.185$ & $0.476$ & & & \\
delta hedge, own model price & $0.052$ & $0.277$ & $0.740$ & & & \\
delta hedge, equal premium & $0.125$ & $0.209$ & $0.669$ & & & \\
\quad difference, equal premium & & $+0.024$ & & $[-0.003, 0.056]$ & & \\
\quad difference, model price & & $+0.092$ & & $[0.065, 0.124]$ & & \\
\bottomrule
\end{tabular}
\end{table}

\paragraph{A smile-consistent benchmark (\Post; S5.18).}
The classical arm was also repriced at the barrier-strike implied volatility. At its own price its tail
advantage falls to $+0.008$ (90\% interval $-0.015$ to $0.031$), and at equal premium to $-0.037$
($-0.058$ to $-0.016$), so the model-price advantage is not robust to how the benchmark prices the skew
and the equal-premium reading is inconclusive under this benchmark as well. The premium gap under this
benchmark is $0.064$, about $6.4\%$; the construction and the full intervals are in S5.18.

\paragraph{The index upside.}
The group readings are descriptive. Their largest difference at equal premium is on the index upside,
the one group in which the delta hedge has the thinner tail at both premiums: by $0.078$ ($-0.127$ to
$-0.034$) at equal premium and $0.063$ ($-0.122$ to $-0.016$) at its own price. On that side the
model-free hedge carries the basis. A superhedge that sells the forward at the touch loses when the
forward is below the spot, as it is on $68.3\%$ of the index units (Section~\ref{sec:theory}). Across all twelve chains the difference is $-0.032$ ($-0.051$ to $-0.009$) at equal
premium and $+0.029$ ($0.008$ to $0.052$) at model prices, with the same signs as the held-out sample.
Two further checks were run on 510050 only. Holding the delta position to expiry instead of closing it
at the touch makes its tail much thicker, raising the model-price difference from $+0.057$ to $+0.895$;
replacing the carried drift by zero changes the arm differences by at most $0.0044$ (S5.7).

The comparison is close in spirit to simulation studies in which robust hedges that observe the
barrier once a day ``can incur losses in a manner similar to the delta/vega strategies'' though less
often \citep[\S3.3, p.~167]{CoxObloj2011DT}, and to DAX studies of static and parameter-robust hedges
\citep{MaruhnNalholmFengler2011, Engelmann2006static}. Their payoffs, risk measures and rebalancing
schedules differ from ours, so we borrow only the equal-premium convention (a level comparison with
\citet{OblojUlmer2012} is in S5.7). For pricing, the effect of observing a barrier only at discrete
dates has a known correction \citep{BroadieGlassermanKou1997}. For a hedge that trades at the touch,
the timing term of the next subsection measures the cost directly: for an upside barrier crossed
inside a day it is the distance from the barrier to that day's close, so the timing shortfall
$\lambda(B-S_{\rm close})^{+}$ is at most $\lambda$ times the day's range.

\subsection{Anatomy of the tail: timing, basis, and a discretization benchmark}
\label{sec:r1tail}

The shortfall's upper bound splits exactly into a timing part and a basis part, a decomposition we
made post hoc. Write that bound as $\lambda\max(0,d)$, with $d=B-F_s$
on the upside and $F_s-B$ on the downside, where $F_s$ is the synthetic forward of the touch day, and
split $\lambda d$ into a \emph{timing} term $\lambda(B-S_c)$ and a \emph{basis} term $\lambda(S_c-F_s)$, signs
reversed below, with $S_c$ the touch day's close. On the episodes with a positive shortfall the
shortfall equals this bound $98.0\%$ of the time, so the split is a split of the shortfall itself.
The \emph{timing share} of an episode is timing$/(\lambda d)$. Table~\ref{tab:t5} reports the tail decile of
each group on the touched panel. On the ETFs the tail is essentially timing: the per-episode share is
$0.87$ and the amount-weighted share $0.82$, and basis-only episodes are $4$--$6\%$ of the ETF tail.
On the index chains the mix depends on the side of the barrier: on the index upside the per-episode timing share
is $0.24$ (amount-weighted $0.48$) with a tail basis median of $0.276$ premium units, while the index
downside behaves like the ETFs. Over the tail decile of each group, both sides pooled, the median
timing share is $0.873$ ($0.830$--$0.905$) for the ETFs and $0.396$ ($0.305$--$0.511$) for the index
chains. Over all positive-gap episodes it is lower, $0.644$ and $0.225$ (S5.11), so timing's share is larger in
the tail than in the typical loss. The index-upside group of the touched panel contains the $4{,}419$ episodes already through at
the pricing day, $18\%$ of it, so its basis reading is taken on a sample that includes them.

\begin{table}[t]
\centering
\footnotesize
\caption{Signed decomposition of the gap, tail decile (the largest $10\%$ of shortfalls within each
group), premium units, touched panel of $97{,}155$ episodes. ``Timing share'' is the per-episode
median of timing$/$gap and, after the slash, the amount-weighted share
$\sum\text{timing}^{+}/\sum(\text{timing}^{+}+\text{basis}^{+})$, negative parts set to zero. Post
hoc.}
\label{tab:t5}
\setlength{\tabcolsep}{5pt}
\begin{tabular}{@{}lrrrrrrr@{}}
\toprule
group & episodes & pos.\ share & p90 & tail timing & tail basis & timing share & basis-only \\
      &          &             &     & median      & median     & (per ep.\ / amount) & share \\
\midrule
ETF, upside   & 22{,}962 & 0.439 & 0.173 & 0.262 & 0.038 & 0.89 / 0.82 & 0.04 \\
ETF, downside & 26{,}410 & 0.511 & 0.188 & 0.251 & 0.059 & 0.85 / 0.82 & 0.06 \\
Index, upside   & 24{,}614 & 0.623 & 0.254 & 0.093 & 0.276 & \textbf{0.24} / 0.48 & 0.26 \\
Index, downside & 23{,}169 & 0.352 & 0.128 & 0.198 & 0.035 & 0.87 / 0.86 & 0.06 \\
\bottomrule
\end{tabular}
\end{table}

\paragraph{How stable the carry is (\Post; S5.16).}
This reading rests on (C), which can be checked because both the pricing-day and the later
synthetic forwards are observed: the implied carry keeps its sign in $80\%$ of the $97{,}153$ touched
episodes, so constant carry reproduces the sign of the basis, which is what the remark predicts, and
not its level. Its dispersion is in S5.16.

\paragraph{A discretization benchmark for the timing tail.}
The timing tail locates the shortfall but cannot say whether a tail that size is special to this market.
The same barrier grid, rule and estimators were run on panels simulated from two continuous
models, GBM at the pricing day's implied volatility and a Merton jump diffusion \citep{Merton1976} whose
within-day extremes come from the Brownian bridge (\citealp[\S6.4]{Glasserman2003MC};
\citealp{MetwallyAtiya2002}), five hundred replicate
panels with common random numbers per statistic. The timing tail is not larger than the mechanical one
(pre-registered, confirmatory). On the benchmark sample it lies below the GBM null and inside the Merton
null for both groups, in the upper part of the Merton null ($12.4\%$ and $6.2\%$ of null panels at or
above the realized value), so nothing in it requires the paths to jump. S11 (E3) and S5.17 carry the models, their calibration and the
null tables.

\paragraph{Recalibrating the null to realized volatility (\Post; S5.17).}
The at-the-money implied volatility that calibrates M1 exceeds the volatility the market went on to
realize, so M1 was rebuilt with the realized volatility of the sixty trading days before the pricing
day. The ETF timing tail stays below this null; the index tail sits at its lower edge and turns on the
annualization convention; the pre-registered calibration stays the headline because it was registered.
S5.17 and S1 carry the readings, the conventions and the restricted-population sensitivity.

\begin{table}[t]
\centering
\scriptsize
\caption{The discretization benchmark: pooled p90 of the timing tail and of the tail with the basis,
against the $[2.5\%,97.5\%]$ quantiles of five hundred replicate panels with common random numbers.
The null columns are Monte Carlo quantiles, not sampling intervals; the realized-minus-null column
carries a clustered $90\%$ interval on the realized side. ``Excess'' means above the $97.5\%$ quantile,
``compatible'' inside. Upper block: the pre-registered calibration, $91{,}119$ episodes; the index rows
of the statistic with the basis are descriptive ($7.99$ effective clusters). Middle block: the model
transacting at the spot close, which removes the basis from the model, so an excess is expected
whatever the market does. Lower block (GBM-RV): M1 recalibrated to the realized volatility of the sixty
trading days before the pricing day, on the population of the pre-registered null (post hoc); the
number in parentheses is the share of null panels at or above the realized value, and ``edge'' means
inside the null within $0.001$ of its lower end.}
\label{tab:t6}
\setlength{\tabcolsep}{2.4pt}
\begin{tabular}{@{}llrrrrrll@{}}
\toprule
statistic & group & realized & model & null $[2.5\%,97.5\%]$ & realized $-$ null & clustered $90\%$ & reading & tag \\
\midrule
timing p90 & ETF & 0.160 & GBM & $[0.171,\,0.190]$ & $-0.020$ & $[-0.038,\,0.001]$ & below the null & \Preg \\
timing p90 & ETF & 0.160 & Merton & $[0.146,\,0.164]$ & $+0.005$ & $[-0.012,\,0.026]$ & compatible & \Preg \\
timing p90 & index & 0.133 & GBM & $[0.142,\,0.160]$ & $-0.017$ & $[-0.031,\,0.001]$ & below the null & \Preg \\
timing p90 & index & 0.133 & Merton & $[0.118,\,0.136]$ & $+0.007$ & $[-0.007,\,0.025]$ & compatible & \Preg \\
with basis, forward & ETF & 0.180 & GBM & $[0.172,\,0.195]$ & $-0.004$ & $[-0.021,\,0.015]$ & compatible & \Preg \\
with basis, forward & ETF & 0.180 & Merton & $[0.152,\,0.173]$ & $+0.017$ & $[-0.0001,\,0.036]$ & excess (weak) & \Preg \\
with basis, forward & index & 0.194 & GBM & $[0.187,\,0.232]$ & $-0.015$ & $[-0.035,\,0.013]$ & compatible & \Desc \\
with basis, forward & index & 0.194 & Merton & $[0.171,\,0.213]$ & $+0.002$ & $[-0.018,\,0.030]$ & compatible & \Desc \\
\midrule
with basis, spot & ETF & & GBM & & $+0.020$ & $[0.003,\,0.039]$ & excess & \Desc \\
with basis, spot & ETF & & Merton & & $+0.040$ & $[0.024,\,0.059]$ & excess & \Desc \\
with basis, spot & index & & GBM & & $+0.060$ & $[0.040,\,0.088]$ & excess & \Desc \\
with basis, spot & index & & Merton & & $+0.080$ & $[0.060,\,0.108]$ & excess & \Desc \\
\midrule
timing p90 & ETF & 0.160 & GBM-RV & $[0.165,\,0.184]$ & & & below ($0.998$) & \Post \\
timing p90 & index & 0.133 & GBM-RV & $[0.133,\,0.151]$ & & & edge ($0.972$) & \Post \\
with basis, forward & ETF & 0.180 & GBM-RV & $[0.165,\,0.189]$ & & & compatible ($0.30$) & \Post \\
with basis, forward & index & 0.194 & GBM-RV & $[0.176,\,0.225]$ & & & compatible ($0.68$) & \Post \\
\bottomrule
\end{tabular}
\end{table}

\begin{figure}[t]
\centering
\includegraphics[width=0.84\textwidth]{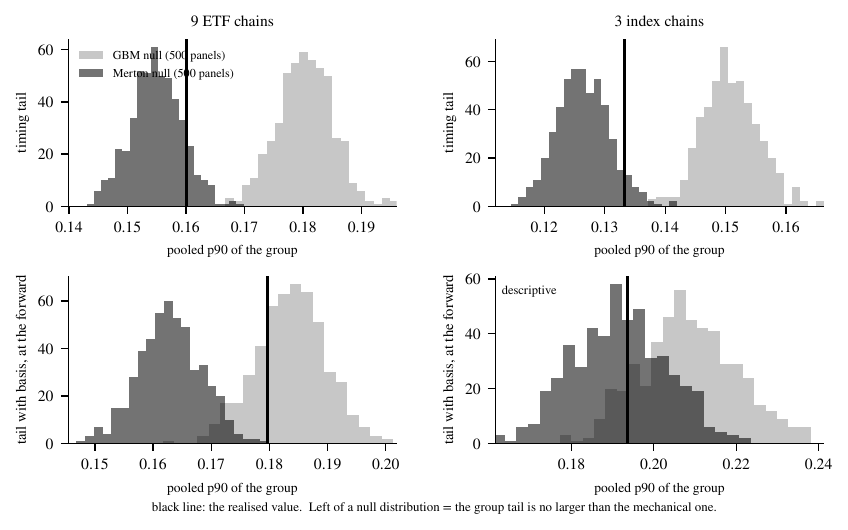}
\caption{The pre-registered discretization nulls. ETF and index chains, for the timing tail (top) and
the tail with the basis at the forward (bottom): the five hundred Monte Carlo values of the pooled p90
under GBM and under Merton, and the realized value as a vertical line. A realized value to the left of a
null means the market's tail is no larger than the mechanical one. The index panel with the basis is
descriptive (fewer than ten effective clusters).}
\label{fig:e3}
\end{figure}

\subsection{Execution timing, trading costs, the dropped touches and the spot envelope}
\label{sec:r1exec}

\paragraph{Execution timing (\Post; S5.23).}
Executing the forward leg at the touch day's settlement is a convention, and the panel was re-run
under four alternatives. Delaying to the next day's settlement makes the pooled ES10 worse by
$0.075$ in payoff units ($0.060$--$0.089$), beyond the $0.05$ threshold, while marking the position at
the touch day's spot close, which removes the basis, makes it thinner by $0.060$ ($-0.073$ to
$-0.047$). Each shift is of the size of the threshold and about a quarter of the ES10 itself. S5.23 carries the four variants with their intervals.

\paragraph{Trading cost (\Desc).}
A symmetric cost of one tick per leg moves the pooled p90 from $0.1924$ to $0.1956$, and about $6.5$
ticks per leg move it by $0.02$. On the ETF options a tick is CNY~$1$ per contract, and
\citet[\S4.1]{ZhangWatada2019} assume a fee of CNY~$15$ per contract for the 50ETF options of
2015--2017, within the range of CNY~$7$ to $20$ they report for brokers. On the index options a tick is CNY~$20$,
so the same fee is under one tick there. Charged on every leg, a CNY~$15$ fee takes the pooled p90 to
$0.220$, and the ETF p90 from $0.182$ to $0.233$ (\Post). Fees of that size are not negligible on the ETF
chains. \citet{Liang2026BAMOT} move the bound itself by pricing
the static leg at bid and ask; the charges here leave the bound unchanged and cost only its execution. What matters more than the fee is the reference price:
charging each leg the $75$th percentile of its venue's close-minus-settlement difference ($11$ ticks on
Shanghai, $35$ on Shenzhen, $23$ on CFFEX) takes the pooled p90 to $0.261$. Our tail is a
settlement-price tail (Section~\ref{sec:rob}). Neither cost grows with the size traded. S12.1 adds a square-root-calibrated decaying impact
\citep{NeumanStockingerZhang2023, HeyNeumanTuschmann2025} on the $23{,}678$ ETF episodes of
2024--2026, registered separately after this program. Raising the leg from $0.1\%$ to $1\%$ of average
daily volume raises the ES10 of executing it at once on the touch day, as in the paper, from $0.240$
to $0.256$ in payoff units. An optimized multi-day split lowers it by $0.008$--$0.015$ (points below
the $0.02$ threshold; at $1\%$ the intervals reach above it), and an even split over five days is
worse than either (\Desc). The sign of the gain from splitting depends on the touch-day fill: filled at
the barrier, an idealized fill, immediate execution is best. These ES10s are on a 2024--2026 ETF
subsample and are not comparable with the headline $0.265$.

\paragraph{The dropped touches (\Post; S5.6).}
The $1{,}781$ touches without an admissible call/put pair are not a random sample: their forwards
are filled in, exactly on the expiry day and from the underlying's close otherwise. Of them, $0.287$
lie above the kept p90, against the $0.10$ that no selection would give, but they are too few to matter
on this barrier grid: pooling them moves the payoff-unit p90 only from $0.148$ to $0.151$. On a grid where a barrier sits nearer a listed strike the same one-sided selection would bite
harder.

\paragraph{The spot envelope (\Post; S5.15).}
The bound is priced at a constant barrier on the forward while the exposure is a barrier on the spot, so
the hedge was repriced at the worst-case envelope of Section~\ref{sec:theory} on the $91{,}117$ episodes
the true event touches. The premium rises by a median $0.63\%$ ($4.7\%$ on the index upside, $1.8\%$ on
the ETF downside), and the pooled p90 falls from $0.186$ to $0.159$; the mismatch between the theorem's
object and the exposure is therefore small in price but not in risk. S5.15 carries the rest of the envelope audit,
including the $8.6\%$ of episodes whose trigger condition holds at the pricing day.

\section{The finite-strike double no-touch: domain, consistency, and the arbitrage content of settlement chains}
\label{sec:r2}

This section tests the double-no-touch bounds against their grid premise and, on repaired chains,
their two upper-bound routes against each other.

\begin{figure}[t]
\centering
\includegraphics[width=0.82\textwidth]{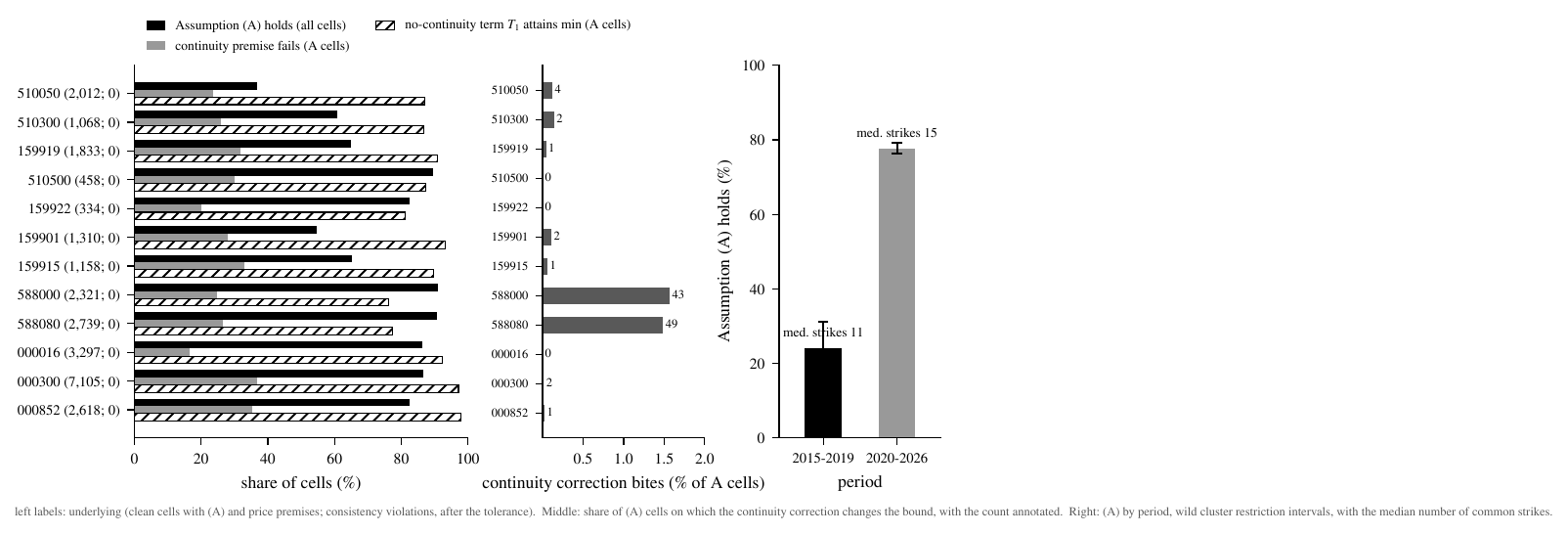}
\caption{Assumption~(A) as a measurement. Left, by chain: the share of cells satisfying (A), the share
of (A) cells on which the continuity premise fails (a gap day), and the share on which the
no-continuity term $T_1$ attains the minimum. Middle: the share of (A) cells on which the continuity
terms change the bound, with the count. Right: the (A) rate by period with wild cluster restricted
intervals and the median number of listed strikes on the chain.}
\label{fig:r2}
\end{figure}

\paragraph{The domain of Assumption (A).}
On the premise panel of $53{,}361$ cells, (A) holds on $72.9\%$ ($90\%$ CI $0.705$--$0.754$), and
every failure is a grid failure: the lower barrier lies within two strikes of a chain end in $60.9\%$ of
the failing cells, the upper barrier in $57.4\%$, and fewer than two strikes lie between the barriers
in $2.9\%$. The price clause never fails, which tells us little, since $1>c(k_1)>c(k_{N-1})>0$ follows
from any positive, decreasing chain. By chain the rate runs from $36.7\%$ on 510050, whose chains before 2020
were short (a median of $11$ listed strikes), to $91.0\%$ on 588000. Over time the comparison is
confounded with composition. Pooled, the rate is $24.2\%$ ($0.172$--$0.312$) in 2015--2019 and
$77.7\%$ ($0.762$--$0.792$) from 2020; but 510050 supplies $97.7\%$ of the early cells, and within
that chain the rate rises from $23.6\%$ to $51.3\%$ (\Post, one chain). Pooled, the median number
of listed strikes on a chain rises from $11$ to $15$ while the number between the barriers stays at $7$
(on 510050 alone, $11$ to $12$ and $7$ to $8$). That is consistent with a domain that grows because the
listed range widens and the barriers move away from its ends, more than because the grid between them
becomes finer. Figure~\ref{fig:r2} shows the rates by chain and
by period; the intervals are wild cluster intervals (S8).

\paragraph{Consistency on the clean subset.}
Where (A) holds and the chain passes the regularity screen, $\underline P\le\overline P$ holds on every
cell within the pre-registered tolerance $2\,\mathrm{tick}\cdot\max_K 1/|K-\text{barrier}|$; without it
there are $42$ violations in $26{,}253$ cells ($0.16\%$). After the tolerance the count is
zero, and its $95\%$ upper bound on the violation rate is $2.45\times10^{-4}$ with the expiry-month design
effect folded in, against $0.0268$ if each expiry month counts as one observation. S8 gives the bound without that effect.

\paragraph{The continuity premise, and the second dynamic leg (\Post; S5.22).}
The DNT upper bound needs a continuous path hypothesis and a second dynamic leg; the audit of both,
cell by cell, is in S5.22.

\paragraph{Nesting: the theorem, then the measurement.}
On a chain free of weak arbitrage the closed form is a supremum over consistent models and the linear
program prices a dominating portfolio, so the two nest by Proposition~1, and they are equal whenever the
closed form's own superhedge is a feasible point of the program (A.3). On chains repaired to no arbitrage
they nest; on raw settlement chains they nest on only $54.3\%$ of cells, a cap-$200$ statement, because a larger cap lowers the LP bound further (S5.1). So this rate would fall
and not rise at a larger cap; the failure grows with how
much repair the chain needs (rank correlation $0.864$, pre-registered). The repaired chains violate by $4.62\times10^{-5}$ in normalized
units, about one tick, and the failure is ordered by the repair the chain needs across $19{,}007$ cells. The
three repairs, among them the $L^{1}$ repair of \citet{CohenReisingerWang2020}, the repair-size distribution and the closing-price arm are in S5 and S9.2.

\paragraph{Under a tick of cost.}
Chains repaired to no arbitrage still carry a few anomalies once a tick of cost is charged: on the
cost sample they leave $96$ negative upper bounds and $133$ inversions in $30{,}483$ cells, all on
chains whose repair exceeds a tick. The minimal repair itself (\Post), over the chains a repair
changes, is below a tick at the median under all three methods ($0.80$, $0.97$ and $0.50$ ticks). On
510050 the program was also run at closing prices (\Desc): with one tick of cost it leaves $123$
negative upper bounds and $293$ inversions in the same $9{,}087$ cells, against $31$ and $125$ at
settlement prices. Details of the repairs, their p90 and maxima, and the interpretation of the closing-price arm are in S5
and S9.2.

\paragraph{A Black--Scholes check that failed.}
A frozen expectation of the benchmark design was that a flat-volatility Black--Scholes price of the
double no-touch would lie at or below the program's upper bound on at least $99\%$ of cells. It does so
on $86.1\%$ of the $53{,}592$ cells (S5.8). After a 510050 pilot had shown $79.6\%$, the expectation was made descriptive before the run,
because no theorem orders the two: a flat-volatility model is not consistent with the chain, and the
failure says more about that model than about the bound.

\begin{figure}[t]
\centering
\includegraphics[width=0.82\textwidth]{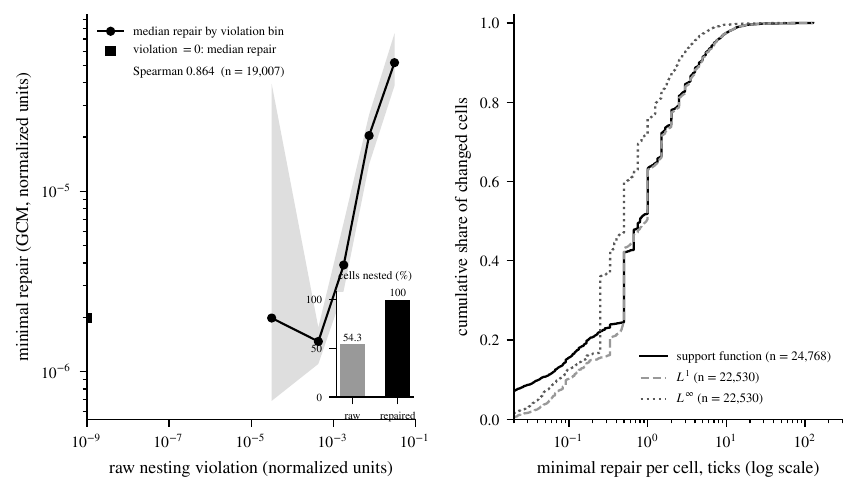}
\caption{Left: minimal repair by the size of the raw nesting violation, binned, with clustered
intervals; the inset gives the share of cells that nest before and after repair. Right: distribution
of the minimal repair in ticks over the cells a repair changes, under the three methods, on a
logarithmic axis: the median is under a tick and the tail runs to $127$.}
\label{fig:e9}
\end{figure}

\section{Where the conservatism lives}
\label{sec:r3}

This section tests how much of the double-touch interval is the failure to identify the marginal.

\paragraph{The upper bound on $q$.}
The conservative upper bound on $q$ and the sharp one differ in one case of the theorem only, where the
bound turns on a quantile of the marginal. That quantile lies above the highest listed strike in $86.9\%$
of the case-I cells, and over all of them it lies between $1.14$ and $2.38$ of the forward, with a median of
$1.28$. Section~\ref{sec:theory} gives the construction of both bounds; the readings are in Table~\ref{tab:t9}, and the quantile's range in the files S4 lists.

\paragraph{The lower bound on $q$.}
The lower-bound gap measures the price of not identifying the marginal; its derivation is in Section~\ref{sec:theory}, and the numerical
readings are in Table~\ref{tab:t9}.

\begin{figure}[t]
\centering
\includegraphics[width=0.82\textwidth]{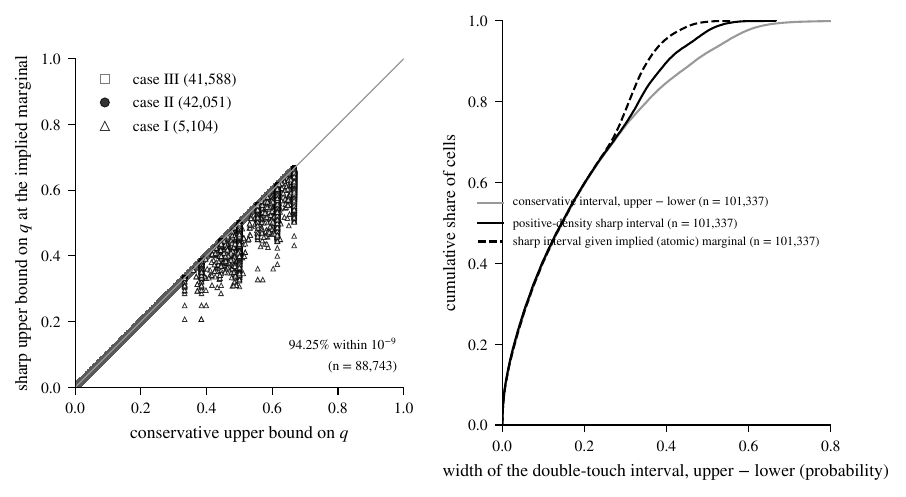}
\caption{Left: the sharp upper bound on $q$ at the implied marginal against the conservative bound, on
the full panel, by case of the theorem; the diagonal in cases II and III is the coincidence that the construction gives (in case III, when the quantile lands on a listed strike). Right: the distribution of the double-touch interval width under three specifications ---
the conservative interval, the sharp interval given a positive-density marginal, and the sharp
interval given the atomic implied marginal. The curves nearly coincide: once a marginal is fixed the
interval barely narrows.}
\label{fig:r3}
\end{figure}

\paragraph{What fixing a marginal does to the double-touch interval.}
The sharp construction for $r$ needs a marginal with a positive density, which the chain does not
determine. We therefore build two of different character (the atomic marginal $\hat\mu$ and a
piecewise-constant density matching the listed prices to a median distortion of $3.3\times10^{-16}$)
and compare their intervals with the conservative one (\Post). Over $101{,}337$ cells the median widths
are $0.145$ (positive density), $0.146$ (atomic) and $0.147$ (conservative). Fixing either marginal hardly
narrows the interval. Given the positive-density marginal the sharp interval keeps a median $0.983$
($90\%$ CI $0.981$--$0.985$) of the conservative width, $0.922$ at the first quartile and $0.998$ at the
ninetieth percentile, and between $94.1\%$ and $99.4\%$ by chain. Given the atomic marginal the median share is $1.000$, and the two intervals coincide on half of the cells. For both marginals, then, most of
the width appears to be uncertainty about the path that remains once the marginal is fixed
(Figure~\ref{fig:r3}). Whether that holds for every consistent marginal is beyond what two of them can
show, and a further caveat narrows the reading: the lower $r$ bound is trivial on $94.8\%$ of
the $160{,}083$ cells, by the geometry of the construction, so the share mostly measures how close the
conservative \emph{upper} bound is to sharp.

\paragraph{Time bias in the panel.}
The sharp-value readings were first computed on each chain's earliest units, which raises the
possibility that the case-I share drifts over time. We compared those units with the rest of the
panel. No difference was detected
(pre-registered, confirmatory): the weighted within-chain difference is $+0.0015$ with a clustered
$90\%$ interval of $[-0.028, 0.030]$ --- inconclusive, and known in advance to be, the interval being
wider than $2\delta$. Per-chain differences run from $-0.06$ to $+0.09$ and cancel in the average;
joint resampling, a Mantel--Haenszel weighting \citep{GreenlandRobins1985} and a linear probability
model with a wild cluster bootstrap are inconclusive too (S5.14). The cluster definition (arm
$\times$ expiry month) was written after a diagnostic and before the panel ran; its effective count of
$10.87$ keeps the reading confirmatory, whereas the expiry month alone gives $9.75$. The test can exclude
only differences larger than about $0.03$.

\paragraph{What a volatility belief adds (S12.2).}
A view on volatility is information the chain does not contain. In the uncertain-volatility model with
the listed options as constraints \citep{AvellanedaParas1996, PfeifferTanZhou2021}, a band from the 1st
to the 99th percentile of past five-day realized volatility lowers the one-touch upper bound by about $2\%$. That figure allows for the barrier being
placed consistently on the solver's grid and for the bias of checking it only at the solver's time steps
(\Post, both corrections). S12.2 records the readings, the earlier $5\%$ and $13\%$, and the fragility of the premise.

\paragraph{A partition check (S5.9).}
The four events $p,q,\tilde q,r$ partition the paths, and the bounds respect the partition on every
sample checked. Three-event lower sums are at most one on all $160{,}083$ cells and on $6{,}177$ points of a refined
barrier grid. The four-event inequalities hold on the $17{,}459$ diagonal cells
whose premises hold, and each lower bound lies below its upper bound on the $112{,}986$ rows whose
chains pass the regularity screen. S5.9 carries the audit itself.

\begin{table}[t]
\centering
\footnotesize
\caption{Where the conservatism lives. ``Panel'' is the full panel of $88{,}743$ cells and ``earlier''
the earliest $120$ clean units of each chain ($10{,}433$ cells). ``Coincident'' means agreement to
within $10^{-9}$. On $87\%$ of its cells the case-I gap measures dependence on the extrapolated upper wing of the implied
marginal; the lower-bound gap is an upper bound on the price of not identifying the marginal.}
\label{tab:t9}
\setlength{\tabcolsep}{3.2pt}
\begin{tabular}{@{}p{4.3cm}rrrp{3.0cm}@{}}
\toprule
quantity & cells & statistic & panel & earlier \\
\midrule
$q$ upper, sharp $=$ conservative & 88{,}743 & share & 94.25\% & 94.45\% \\
\quad case II & 42{,}051 & share & 47.4\% & 42.5\% \\
\quad case III & 41{,}588 & share & 46.9\% & 52.0\% \\
\quad case I & 5{,}104 & share & 5.75\% & 5.5\% \\
\quad case I gap (conservative $-$ sharp) & 5{,}104 & median / p90 / max & $0.040$ / $0.097$ / $0.243$ & $0.039$ / --- / $0.162$ \\
\quad\quad $z^{*}$ above the top strike & 4{,}435 & share & 86.9\% & --- \\
\quad\quad conservative family $\overline G^{II}$ / $\overline G^{I}$ & 5{,}104 & cells & $4{,}402$ / $702$ & --- \\
$q$ lower gap (sharp $-$ conservative) & 88{,}743 & median / p90 & $0.038$ / $0.089$ & $0.044$ / $0.101$ \\
$q$ lower coincident & 88{,}743 & share & 2.42\% & 3.06\% \\
$r$ sharp width / conservative width & 101{,}337 & median (p90) & $0.983$ ($0.998$) & --- \\
$r$ width: conservative / atomic / positive density & 101{,}337 & medians & $0.147$ / $0.146$ / $0.145$ & --- \\
$r$ lower bound trivial & 160{,}083 & share & 94.8\% & --- \\
time bias, case-I share & 88{,}743 & difference & $+0.0015$ & --- \\
\quad interval & & clustered 90\% & $[-0.028,\,0.030]$ & inconclusive \\
\bottomrule
\end{tabular}
\end{table}

\section{Robustness, and what travels}
\label{sec:rob}

\paragraph{Weighting and clustering.}
The pooled one-touch p90 does not depend on the weighting: re-clustering the
pooled p90 at the touch month, at three-month blocks and at the unit gives $[0.175,0.213]$,
$[0.176,0.214]$ and $[0.190,0.195]$. Its point estimate is $0.1924$ under every clustering; what the
alternative moves is the interval. S5.20 carries the screen's thresholds and the other alternatives.

\paragraph{Institutional features.}
The contract, settlement and fee rules that matter for the readings are in Sections~\ref{sec:data} and~\ref{sec:r1exec}; S5.4, S5.21 and S5.23 carry how each was checked.

\paragraph{Limitations.}
Settlement prices are not tradable prices. Venue quantiles of Section~\ref{sec:r1exec} move the one-touch tail about two and a half times as much as a CNY~$15$ fee
on every leg would ($0.261$ against $0.220$, from $0.192$); a full answer needs quote data, which we do
not have. Limits apply to the classical benchmark too: even the smile-consistent arm reads one barrier-strike
volatility per barrier, and a
local-volatility or vanna--volga delta, or the static replications of \citet{DermanErgenerKani1995} and
\citet{CarrEllisGupta1998}, could move the comparison either way, since that one arm already makes the
model-price comparison inconclusive. Discretization nulls are calibrated at the pricing day's implied volatility, which exceeds the volatility realized afterwards. Where the timing tail sits
relative to a mechanical null then depends on the calibration, the population and the annualization
convention (Section~\ref{sec:r1tail}). The Merton null is a single hand-set parameter point.
The theorems concern the forward while the exposure is on the spot; the envelope that closes the gap
costs a median $0.63\%$ of premium ($4.7\%$ on the index upside), and the headline bound is the
unenveloped one. The position cap of the linear program is a modeling choice with a visible effect:
without it the program is unbounded on $39\%$ of the cells of
510050, which then fall back
to the trivial bound. A single maturity is used,
so whether more expiries tighten a one-marginal bound \citep{HLOST2016} is left open. No barrier option is listed in this market, so no bound can be set against a market price. One
prediction remains untested: the atom-jump behavior of the $q$ theorem, whose detector fails its negative control, flagging a jump on $18$ of $18$ sampled regions of a
marginal with a genuine density (S6); we report
no finding rather than a rejection.

\section{Conclusion}
\label{sec:concl}

Three facts about the executed bound summarize the measurement. Its shortfall has a zero median and a
p90 of $0.192$ of the premium ($0.178$--$0.211$), above the $10\%$ the frozen criterion allowed. With the cheapest of the three hedges of
Section~\ref{sec:notation} on every episode it is $0.181$ (\Post),
and charging each leg the 75th percentile of its venue's close-minus-settlement difference raises the
registered p90 to $0.261$. That tail splits into execution timing and a spot--forward basis. Its timing
part is no larger than daily execution of a continuous model produces: it is not above the GBM null,
and a post hoc null calibrated to past realized volatility leaves the ETF timing tail below it and the
index one at its lower edge. On the index upside the basis, of the sign a deterministic carry
predicts, is the larger part. Against a delta hedge the tail
is not distinguishable at equal premium, and at the delta hedge's own model price the model-free bound
is a median $14.4\%$ higher.

The three have one source. The bound is the price of a portfolio of listed claims held to the touch, so
it superhedges against the cheapest marginal the chain admits, and what it loses is what daily
execution and a spot--forward basis cost on the paths that occurred. Where it looks better than a delta
hedge, the advantage comes from the premium, not from the tail. A post hoc smile-consistent
benchmark makes the model-price comparison inconclusive, and at equal premium that hedge's ES10 is
lower than the model-free one by a point estimate of $0.037$, which the five-state rule cannot call
nonzero. For a desk the two comparisons answer different questions and only one of them is a choice: at
the same premium the two hedges cannot be separated, and at the delta hedge's own model price the
model-free hedge is the dearer one. Of these readings the pre-registered equal-premium comparison bears
the weight; the model-price reading (\Desc) and the smile-consistent benchmark (\Post) support it rather
than carry it. On that comparison the evidence does not support paying the premium for a thinner tail, and
what the model-free hedge buys is a tail that needs no model of the underlying. A volatility band calibrated to history would lower the one-touch bound by only
about two percent (\Post).

The one-touch bound needs no condition on the strike grid; the double-barrier bounds do, and on a
listed chain that condition gives the theorem a partial domain. The evidence is specific to once-a-day
execution and finitely many listed strikes, on twelve Chinese chains over
2015--2026: it is an execution-cost measurement of the bound, not an estimate of the profit a desk
would earn.
Assumption~(A) of the double-no-touch bounds holds on $72.9\%$ of the cells, between $36.7\%$ and
$91.0\%$ by chain, and on 510050 on $23.6\%$ of cells before 2020 against $51.3\%$ after. It fails in its
grid clauses. Its price clause never fails, and is close to vacuous. The path premise fails more often
than it matters, because the cheapest superhedge is static on most of the panel. The two finite-strike
routes to the double-no-touch bound nest on every repaired chain, as the theory requires, and their
divergence on raw settlement chains is ordered by how much repair the chain needs.

Where those closed forms exist, their width can be located. On the upper side of the one-sided event
the conservatism is confined to one case of the
theorem, where on $87\%$ of those cells it measures the extrapolation of the marginal beyond the last
listed strike. On the lower
side it is present almost everywhere and is an upper bound on the price of not identifying the
marginal, whose two components this design cannot separate. For the double-touch event, fixing either
of the two marginals we built barely narrows the interval.

For a desk the reading is narrow. The closed-form double-barrier bounds exist only where the chain is long
relative to the barriers, which on the longest-quoted chain meant a quarter of cells before 2020 and
half after; the one-touch bound needs no such condition. The one-touch hedge leaves a tail of about a
fifth of its premium at the 90th percentile, and the bound behind it is about $14\%$ above the corresponding
model price. These numbers are measured against exchange settlement prices, with the forward built from
the touch day's listed pair and the touch detected on the daily bar: they can be reproduced from the
same data but say nothing about intraday execution. The conservatism that remains reflects what the
chain leaves unidentified and, on the lower side, the slack of the conservative construction; it is
better reported as such than read as a pricing error.

\section*{Declarations}

\paragraph{Competing interests.} The author reports no competing interests.

\paragraph{Funding.} This research received no specific grant from any funding agency in the public,
commercial or not-for-profit sectors.

\paragraph{Declaration of generative AI and AI-assisted technologies in the manuscript preparation process.}
During the preparation of this work the author used Anthropic Claude models, among them Claude
Opus 5.5, and DeepSeek models, accessed through terminal agents, in order to draft and edit the text
of this manuscript and of its supplementary material and to run internal reviews of the drafts.
These tools also made substantive changes to sentence structure and organisation. After using these
tools, the author reviewed and edited the content as needed and takes full responsibility for the
content of the publication.

\paragraph{Data availability.} The option and underlying price data were obtained under a
subscription from the commercial data service Tushare Pro; the raw records are not redistributed, and
the replication package contains the code that rebuilds the panel from that service rather than the
panel itself. The
package --- pull and rebuild scripts, the pre-registration documents with their frozen designs and
digests, the registration history of the post hoc analyses, the analysis and figure scripts, and the
result files from which every number in this paper is generated --- is available from the author and
will be archived at Zenodo.

\paragraph{Supplementary material.} The supplement accompanies this preprint. Its twelve sections carry, in order: the pre-registration ledger with every deviation and the registration
history of the post hoc analyses (S1); source errata and the literature searches (S2); machine-checked and
numerical checks (S3); number provenance (S4); sensitivities (S5); and the atom-jump experiment (S6).
The rest carry the premise screen (S7), the coverage simulation (S8), proofs not given here (S9), the
numbering crosswalk for the quoted theorems (S10), the design of each experiment (S11), and two
experiments added after the confirmatory program: size-dependent impact on the forward leg and a
volatility band on the one-touch bound (S12).

\appendix

\section{Proofs}
\label{app:proofs}

\paragraph{A.1 Weak duality (Proposition 1).}
Let $D(s)$ be the deterministic discount factor from $s$ to $T$ under Assumption~(C), with
$D(0)=\dd$, and call $\pi_s/D(s)$ the forward-unit price of a listed claim whose price is $\pi_s$. Let
$Q$ be a consistent model: the forward-unit price of every listed claim is a $Q$-martingale started at
its observed value. Let $V$ be the terminal value of a portfolio of listed calls, listed puts and
forward trades, self-financing in forward units, so that its forward-unit value is a $Q$-martingale,
and let $V_0$ be its cost in forward units. If $V\ge\Phi$ on every path, then
$V_0=\E_Q[V]\ge\E_Q[\Phi]$, and hence $\sup_Q\E_Q[\Phi]\le V_0$. In currency units, with $\dd V_0$ the cost of the portfolio,
this reads $\dd\,\E_Q[\Phi]\le\dd V_0$, the form the linear program uses. The argument uses only the martingale
property, so it needs neither strong duality, nor an attained supremum, nor regularity of the payoff.
Applied to the program's cheapest dominating portfolio it gives $\overline P_{4.8}\le\overline P_{LP}$
on every chain with a consistent model, where $\overline P_{4.8}$ takes its name from Theorem~4.8 of
\citet{CoxObloj2011DNT} and is the value of their eq.~(4.16), and $\overline P_{LP}$ is the value of the
linear program.

\paragraph{A.2 Proposition 2 at finitely many strikes.}
For $\mu$ with mean one, the Az\'ema--Yor bound \citep[\S2.7 and \S3.5, Prop.~1]{Hobson2011PP}, \citep[Thm.~5.1 and
\S5.5]{Obloj2004survey} states that over continuous martingales with $Y_0=1$ and $Y_T\sim\mu$,
\[
  \sup Q\Bigl(\sup_{s\le T}Y_s\ge b\Bigr)=\inf_{0\le k<b}\frac{C_\mu(k)}{b-k},
\]
attained by the Az\'ema--Yor embedding. The supremum here runs over martingales that realize the fixed
marginal $\mu$, so this is the version that is sharp given $\mu$. Proposition~2 then takes the supremum
over the marginals the chain admits, and the two steps below show that it equals the minimum over the
traded strikes. \emph{Upper bound.} If
$\mu\in\mathcal M(c)$ then
$C_\mu(k_i)=c(k_i)$ at every listed strike, so taking $k=k_i$ gives
$\inf_{k<b}C_\mu(k)/(b-k)\le\min_{k_i<b}c(k_i)/(b-k_i)$ for every consistent $\mu$.
\emph{Attainment.} Let $s_N=(c(k_N)-c(k_{N-1}))/(k_N-k_{N-1})$ be the slope of the last chord. If
$c(k_N)=0$, let $\hat C$ be the chord interpolation of the listed prices on $[0,k_N]$ and $\hat C=0$
beyond. Otherwise $s_N<0$: by convexity every slope beyond $k_N$ is at least $s_N$, so a flat last chord
would hold the call function at $c(k_N)>0$ for ever, while the call function of a probability measure tends
to $0$. We pick $M>\max\bigl(b,\;k_N+c(k_N)/(-s_N)\bigr)$ and let $\hat C$ be the chord interpolation on
$[0,k_N]$, continued linearly from $(k_N,c(k_N))$ to $(M,0)$ and zero beyond. The slope of the
continuation, $-c(k_N)/(M-k_N)$, lies in $(s_N,0)$ by the choice of $M$, so $\hat C$ is convex and
non-increasing, and with $\mathcal M(c)\neq\emptyset$ its first slope is at least $-1$: that slope is
$-(1-c(k_1))/k_1$, and for any $\mu\in\mathcal M(c)$, which has mean one, $1-c(k_1)=\E_\mu[Y\wedge k_1]\le k_1$. It is therefore
the call function of a probability measure $\hat\mu_M$ with mean $\hat C(0)=1$ that reproduces the
listed prices, so $\hat\mu_M\in\mathcal M(c)$. On each linear piece of $\hat C$, say $\hat
C(k)=\alpha+sk$, the ratio $\hat C(k)/(b-k)$ has derivative $(\alpha+sb)/(b-k)^2$ of constant sign, so
it is monotone on the piece; on the piece that contains $b$ the ratio tends to $+\infty$ as $k\uparrow
b$ whenever $\hat C(b)>0$, which holds when $b<M$ and $\hat C$ has no zero below $b$. If $b$ is itself
the first zero of $\hat C$, the ratio is constant on the last piece below $b$ and the infimum is
attained at that piece's left knot, a listed strike. The infimum over $k<b$ is therefore attained at a knot of $\hat C$
below $b$, and the knots below $b$ are listed strikes (the point $M$ lies above $b$). If instead
$\hat C$ vanishes at a listed strike below $b$ (in particular when $c(k_N)=0$ and $b>k_N$), the ratio
vanishes there, so the infimum is $0$, attained
there, and the conclusion is the same. Hence
$\inf_{k<b}\hat C(k)/(b-k)=\min_{k_i<b}c(k_i)/(b-k_i)$, which with the upper bound proves the identity,
attained by the Az\'ema--Yor embedding of $\hat\mu_M$. No condition linking $b$ to the highest listed
strike is needed. The chord interpolation is the \emph{largest} convex function through the knots on
$[0,k_N]$; the \emph{smallest} convex extension, used in (4.12)--(4.15), is the maximum of the adjacent
chord extensions, and it is the object of S9.1.

\paragraph{A.3 Equality between the closed form and the program on a repaired chain.}
Take a repaired chain on which (A) holds and neither barrier is listed, with the closed form and the
program computed with the same forward and discount factor. By A.1, $\overline P_{4.8}\le\overline
P_{LP}^{\infty}\le\overline P_{LP}$, where $\overline P_{LP}^{\infty}$ is the program without the cap,
since the cap can only shrink the feasible set. For the reverse inequality, the proof of
\citet[Thm.~4.8, pp.~601--602]{CoxObloj2011DNT}, with the misprinted $\overline H^{III}$ display
corrected (S2), exhibits finitely many superhedges whose cheapest
prices equal the terms of (4.16): two superhedges of the digital at the lower barrier, $X_1$ (calls at
the two listed strikes below the barrier) and $X_2$ (calls at three listed strikes around it), with
$\min\{P(X_1),P(X_2)\}=\overline D(\underline b)$, and the analogous pair at the upper barrier;
$\overline H^{II}_{1,2}(K)$ and $\overline H^{III}_{1,2}(K)$, combining listed options with a forward
entered at a barrier, whose cheaper member prices the second and third terms; and
$\overline H^{I}_{1,\dots,4}$, built from the digital superhedges, whose cheapest member prices
$T_1$. The bound (4.16) is therefore the price of one finite portfolio of listed calls and puts and forward
trades at the barriers. That portfolio is the program's candidate family; it is the consistent models,
not the portfolios, that only approach the bound. If the positions of that portfolio are within the cap, it is a
feasible point of the program, so $\overline P_{LP}\le\overline P_{4.8}$ and the three values are equal.
Whether the cap binds at the program's reported optimum is a different question: at $C_0=200$ some leg
reaches the cap on $99.8\%$ of the $53{,}592$ repaired cells, while the closed form and the capped
program agree on $96.8$--$97.0\%$ of the $38{,}919$ cells where both are computed; on those cells the sandwich above makes the uncapped program equal to them as well, and on
the rest the capped program lies strictly above the closed form, so there the closed form's portfolio is
not a feasible point of the capped program.

\bibliography{p2_refs}

\end{document}


\maketitle

\noindent This supplement accompanies the paper and is cited from it by section (S1--S12). Tables
and sections of the paper are cited as ``Table~$n$ of the paper'' and ``Section~$n$ of the paper''.
File paths refer to the replication package.

\section*{S1. Pre-registration ledger and registration history}
\addcontentsline{toc}{section}{S1}

\paragraph{The confirmatory program.}
Each of the ten pre-registered experiments E1--E10 froze its design (sample definition, statistic,
threshold and verdict rule) in a document with a timestamp and a SHA-256 digest before its
confirmatory run, and the frozen text was copied to a read-only file. Digests are in
\path{docs/prereg/*.sha256}, one file per version of each design, and \path{tests/p2_prereg_check.py}
recomputes them against the frozen copies. Versions are v1, v2 and v3 of each experiment's
design (v2 and v3 are pre-run revisions written after pilot runs), v4 of each design together with
the common design document, and v4.1 and v4.2 of the common document. The last column gives seven hex digits, of E1's
digest for the per-experiment versions and of the common design document's for v4--v4.2:

\begin{center}
\footnotesize
\begin{tabular}{@{}lll@{}}
\toprule
version & frozen (+0100) & digest (first 7) \\
\midrule
v1 & 2026-09-28 15:28:05 & 64e779f (E1) \\
v2 & 2026-09-28 17:17:59 & d5ce378 (E1) \\
v3 & 2026-09-29 07:41:13 & 01da484 (E1) \\
v4 & 2026-09-29 17:24:04 & 901cbe8 (common) \\
v4.1 & 2026-09-29 18:45:23 & c7c8042 (common) \\
v4.2 & 2026-09-29 19:06:06 & 31a23fc (common) \\
\bottomrule
\end{tabular}
\end{center}

Freeze times are anchored outside these files by the commits that introduced them: \texttt{00fd9ea}
(2026-09-28 17:16), \texttt{d8ad23f} (2026-09-28 17:18), \texttt{1c03bd4} (2026-09-29 07:41) and
\texttt{85005e5} (2026-09-30 08:32). A freeze is written and hashed first and committed afterwards, so
a commit time is an upper bound on the freeze time. Confirmatory runs were made on 2026-09-30,
after the last freeze. Revisions v2--v4.2 were written after pilot runs and before the
confirmatory sample was touched, with the one exception in S1.2 (an LP run on 000300); v4.1 and v4.2
were both written after the code that implements them, v4.2 also after its review, and both before
any confirmatory run (P2\_EXPERIMENTS \S I).

\subsection*{S1.1 Verdicts, thresholds and deviations}

{\scriptsize
\setlength{\tabcolsep}{3pt}
\renewcommand{\thetable}{S1.1}
\begin{longtable}{@{}L{1.15cm}L{1.0cm}L{2.7cm}L{3.5cm}L{0.95cm}L{5.6cm}@{}}
\caption{The confirmatory and descriptive readings, with the deviations that bear on how the paper
should be read. The paper refers to the readings by descriptive names; S1.4 gives the
correspondence.}\\
\toprule
code & frozen & threshold & result & tag & deviation \\
\midrule
\endfirsthead
\toprule
code & frozen & threshold & result & tag & deviation \\
\midrule
\endhead
\bottomrule
\endfoot
J1-a$'$ & v2, v4 & ES10 difference, $\delta=0.02$ & $+0.0372$ $[0.0119,0.0651]$ & \Preg & hedge departs from Proposition~2; recomputed, verdict unchanged (S1.2) \\
J1-b$'$ & v2, v4 & as above & $-0.0252$ $[-0.0490,0.0019]$ & \Preg & replications raised to $10{,}000$ (endpoint within $3$ Monte Carlo SE of the boundary); hedge departs from Proposition~2; recomputed, verdict unchanged (S1.2) \\
J1-c$'$ & v2, v4 & sign rule on two group estimates & ETF $+0.0586$, index-down $+0.0857$ & \Preg$\to$\Desc & the code tags it \Preg, but the common downgrade rule would make it \Desc\ (ETF $g_{\rm eff}$ $4.27$, top-three share $0.613$; index-down $3.59$, $0.772$); the E1 text restricts the rule to J1-a$'$/J1-b$'$. The paper takes the conservative reading \\
J1-d$'$ & v2, v4 & none (measurement) & median premium gap $0.0740$ ($14.4\%$), $170{,}796$ cells & \Desc & uses the capped bound; recomputed (S1.2) \\
J1-e & v1, v4 & expectation $\ge0.99$ & share with $\pi_{BS}\le P_{\rm upper}$: $0.861$ & \Preg$\to$\Desc & frozen as \Preg\ in v1; made \Desc\ in v2, because the ordering it assumed has no theorem behind it (a flat-volatility model is not chain-consistent), in the revision that also reported a 510050 pilot of $79.6\%$; the expectation was not met \\
J3-a$'$ & v2, v4 & realized inside the null's $[2.5,97.5]\%$ range & timing p90: below the GBM null and inside the Merton null, both groups & \Preg & \\
J3-b$'$ & v2, v4 & as above & with basis at the forward: ETF inside the GBM null and above the Merton null (weak excess); index inside both & \Preg & index downgraded to \Desc\ ($7.99$ effective clusters) \\
J5-a$'$ & v2 & share above the kept p90, $\delta=0.05$ & $0.287$ $[0.211,0.359]$ & \Post & \Preg\ in v2, \Post\ from v3 (its reading was seen in an implementation pilot); the gate G5-b, not this reading, became \Desc\ (tolerance $5\times10^{-4}$ missed, median $1.2\times10^{-3}$) \\
J7-d$'$ & v2, v4 & negative upper bounds $=0$, inversions $\le1\%$ & $96$ negative, $133$ inversions & \Preg$\to$\Desc & downgraded: $1.5$ effective clusters, top-three share $0.91$ \\
J8-a$'$ & v4 & $\delta=0.02$ on the case-I share & $+0.0015$ $[-0.028,0.030]$ & \Preg & gate G8-d was replaced by G8-d$'$: the literal G8-d could not detect the injected $0.05$ ($+0.0266$ $[-0.0067,0.0643]$), and G8-d$'$ was frozen knowing that it passes; the cluster definition is arm $\times$ expiry month \\
J9-a$'$ & v4.2 & Spearman $\ge0.3$ and CI lower end $>0$ & $0.864$; difference $4.62\times10^{-5}$ & \Preg & the confirmatory stage was executed by hand rather than by the runner (whose preflight was corrected afterwards); the seen-region reading moved from $n=48$ to $n=46$, probably under the v4.2 noise threshold; the provenance file of the stage is the aborted runner's, and the manual run is recorded in \path{.stage_ok} and its log \\
J10-a$'$ & v2--v4 & $\delta=0.05$ & inconclusive, $-0.0185$ $[-0.0547,0.0106]$ & \Desc & the panel version ($-0.0194$) is \Post \\
J10-b$'$ & v2--v4 & none & $-0.0092$ $[-0.016,-0.003]$ & \Post & the estimator was replaced after the frozen one was seen; the replaced ratio-unit, unit-clustered slope gave $-0.0162$ $[-0.0295,-0.0058]$, and the original J10-b quartile comparison $0.2200/0.1904/0.1778/0.1865$ (both \Post) \\
E6 variants & v2 & $\delta=0.05$, with $0.02$ alongside & next-day settlement $+0.0747$; all variants in S5.23 & \Post & no unseen sample in E6, so every reading is \Post \\
J7-f & v4 & none (closing-price arm of the linear program, 510050) & at one tick: $123$ negative upper bounds, $293$ inversions in $9{,}087$ cells (settlement prices: $31$, $125$) & \Desc & 510050 had been seen; left out of earlier drafts of the paper and reported in Section~6 \\
\end{longtable}}

\subsection*{S1.2 Deviations and incidents in the confirmatory program}

\begin{itemize}\setlength{\itemsep}{1pt}
\item \textbf{A median threshold replaced by a tail quantile.} The one-touch criterion was frozen as
a median (v1) and had no power on a zero-inflated distribution; the p90 criterion was registered on
2026-09-28 after the pilot distribution had been seen and before the confirmatory runs. Both are
reported.
\item \textbf{A ratio-unit estimator replaced.} The volatility stratification was frozen with a
ratio-unit, unit-clustered slope ($-0.0162$); the slope reported is the within-cell regression in
payoff units, registered in v4 after the frozen one had been seen, and tagged \Post.
\item \textbf{A reading carried as confirmatory in the code.} J1-c$'$ (S1.1).
\item \textbf{A reading made descriptive in a pre-run revision.} J1-e was frozen as confirmatory in v1
and made descriptive in v2 (S1.1); it is the second arrow of Table~S1.1.
\item \textbf{A reading made post hoc in a pre-run revision.} J5-a$'$ was registered as confirmatory
in v2 and made post hoc in v3, because an implementation pilot had computed it.
\item \textbf{Two information-based thresholds.} The linear-program monotonicity threshold was set
from an observed preliminary run whose direction clause had been written backwards, and G8-d$'$ was
frozen knowing that it passes. Both are flagged here.
\item \textbf{An implementation deviation.} The confirmatory stage of the repair experiment was
executed by hand and not by the runner, and the runner's preflight check was corrected
afterwards; neither changes a number. The file \path{provenance_confirm-e9.json} comes from the aborted
runner (written 11:41:54, before the manual run of 11:43:53--11:53:31) and was not rewritten; the
manual run, on the same commit and a clean working tree, is recorded in \path{.stage_ok} and its log.
\item \textbf{A quarantined linear-program run that changed a confirmatory sample.} An LP arm was run on 000300 before the confirmation stage because the guard list had been copied from E1; its readings
(29/20/11 negative upper bounds, 37/20/11 inversions) were seen, the output was quarantined, and the
J7-d$'$ confirmatory sample fell from eleven chains to ten. Separately, a guard test ran the LP arm on
159919 in a scratch directory; no reading was seen, and 159919 stayed confirmatory.
\item \textbf{A quarantined null in E3.} On 2026-09-29 a direct command wrote 510050's M1 null, drawn
with an outdated common-random-number key, into the result location; it was quarantined unopened, and
the confirmatory run redrew 510050 with the current key (P2E3 \S11.1). A review run of 510050's M2 null
on the full panel was deleted without its readings being printed.
\item \textbf{A headline sample wider than the frozen one.} Pre-run revision v2 says that cells
already through at the pricing day should be reported separately. The headline pooled p90 of $0.192$
is computed on the touched panel, which includes those $6{,}036$ episodes; the same statistic without
them is $0.186$, reported as a post hoc reading on the $91{,}119$-episode benchmark sample (S5.11).
That deviation is registered rather than corrected, because the pre-registered median criterion is
computed on the wider sample and moving the headline to the narrower one would change a confirmatory
reading after the fact.
\item \textbf{The one-touch hedge departs from Proposition~2 (found 2026-10-11, \Post).} Our implementation (\path{exp4_ay.py}, \path{p2e1_hedge.py}) chooses $K^*$ among the positive listed
strikes only, records the bound as $\min(\cdot,1)$ and charges and hedges with the uncapped
$\lambda c(k^*)$; the frozen E1 design states $\pi_A=\hat D\cdot$bound, which fails where the cap binds.
On the touched panel $9{,}758$ of $97{,}155$ episodes ($10.0\%$) have a selected hedge dearer than cash
and $941$ more (upside) have one dearer than the zero-strike term $1/b$, $11.0\%$ in all. Of those,
$87\%$ lie at the two barriers nearest the forward on each side. On the held-out benchmark sample $2{,}677$ of $45{,}338$ ($5.9\%$) are
capped, where the equal-premium delta hedge starts from a bound a median $5\%$ below what the
model-free arm spends. Registered readings are kept as computed. A recomputation (\Post, \path{p2_ot_corrected.py},
which first reproduces the archived E1 rows and the registered intervals exactly) uses the cheapest of
the $K^*$ hedge, the zero-strike hedge and cash on every episode: pooled p90 $0.192\to0.181$, payoff-unit
ES10 $0.265\to0.243$, and on the held-out sample $-0.021$ $[-0.045,0.006]$ (equal premium, inconclusive)
and $+0.041$ $[0.016,0.069]$ (model price, nonzero, not beyond $\delta$), so neither E1 verdict changes;
the chain p90s run from $0.134$ (510300) upwards, so the $10\%$ criterion still fails on every chain.
E3's nulls were not recomputed.
The premium-gap reading J1-d$'$ uses the capped bound: against the premium actually charged the
median relative gap is $14.9\%$, not $14.4\%$, and the tail-per-premium ratio $1.20$, not
$1.27$, and the all-cell equal-premium arm starts from the capped bound on $5.0\%$ of cells. With the cheapest
hedge the relative gap is $14.4\%$ and the ratio $1.38$; the all-cell model-free ES10 is $0.177$ rather
than $0.185$, and the all-cell ES10 differences are $+0.032$ $[0.004,0.063]$ (equal premium) and
$+0.100$ $[0.072,0.131]$ (model price), against the registered $+0.024$ $[-0.003,0.056]$ and $+0.092$
$[0.065,0.124]$ (percentile intervals, \Desc). Other readings of Section~5 use the registered hedge.
\item \textbf{A panel arithmetic discrepancy.} E8's design documents give $11{,}697$ clean units; the
units with at least one cell in the arm-F output number $11{,}308$, a count recomputed from that output.
These two numbers have not been reconciled; the panel used is the full arm F ($88{,}743$ cells) either
way.
\end{itemize}

\subsection*{S1.3 The post hoc analyses: specification, revision and earlier readings}

\paragraph{What is post hoc.} Four groups of readings are tagged \Post; the fourth, readings added
while the paper was written (the cheapest-hedge recomputation and cap counts of S1.2, the CNY~15 fee,
the corrections of S12.2), was never frozen and is reproduced by the scripts listed in S4. The first comes from the
frozen designs of E1--E10 and is post hoc because its data had been seen when the design was written,
or because an implementation pilot computed it before the confirmatory runs (S1.1: E2's point
estimates, E4, E5, E6, the seen chains of E1, and the readings of E10 and E9 so marked). The second is
readings of the earlier, unregistered analyses on which those designs were built (the tail
decomposition, the double-touch widths, the squeeze check of S6). A third, to which the rest of this subsection applies, is the six groups of readings of \path{P2H_spec_frozen.md} on existing result
files --- the benchmark subsample of $91{,}119$ episodes, the timing shares on both samples, the
distribution dates, the share of settlement prices that are closing prices, the influential expiry
months and the screen-threshold sensitivity --- together with four analyses with their own scripts: E11
(the spot envelope), E12 (the realized-volatility nulls), E13 (the smile-consistent classical
benchmark) and E14 (a script that recomputes quoted numbers from result files). These were specified in the same working session as their
first computation or after it, with the confirmatory results known, and several were prompted by
internal reviews of the analysis. A later freeze certifies that a reported value is what the written
specification produces; it does not make the specification blind. The complete record --- every
version of every specification, the registry \path{docs/prereg/HREG.tsv}, the archived run logs under
\path{docs/prereg/runs/}, and the readings under each version --- is \path{docs/prereg/H_HISTORY.md}.

\paragraph{Timeline (2026-10-01, +0100).}
\begin{itemize}\setlength{\itemsep}{1pt}
\item Design notes for E11--E13 are dated 2026-09-30; for E13 the note was written after the first
computation of the same arm. An earlier copy of the E13 specification claimed that its design preceded
the first run; that header was corrected at 05:14, before any freeze.
\item \textbf{05:18:01, v1.} Specifications of E11, E12, E13 and of the six groups of readings
(\path{P2H_spec_frozen.md}) were frozen and run between 05:18 and 05:22.
\item An internal review of those results followed. Among other things it reported, for E12, a
diagnostic on the subset of units where the in-window volatility is defined.
\item \textbf{08:24:35, v2.} Frozen copies of E11--E13 were amended \emph{in place} and frozen
again, without keeping the earlier versions as separate files; the E14 specification was frozen at the
same moment, after its script and its first output had been written. Amended copies stated that
the first-run readings were kept in the registry; that was not so, because the registry recorded only
specification digests and each run overwrote its log. These analyses were re-run between 08:30 and 08:43.
E13 was run three times under v2: the first run failed, and the script was edited between the second
and third.
\item \textbf{10:00--10:09, restoration and v3.} The v1 and v2 texts were restored from the repository
history as separate immutable files (\path{P2E1{1,2,3}_prereg_frozen_v1.md}, \path{_v2.md}) and
registered; the surviving logs were archived; and the registration tool was changed to refuse in-place
re-freezes and to record code, output and log digests for each run. E12 was specified a third time
(v3, frozen 10:03:33 and run at 10:03:40) and E14 a second time (v2, frozen 10:04:30, run at 10:06:00).
Both new specifications were written after all earlier results had been seen, and say so.
\item Logs of the E11--E13 v1 runs, and of two of E13's three v2 runs, are lost (the log of the v1 run of the six groups is archived). E12's v1 readings were reproduced by re-running the v1 code unchanged.
\end{itemize}

\paragraph{What changed, and what the earlier versions gave.}
\begin{itemize}\setlength{\itemsep}{1pt}
\item \textbf{E11, v1$\to$v2.} The baseline against which the envelope arm is compared was moved to the
same $91{,}117$ episodes on which the arm is computed (a correction: v1 compared it with the full
touched panel of $97{,}155$ episodes); the reading ``envelope triggered while the spot event did not
occur'' was computed before rather than after a merge that made it zero by construction (a
correction); the reproduction gates were extended; and the interpretation of the carry check was
reworded after its result had been seen. The envelope arm's readings are the same under both versions
(p90 $0.159$, zero-shortfall share $0.547$, ES10 $0.232$). The baseline was $0.192$ / $0.515$ /
$0.265$ under v1 and is $0.186$ / $0.538$ / $0.251$ under v2. Premium ratios of v2 were computed on
$97{,}153$ episodes including those through at inception ($0.7\%$ pooled, $4.4\%$ on the index upside),
two fewer than the $97{,}155$ touched episodes because the envelope arm cannot reprice two of them:
on one no listed strike lies inside the envelope's effective barrier, on the other the trigger day has
no synthetic forward. The paper quotes them on the $91{,}117$ episodes ($0.63\%$, $4.7\%$; S5.15).
\item \textbf{E12, v1$\to$v2$\to$v3.} v1 used unadjusted closes, annualized the daily volatility by
$\sqrt{252}$, and computed every reading on the population of the pre-registered null. v2 adjusted the
closes for the two splits that fall in estimation windows (a correction), annualized by the
trading-day density of the estimation window, and made the reported population the subset of units on
which the in-window volatility is defined. That restriction was written after the internal review had
shown that the timing tail lies inside the null on that subset. v3 returns the primary reading to the full
population, keeps the split adjustment, and annualizes by the unit's simulation step, so that the
simulated per-step variance equals the realized daily variance; the restricted population becomes a
labeled sensitivity. Pre-window calibration (W2), timing p90, full population: ETF $0.160$ against
$[0.170,0.190]$ under v1, $[0.1625,0.1807]$ under v2's convention and $[0.165,0.184]$ under v3, below
the null throughout; index $0.133$ against $[0.1336,0.1525]$ (v1, below), $[0.129,0.147]$ (v2, inside)
and $[0.1327,0.1514]$ (v3, inside at the lower edge). What v2 reported, on the restricted population, was ETF $0.144$ against $[0.137,0.152]$ and index $0.125$ against $[0.120,0.136]$, both
inside, with the ETF tail including the basis above its null ($0.168$ against $[0.144,0.165]$).
S5.17 gives the v3 readings in full.
\item \textbf{E13, v1$\to$v2.} Studentized intervals were added to the percentile ones, the definition
and sample of the share of the premium gap removed were written down, and the strike fallback was
counted. Point readings are unchanged.
\item \textbf{E14, v1$\to$v2.} v1 listed three readings (screen counts, the 510050 premise rate by
period, the unit-level carry); two further readings of the E11 output (cells where the envelope
triggers without the spot event, and the dispersion of the carry) were added to the script after that
freeze. v2 lists all five; its registered run reproduces the earlier, unregistered output byte for
byte.
\item That specification of the six groups of readings (\path{P2H_spec_frozen.md}) has not been changed
since its 05:18 freeze.
\end{itemize}

\subsection*{S1.4 Where each reading appears}

In Section~5.2 of the paper, the equal-premium and model-price comparisons are J1-b$'$ and J1-a$'$, the
premium gap is J1-d$'$, and the group-sign reading J1-c$'$. The timing and basis-with-forward statistics of
Section~5.3 are J3-a$'$ and J3-b$'$; the dropped-touch share J5-a$'$ is in Section~5.4. The cost residual of Section~6
J7-d$'$, the period-bias check of Section~7 J8-a$'$, the violation--repair association of Section~6
J9-a$'$, and
the period and volatility readings J10-a$'$ and J10-b$'$, reported in S5.13 only.

\subsection*{S1.5 Two experiments added after the confirmatory program}

S12's two experiments belong to separate pre-registered series written after this paper's
confirmatory program. Both reuse paths the paper had already examined, and both also use data the paper
does not: MS2 the ETFs' daily traded amounts (for volume-weighted prices and average volume) and, in
its index arm, index futures pulled after its freeze; EXP17 twenty one-touch cells that expire after the
paper's panel ends. Neither changes a reading of the paper.

\begin{itemize}\setlength{\itemsep}{1pt}
\item \textbf{MS2, size-dependent impact (S12.1).} Frozen 2026-10-05 15:10:25 (+0100),
\path{docs/prereg/MS2_prereg_frozen.md}, digest 0e78e1307cf9, committed in \texttt{bd31374} fourteen
seconds later. Development-stage choices were committed in \texttt{5170acb} (16:07:24), and the
confirmatory stage was run once, on commit \texttt{0d36f54}, from 16:09 to 16:19:25. Its
episodes are those of E1, so their paths and shortfalls had been seen. Before the freeze, the design's
reviewers also computed on the full sample, the 2024--2026 window included: episode and cluster
counts; the gap between the touch day's volume-weighted price and the settlement forward, which led
to the frozen rule that the touch day fills at the close; the size of the impact at $10\%$; the size
of the static legs relative to strike volume; and the size of the book groups. No execution-cost
comparison between strategies had been computed. Deviations:
\begin{itemize}\setlength{\itemsep}{0pt}
\item The quadratic programs were solved by exact enumeration of the Karush--Kuhn--Tucker conditions
and not by the general-purpose solver the design names. That solver was kept as a reference and
agrees on $200$ confirmatory episodes to $9.4\times10^{-14}$.
\item Frozen text does not say at which size the best equal split is chosen; the implementation
chose it at $1\%$, the size of the verdict that uses it.
\item A development run used the analysis script before it was committed; its digest equals that of
the committed file.
\item Confirmatory-stage summary code had not been run end to end before its single run.
\item During the solver cross-check the reference solver printed one accuracy warning; the check
recorded no failure.
\end{itemize}
Every verdict meets the downgrade rule through the top-three cluster share (above one half), so all readings are \Desc. This holds under MS2's own rule (Kish count) and under the
paper's (score-based count) alike.
\item \textbf{EXP17, one-touch arm (S12.2).} Frozen 2026-10-06 12:47:23 (+0100),
\path{docs/prereg/EXP17_prereg_frozen.md}, digest 1aff03d7b52b. Its design lists the one-touch readings
as descriptive (\Desc). Its runner omitted them, so they were implemented and run on 2026-10-07
(outputs written 07:59--11:00), after interim two-expiry readings on $956$ cells had been seen and
before the final ones. That implementation added a one-touch value function with its adjoint and the
model-free comparator; by the design's record the existing solver functions were not changed, which git
cannot confirm because the solver file was first committed after the change. That re-solution uses the same functions with a different grid (\path{p2_s12_kot_node.py}). The design's frozen width narrowing is adapted to the upper bound (S12.2). Pricing days are the first trading day of each
Wednesday-to-Tuesday week with a two-expiry cell, not the Wednesday the frozen text names. That arm ran on a workstation (Gurobi 13.0.3), whereas the experiment's verdicts were computed on the cluster
(Gurobi 11.0.0). No commit anchors the freeze time: it was committed in \texttt{fd0e38a} (2026-10-07 15:10), after the runs; the design's own run record dates the cluster submission to
12:47 on 2026-10-06. Three readings of S12.2 were first computed while writing this supplement and
are \Post: the extrapolation in $h$, the count of solver failures, and the re-solution of the $b=1.10$
subsample on a grid that places the barrier consistently. That last one replaces the recorded
$b=1.10$ reading (S12.2).
\end{itemize}

\section*{S2. Source errata and literature searches}

While transcribing \citet{CoxObloj2015SPA} we read several printed expressions against the paper's own
existence arguments. Below are places where we read a condition differently from the printed
version in order to make the stated conclusion go through; page numbers are journal pages, and each has
been checked against the page image. We have not yet communicated them to the authors.

\begin{itemize}\setlength{\itemsep}{1pt}
\item \textbf{E1} (p.~3289, condition (25)): printed $\le0$, read $>0$. In (26) the left side is strictly decreasing in $\lambda$, so a root in $(0,\gamma]$ requires the value at $0$ to be positive, which the printed $\le0$ rules out
(at equality the root is $\lambda=0$, outside the interval).
\item \textbf{E2} (p.~3293, proof of Thm.~2.4, case~II): ``strictly negative for $\lambda=0$ and
positive for $\lambda=\gamma$''. Monotonicity of the left side says the opposite.
\item \textbf{E3} (p.~3295, proof of Thm.~2.4, case~III): we read the mass on $\delta_{\bar b}$ as
$+\pi^*$ where the text prints $-\pi^*$, since the total mass must be one.
\item \textbf{E4} (p.~3293, proof of Thm.~2.2, case~III): we read $\Pr(B_{\tau_1}=\bar b)=1-\pi^*$
where the text prints $\pi^*$.
\item \textbf{E5} (p.~3290, below (32)): ``$\underline G_{II}$ is given via (10) and (11)''.
Those inequalities define $\underline G_{III}$.
\item \textbf{E6} (p.~3296, Prop.~4.1(iii)): we read $q,r$ as non-increasing in $\bar b$ where the
text prints non-decreasing, since $\{\overline M\ge\bar b\}$ shrinks as $\bar b$ rises.
\item \textbf{E7} (p.~3296, Prop.~4.1(v)): lower/upper printed as (12)/(21), read the other way.
\item \textbf{E8} (p.~3281, \S1): we read the first event of (1) (the double touch, $r$) as
attributed to \citet{CoxObloj2011DT} and the second (the DNT, $p$) to the Perkins/tilted-Jacka
constructions, where the text prints the two attributions the other way round.
\end{itemize}

Two further points concern \citet{CoxObloj2011DNT}. In the proof of Theorem~4.8 the price of the
family $\overline H^{III}$ (p.~602) is printed as a mirror of the $\overline H^{II}$ display with the
lower barrier left in place: the call is evaluated at the lower barrier, the denominator is
$K-\underline b$ and the strikes run over $(\underline b,\infty)$. By the construction it should be the third term of (4.16): the call at the upper barrier, the
denominator $\bar b-K$, and listed $K<\bar b$, restricted in (4.16) to $K$ below the spot. That proof also cites (4.14) where the argument uses (4.12) (p.~601). In \citet[\S7, p.~316]{Hobson2011PP}, the
comparison of model-independent and Black--Scholes hedges for no-touch options is attributed to
reference [18], which in his list is the double-touch paper; the double no-touch paper is [19]. One
discrepancy between versions is not an erratum: the first arXiv version of \citet{CoxObloj2011DT}
(Theorem~2.3.2, case~I) prints a call where the construction buys a put, and both the authors'
revision of 2010 and the published version print the put (Theorem~2.2, case~I, p.~156).

\paragraph{S2.1 The literature searches behind the novelty claim.} An English-language search was run
in September 2026 through bibliographic indexes and publishers' databases, and it was repeated on
2026-10-15 through arXiv (restricted to \texttt{cat:q-fin.*}), OpenAlex and Crossref. The arXiv abstract
queries included \texttt{no-touch}, \texttt{one-touch}, \texttt{double no-touch}, \texttt{barrier} with
\texttt{listed}, with \texttt{model-free} and with \texttt{robust}, \texttt{model-free bounds},
\texttt{superhedg}, \texttt{Skorokhod}, \texttt{discrete monitoring}, \texttt{touching} and
\texttt{martingale optimal transport}; two of them, \texttt{one-touch AND hedge} and \texttt{barrier AND
listed}, returned no q-fin paper at all. OpenAlex was searched by title and abstract and through the
citation graph of \citet{CoxObloj2011DNT}, \citet{CoxObloj2011DT},
\citet{BrownHobsonRogers2001}, \citet{Chen2026empirical}, \citet{CoxObloj2015SPA} and
\citet{OblojUlmer2012}, keeping the 2024--2026 citing titles. SSRN could not be reached and Semantic Scholar was rate-limited. Sources behind the theorems and behind the claims about earlier empirical work were then read at the passages cited; the
bibliography file records, entry by entry, what was read, and some entries were read only in a preprint,
an abstract or a bibliographic record. A Chinese-language search was run on 2026-10-01:
one query through a general web engine on 50ETF option arbitrage and settlement prices returned
thesis-level items and vendor summaries (CNKI, Wanfang and institutional thesis listings) on
parity-arbitrage strategies and volatility trading. None was accessible in full text, so we judged them
by titles and abstracts only, and none of those concerned model-free bounds. The paper's novelty claim is bounded by these two searches.

\section*{S3. Machine-checked and numerical path checks}

In Lean (\texttt{lean/check.sh}, no \texttt{sorry}, axioms $\{$propext, Classical.choice,
Quot.sound$\}$): the one-touch shortfall inequality (\texttt{shortfall\_le\_identity\_up/dn}); the
one-touch finite-model path and price bounds (\texttt{one\_touch\_discrete},
\texttt{one\_touch\_price\_bound\_inf}); the discrete DNT counterexamples and their corrected statements
(\texttt{uH2\_static\_fails}, \texttt{uH3\_static\_fails}, \texttt{dnt\_upper\_II\_discrete},
\texttt{dnt\_lower\_II\_discrete}); and the finite-strike version of \citet[Lemma~3.1,
eq.~(3.5)]{CoxObloj2011DNT} (\texttt{lemma31\_finite}).

For $q$ and $r$, nine of the twelve multi-family inequalities are machine-verified in Lean (no
\texttt{sorry}, only the three classical axioms), at the discrete monitoring layer of the paths. The
verified ones are the five $q$ families ($\overline G^{I}, \overline G^{II}, \overline G^{III},
\underline G_{II}, \underline G_{III}$) and four of the $r$ families ($\overline H^{I},
\overline H^{II}, \overline H^{III}, \overline H^{IV}$), with the touch condition read within the
monitoring window and the dynamic legs in the source's literal form. One of the nine is narrower than
the source: $\overline H^{III}$ takes the rotation equations~(10) as hypotheses, so the substitution
of (12)'s solution into them is not formalised, and the four non-negativity conditions are carried as
assumptions although the source derives them from (9) and~(12). The three $\underline\ell$ families,
$\underline\ell_I$, $\underline\ell_{II}$ and $\underline\ell_{III}$, are checked numerically
only. The $800$ lattice path $\times$ $12$ family scan, with zero violations and a worst excess of
$+2\times10^{-14}$, remains that numerical check, and the checks themselves were verified by mutation
(scaling an upper-bound family by $0.5$ and shifting another by $-0.3$ are both caught). Those three
would stay economically limited even if formalised, because this market quotes the barrier-level
digitals only by interval, as Proposition~4 states. Proposition~1's weak duality has a finite-state
counterpart in Lean as well (\texttt{superhedge\_expect\_le}, \texttt{gains\_zero}): the same
implication on a finite state space. The one-touch price bound's Lean version covers the upper half
only: \texttt{one\_touch\_price\_bound\_inf} asserts the inequality, while attainment of the
supremum, the Az\'ema--Yor embedding of Appendix~A.2 of the paper, is not stated in Lean.
Dominance of the linear program's optimal portfolio between the knots is
verified by dense sampling. Unchecked: the path hypotheses beyond the discrete jump proxy, and the
economic cause of the basis decomposition.

Every implementation error the cross-checks caught moved a number before it was fixed. A
self-consistent but non-maximizing choice of the barrier extension placed a nominal upper bound below a
value an explicit consistent model attained; the chain-outside digital upper bound was wrong and
produced $135$ negative upper bounds; a monotonicity direction was written backwards; and the ``both
sides piecewise linear'' argument fails for payoffs with a digital, so the upper semicontinuous envelope
is needed, without which the linear program is a relaxation rather than a super-replication price.

\section*{S4. Number provenance}

Every number in the paper is generated from a result file by a script. For each block, the table gives the result files (and, for the post hoc analyses, the keys) and the script or test that
recomputes them; \path{tests/prose_repro.py} recomputes a subset before the paper is built, and
\path{report/figs/make_figs.py} recomputes every number that appears in a figure and exits non-zero on a
mismatch.

{\footnotesize
\setlength{\tabcolsep}{4pt}
\begin{longtable}{@{}L{5.4cm}L{5.6cm}L{4.4cm}@{}}
\toprule
Numbers & Result files and keys & Recomputed by \\
\midrule
\endfirsthead
\toprule
Numbers & Result files and keys & Recomputed by \\
\midrule
\endhead
\bottomrule
\endfoot
one-touch distribution: $97{,}155$ episodes, quantiles, zero share, per-chain quantiles &
\path{results/exp4/*/ay_audit.csv}, \path{ay_signed.csv}; \path{results/p2e2/ci.csv} &
\path{make_figs.p2_onetouch_shortfall}; \path{tests/prose_repro.py} \\
clustered intervals, clustering sensitivity, family weights & \path{results/p2e2/ci.csv},
\path{ci_by_und.csv}, \path{summary.json} & \path{tests/p2_test_e2.py} \\
benchmark against the delta hedge: ES10s, both conventions, groups, premium gap, all-cell block &
\path{results/p2e1/summary.json}, \path{main/*/onetouch_bs.csv}, \path{main/*/allcells_bs.csv} &
\path{make_figs.p2_bs_benchmark}; \path{tests/p2_test_e1.py} \\
hold-to-expiry and zero-carry variants of the delta hedge (510050 only: $+0.895$, $0.0044$) &
\path{results/p2e1/hold/510050.SH/}, \path{results/p2e1/main_zc/510050.SH/} & outputs of \path{p2e1_hedge.py}, read directly \\
tail decomposition: shortfall equal to its bound ($98.0\%$), clean crossings and over-hedged episodes
($47.9\%$, $3.6\%$), Sections~5.1 and 5.3 of the paper & \path{results/exp4/*/ay_signed.csv} & direct recomputation from the
listed files \\
LP cap sensitivity and the uncapped share ($39\%$) & \path{results/exp4dntlp_cap0/},
\path{exp4dntlp_cap100/}, \path{exp4dntlp_cap500/}, \path{exp4dntlp_units_cap0/510050.SH/summary.json} &
read directly \\
discretization benchmark: realized p90s, null quantiles & \path{results/p2e3/summary.json},
\path{summary_nulls.npz} & \path{make_figs.p2_e3_nulls}; \path{tests/p2_test_e3.py} \\
screen exclusions by reason ($79\%$ / $88\%$ parity residual) & \path{results/exp1/*/l0.csv}, column \texttt{why} (\texttt{resid}, \texttt{residcarry}) & direct recomputation from the listed files \\
listed strikes on a chain and strikes between the barriers, by period (pooled and 510050) & \path{results/p2e10/summary.json} (\texttt{J10d}, \texttt{n\_strikes\_med}); \path{results/exp4dnt49/*/assumptionA.csv}, columns \texttt{n\_strikes}, \texttt{n\_between} & direct recomputation from the listed files \\
one-touch cap and zero-strike term: counts; premium gap against the premium charged (\Post) & \path{results/p2e1/cap_sensitivity.json} & \path{p2_cap_check.py} \\
one-touch readings recomputed with the cheapest hedge: p90, zero share, ES10, held-out intervals, all-cell block, premium gap (\Post) & \path{results/p2e1c/summary.json}, \path{results/p2e1c/*/rows.csv}, \path{results/p2e1c/gates.json} & \path{p2_ot_corrected.py} (reproduces the archived rows to within $2\times10^{-15}$, the registered intervals and the all-cell readings) \\
CNY~$15$ fee per contract: pooled, ETF and index p90 (\Post) & \path{results/p2e7/fee_cny15.json} & \path{p2_fee_check.py} (formula of \path{p2e7_cost._hstar}) \\
execution timing and costs; the closing-price arm of the program (510050) & \path{results/p2e6/summary.json}, \path{results/p2e7/summary.json},  \path{results/p2e7/lp_close/510050.SH/lp_summary.json} and \path{results/p2e7/lp/510050.SH/lp_summary.json} (\texttt{by\_h.1}) &
\path{tests/p2_test_e6.py}, \path{p2_test_e7.py} \\
dropped touches & \path{results/p2e5/summary.json} & \path{tests/p2_test_e5.py} \\
DNT premises, consistency, continuity, repair, nesting & \path{results/exp4dnt49/*},
\path{exp4dnt49_cons/d3_compare.csv}, \path{results/p2e9/*} & \path{make_figs.p2_dnt_premises},
\path{p2_e9_association}; \path{p2e9_verify.py} \\
dynamic-leg audit & \path{results/p2e4/summary.json} & \path{tests/p2_test_e4.py} \\
conservatism panel: case shares, case-I gap and quantile location, lower gap, $r$ width share; period
bias and its sensitivities & \path{results/p2e8/F/sharp_panel.csv}, \path{results/p2e8/verdict.json}
(\texttt{J8a\_prime}, incl.\ \texttt{sens\_joint}, \texttt{sens\_MH\_D}, \texttt{sens\_LPM\_WCR\_D}),
\path{results/exp4f/rsharp_cont_arm.csv} & \path{make_figs.p2_sharp_vs_conservative};
\path{tests/p2_test_e8.py} \\
period-bias cluster diagnostics: $G$, effective count, top-three share and 90\% interval under both
cluster definitions & \path{results/p2e8/verdict.json} (\texttt{J8a\_prime.diag\_arm\_em},
\texttt{diag\_em\_D}; \texttt{sens\_joint} for the second row's interval) &
\path{tests/p2_test_e8.py} \\
period and volatility & \path{results/p2e10/summary.json} & \path{tests/p2_test_e10.py} \\
the six groups of \Post\ readings (benchmark subsample, timing shares on both samples, distribution
dates, settlement-equals-close shares, influential months, screen thresholds) &
\path{results/p2e1h/h_readings.json}, incl.\ \texttt{sub91119}, \texttt{tshare\_<group>\_<side>\_\{full,sub\}}
(e.g.\ $0.155$ is \texttt{tshare\_index\_up\_sub}) &
\path{p2e1h_review.py}; specification \path{docs/prereg/P2H_spec_frozen.md} \\
spot envelope (E11): p90, zero share, ES10, baselines, timing shares &
\path{results/p2e11/summary.json}, \texttt{groups.<group>.\{p90\_ratio\_true, zero\_share\_true,
es10\_payoff\_true, base\_*\_true, timing\_share\_touched\_true\}} & \path{p2e11_envelope.py --gate
--gate-envelope}; spec \path{P2E11_prereg_frozen_v2.md} \\
E11 premium ratios on the $91{,}117$ episodes; share of episodes triggered on the pricing day &
\path{results/p2e11/*/envelope.csv} merged with \path{results/exp4/*/ay_audit.csv} on
(\texttt{und, date, mat, ratio}), restricted to \texttt{touched\_true \& \textasciitilde through}; ratio
\texttt{premium/premium\_base}; condition $x_0^2\ge b$ (upper) or $x_0^2\le b$ (lower) & direct
recomputation from the listed files (pandas) \\
E11 trigger without the spot event; carry dispersion on $91{,}308$ cells &
\path{results/p2e14/summary.json}, \texttt{env\_trigger\_no\_payoff.all\_both},
\texttt{carry\_magnitudes} & \path{p2e14_prov.py}; spec \path{P2E14_prereg_frozen_v2.md} \\
carry dispersion on the $97{,}153$ touched episodes ($38.0\%$, IQR, median $|c_0|$) &
\path{results/p2e11/*/envelope.csv}, columns \texttt{c0}, \texttt{carry\_touch}, merged as above &
direct recomputation from the listed files \\
carry sign and p10/p90 on $97{,}153$ episodes & \path{results/p2e11/summary.json},
\path{groups.<group>.carry_minus_c0_*}, \path{carry_sign_preserved} & \path{p2e11_envelope.py} \\
realized-volatility nulls (E12) & \path{results/p2e12/v3/summary.json},
\path{groups.<group>.<arm>_<population>_<tp|spc>} for arms W2, W1, W2seg, W2ann252, W2v1, IVM1,
IVM2 & \path{p2e12_realvol.py --layout v3}; spec \path{P2E12_prereg_frozen_v3.md}; v1 readings in
\path{docs/prereg/runs/*E12_v1_code_rerun.log} \\
smile-consistent benchmark (E13) & \path{results/p2e13/summary.json}: \texttt{skew.*}, \texttt{premium.*},
\texttt{smile\_own\_minus\_A.*}, \texttt{smile\_eq\_minus\_A.*}, \texttt{bs\_own\_minus\_A.*},
\texttt{bs\_eq\_minus\_A.*}, \texttt{es10.*}, \texttt{k\_fallback} &
\path{p2e13_smile.py}; spec \path{P2E13_prereg_frozen_v2.md} \\
screen counts by chain; 510050 (A) rate by period; unit-level carry & \path{results/p2e14/summary.json},
\texttt{l0\_per\_chain}, \texttt{a\_rate\_510050}, \texttt{carry\_units} & \path{p2e14_prov.py} \\
size-dependent impact (MS2, S12.1): verdicts, frontier, sensitivities, index and book arms &
\path{results/ms2/summary.json}: \texttt{judgements.<J>.<model>.} \texttt{touch\_month}, \texttt{frontier},
\texttt{descriptive\_readings}, \texttt{sensitivity}, \texttt{index\_arm}, \texttt{book},
\texttt{touch\_day\_weighted\_es10}, \texttt{solver\_check}; gates in
\path{results/ms2/f0.json} & \path{ms2.py --stage confirm}; restated by \path{p2_s12_check.py}
(\path{results/p2s12/summary.json}, \texttt{ms2}) \\
volatility band on the one-touch bound (EXP17, S12.2): feasibility, narrowing, discretization, solver
failures, extrapolation in $h$, the Black--Scholes check and the corrected-grid re-solution
(\texttt{box\_check}, \texttt{grid\_check}, \texttt{node\_check}; run with the project's virtual
environment) & \path{results/exp17/*/ot_confirm.csv}, \path{results/exp17/ot_summary.json};
violation rate from \path{results/exp17/summary_confirm.json} (\texttt{K3}) & \path{exp17_ot.py},
\path{exp17_summary.py ot}; \path{p2_s12_check.py} (\texttt{kot}); re-solution by
\path{p2_s12_kot_node.py} (\path{results/p2s12/kot_node.json}, \path{kot_node_sub.csv}) \\
freeze timestamps and digests & \path{docs/prereg/*.sha256}, \path{docs/prereg/HREG.tsv} and the frozen
copies & \path{tests/p2_prereg_check.py}; \path{tools/hregister.py verify} \\
\end{longtable}}

\section*{S5. Sensitivities and supporting readings}

\paragraph{S5.1 The cap of the linear program.} On 510050, caps of $100/200/500$ give $18/49/235$
negative upper bounds and $444/812/1{,}504$ inverted cells, with median upper value
$0.9219/0.9077/0.8794$; with no cap $39\%$ of cells are unbounded and fall back to the trivial value.
The LP upper bound is therefore the cost of the cheapest dominating portfolio of at most $200$
contracts per leg. The reproduction gate of the cost experiment reproduces the cap-$200$ column bit for
bit; the other two are reported without that gate.

\paragraph{S5.2 Cost curves.} The pooled p90 of the one-touch tail is $0.1924$ at $h=0$, $0.1939$ at
$h=0.5$, $0.1956$ at $h=1$ and $0.1989$ at $h=2$ ticks per leg; a movement of $0.02$ needs about $6.5$
ticks. A proportional cost of $1\%$ gives $0.2119$.

\paragraph{S5.3 The $r$ upper bound on a refined candidate grid.} Refining the candidate grid beyond the
listed strikes changes nothing for $q$ once the barrier-snap correction is applied; the $r$ upper bound
changes on $2{,}893$ rows ($1.8\%$), by at most $0.133$.

\paragraph{S5.4 Contract units.} Where the exchange lists dividend-adjusted contracts of unit
$\ne10{,}000$ alongside standard ones, pricing them with their own unit changes the LP readings by at
most $2\%$, since the unit enters only through the position cap.

\paragraph{S5.5 The split.} Six split or conversion events were detected in the panel, and one falls
inside an option's life (159922, 2024-12-02, one for $2.5$ with a cash distribution). Later prices are
carried back to the pricing day's share unit; using the exchange's contract factor instead changes
159922's gap share from $0.202$ to $0.198$ and leaves every reading unchanged. Those $53$ episodes whose window contains the split are excluded from the distribution-date count of S5.11.

\paragraph{S5.6 The dropped touches.} Of the $1{,}781$ touches without an admissible call/put pair,
$1{,}773$ are first touches on the expiry day, where the forward equals the settlement price and can be filled exactly. The other eight fall on other days, and their forward is the previous trading day's
synthetic forward scaled by the change in the underlying's close, $F_s=S_c\,F_{s-1}/S_{s-1}$
(\path{p2e5_nosyn.py}, method \texttt{GAP}). Filled in, $0.287$ of them lie
above the kept sample's p90 (wild cluster restriction interval $[0.211,0.359]$), against the $0.10$ a
no-selection null gives; $0.360$ on the ETFs and $0.167$ on the index chains. Pooling them moves the
payoff-unit p90 from $0.148$ to $0.151$ and the ES10 from $0.265$ to $0.278$. Their touch days have a
slightly larger range and absolute return than the kept sample's (median range $0.0184$ against
$0.0166$; median absolute return $0.0122$ against $0.0104$), and none has an absolute return of $9.5\%$
or more, against $275$ such days in the kept sample.

\paragraph{S5.7 The benchmark arms on a seen chain, and a level comparison.} On 510050, holding the
delta position to expiry instead of closing it at the touch raises the model-price difference in ES10
from $+0.057$ to $+0.895$; replacing the carried drift by zero changes the arm differences by at most
$0.0044$. For scale only: \citet{OblojUlmer2012}, Table~1, report for the Black--Scholes panel a $99\%$ CVaR of $0.38$ for the
delta strategy and $0.26$ for the robust one at $250$ rebalancing steps (their other panels in that table give
larger gaps); the objects and the risk measure
differ from ours. Page and table numbers for that paper are those of the 2011 working
paper.

\paragraph{S5.8 The Black--Scholes price against the LP upper bound.} Pricing the DNT with a flat
at-the-money Black--Scholes volatility gives $\pi_{BS}\le P_{\text{upper}}$ on $86.1\%$ of the
$53{,}592$ cells, against a frozen expectation of at least $99\%$. That reading is descriptive; it is not evidence that the bounds are loose, because a flat-volatility price is not the model the bound is
conservative against.

\paragraph{S5.9 The four events on a refined barrier grid.} Four events ($p,q,\tilde q,r$) on nine barrier pairs, and each check runs on its own sample. Over $160{,}083$ cells every event
carries a lower and an upper bound, and the three-event lower inequality $\underline q+\underline{\tilde
q}+\underline r\le1$ is violated in no cell. The four-event lower sum $\underline p+\underline
q+\underline{\tilde q}+\underline r\le1$ and the four-event upper sum $\ge1$, with the conservative end of $p$, are checked on the
$17{,}459$ diagonal rows on which the premises of the double-no-touch bounds hold, with no violation.
Inequalities lower $\le$ upper for $q$, $\tilde q$ and $r$ are checked on the $112{,}986$ rows whose
chains pass the regularity screen, with no violation. On a refined grid --- the lower barrier moved in
steps of one quarter of the median strike spacing, on the first $40$ units of each chain, $6{,}177$
unit-by-barrier points --- the three-event lower inequality and lower $\le$ upper for $q$ and $r$ have no
violation. Three of the $q$ families coincide with objects computed elsewhere --- the one-touch bound, the
second term of the DNT upper bound, and the gambler's-ruin constant
$(1-\underline b)/(\bar b-\underline b)$ --- and serve as implementation cross-checks.

\paragraph{S5.10 The one-touch distribution by underlying.} Percentile cluster intervals on the
calendar expiry month, premium units, touched panel. Descriptive: the effective number of clusters is
below ten for all but three chains (159919, 000300, 000852), so no interval here is a test. Quantile columns are from \path{results/a2b2_tail.csv} (rows \texttt{A2$'$}), the intervals and
$g_{\rm eff}$ from \path{results/p2e2/ci_by_und.csv}.

\begin{center}
\footnotesize
\begin{tabular}{@{}lrrrrrr@{}}
\toprule
underlying & episodes & median & p75 & p90 (90\% CI) & p95 & $g_{\rm eff}$ \\
\midrule
510050 & 14{,}900 & 0.000 & 0.091 & 0.207 (0.187--0.230) & 0.332 & 3.77 \\
510300 & 3{,}925 & 0.000 & 0.059 & 0.146 (0.122--0.176) & 0.242 & 6.53 \\
159919 & 6{,}290 & 0.002 & 0.074 & 0.161 (0.138--0.188) & 0.249 & 12.48 \\
000300 & 27{,}633 & 0.000 & 0.080 & 0.180 (0.161--0.201) & 0.273 & 12.86 \\
000852 & 9{,}869 & 0.000 & 0.122 & 0.270 (0.231--0.315) & 0.396 & 10.58 \\
510500 & 1{,}080 & 0.000 & 0.044 & 0.159 (0.098--0.218) & 0.284 & 2.82 \\
159915 & 4{,}353 & 0.000 & 0.081 & 0.185 (0.152--0.215) & 0.313 & 4.86 \\
159922 & 910 & 0.000 & 0.085 & 0.216 (0.168--0.281) & 0.346 & 6.61 \\
159901 & 5{,}962 & 0.000 & 0.078 & 0.186 (0.162--0.210) & 0.311 & 7.30 \\
000016 & 10{,}281 & 0.004 & 0.083 & 0.201 (0.170--0.250) & 0.336 & 4.91 \\
588000 & 5{,}349 & 0.000 & 0.063 & 0.161 (0.145--0.186) & 0.285 & 2.94 \\
588080 & 6{,}603 & 0.000 & 0.065 & 0.167 (0.145--0.196) & 0.304 & 7.44 \\
\bottomrule
\end{tabular}
\end{center}

\paragraph{S5.11 The sample without the pricing-day crossings, and distribution dates (\Post).} The
values are recomputed by \path{p2e1h_review.py}. ``Timing share'' here is the median of timing$/$gap
over all positive-gap episodes of each group, a different population from the tail decile on which
Section~5.3 of the paper quotes $0.873$ and $0.396$.

\begin{center}
\footnotesize
\begin{tabular}{@{}lrrl@{}}
\toprule
reading & touched panel & benchmark sample & note \\
\midrule
episodes & 97{,}155 & 91{,}119 & the difference is the $6{,}036$ crossings \\
pooled p90, premium units & 0.1924 & 0.1862 & \\
zero-shortfall share & 0.515 & 0.5375 & \\
ES10, payoff units & 0.2648 & 0.2511 & \\
timing share, ETFs & 0.644 & 0.683 & positive-gap episodes \\
timing share, index chains & 0.225 & 0.395 & \\
timing share, index upside & 0.027 & 0.155 & where the crossings sit \\
distribution date in window & 9{,}306 & --- & $9.6\%$ of episodes, $18.8\%$ of the ETF ones \\
pooled p90 without those & 0.1963 & --- & against $0.1924$ \\
\bottomrule
\end{tabular}
\end{center}

\paragraph{S5.12 Assumption (A) within a single chain.} 510050 supplies $96.7\%$ of the early
period's episodes ($97.7\%$ of its premise-panel cells) and $7.3\%$ of the late period's episodes, so it is the one chain on which the period comparison
of the premise rate is not dominated by composition; 000300, 159919 and 510300 have a few early cells.
On 510050 the rate is $23.6\%$ of $4{,}653$ cells before 2020 and $51.3\%$ of $4{,}203$ after, against
the pooled $24.2\%$ and $77.7\%$. Post hoc (E14), without an interval.

\paragraph{S5.13 Period and volatility (E10).} The period reading on 510050 is $-0.019$ in payoff units
($-0.055$ to $0.011$; \Desc), and the panel version $-0.019$ ($-0.054$ to $0.007$; \Post); both are
inconclusive. A within-cell regression of the payoff-unit p90 on the realized-volatility quartile
gives $-0.009$ ($-0.016$ to $-0.003$; \Post, S1.2); the ratio-unit, unit-clustered slope it replaced
gives $-0.0162$ ($-0.0295$ to $-0.0058$), and the original unstandardized quartile comparison has p90s
$0.2200/0.1904/0.1778/0.1865$, not monotone. The group table by underlying is in
\path{results/p2e10/summary.json} under \texttt{J10a\_by\_und\_D}.

\paragraph{S5.14 Period bias in the case-I share: sensitivities.} Its confirmatory reading (Section~7
of the paper) is $+0.0015$ $[-0.028,0.030]$. Three pre-registered descriptive sensitivities agree that
it is inconclusive. A joint resampling of the clusters shared between the two arms gives
$[-0.031,0.028]$ ($0.45\%$ of replications lose a chain-arm); a Mantel--Haenszel weighting of the
within-chain differences \citep{GreenlandRobins1985} gives $+0.0072$ $[-0.021,0.037]$; and a linear
probability model with chain fixed effects and a chain-by-arm interaction, with a wild cluster
restriction bootstrap on $132$ expiry-month clusters, gives $[-0.028,0.030]$.

Which cluster to use is an analyst choice. Under both definitions the five-state verdict is the same;
only the label changes. In the second row the interval is the joint resampling above, which is the same
percentile bootstrap with the expiry month as the cluster:

{\footnotesize
\begin{center}
\setlength{\tabcolsep}{4pt}
\begin{tabular}{@{}lrrrlll@{}}
\toprule
cluster definition & $G$ & eff.\ count & top-three share & 90\% interval & label & verdict \\
\midrule
arm $\times$ expiry month & $188$ & $10.87$ & $0.448$ & $[-0.028,0.030]$ & \Preg & inconclusive \\
expiry month alone & $132$ & $9.75$ & $0.494$ & $[-0.031,0.028]$ & \Desc & inconclusive \\
\bottomrule
\end{tabular}
\end{center}}

Applied to the first definition, the effective-count rule keeps the reading's pre-registered
label; under the second it would have been downgraded to descriptive. Analyst freedom moves the label,
not the verdict.

\paragraph{S5.15 The spot envelope (E11, \Post).} We reprice the hedge at the worst-case constant
barrier $\beta_{\pm}=b\max/\min(1,1/x_0)$ that dominates the spot-barrier event and is audited against
the spot event itself, on the $91{,}117$ episodes touched by the true event and not through at
inception; the baseline is recomputed on the same episodes. Premium units except the ES10 (payoff
units); the timing share is over positive-gap episodes, as in S5.11. The premium ratio is the median of the envelope premium over the unenveloped premium on the same episodes (S4).

\begin{center}
\footnotesize
\setlength{\tabcolsep}{4pt}
\begin{tabular}{@{}lrrrrrrr@{}}
\toprule
group & episodes & premium ratio & p90 & baseline p90 & zero share (baseline) & ES10 & timing share \\
\midrule
all, both sides & 91{,}117 & 1.0063 & 0.159 & 0.186 & 0.547 (0.538) & 0.232 & 0.54 \\
ETF, upside & 22{,}659 & 1.000 & 0.162 & 0.171 & 0.567 (0.565) & 0.233 & 0.82 \\
ETF, downside & 25{,}429 & 1.018 & 0.167 & 0.186 & 0.512 (0.501) & 0.258 & 0.53 \\
index, upside & 20{,}195 & 1.047 & 0.183 & 0.254 & 0.446 (0.420) & 0.240 & 0.06 \\
index, downside & 22{,}834 & 1.000 & 0.116 & 0.129 & 0.655 (0.655) & 0.185 & 0.78 \\
\bottomrule
\end{tabular}
\end{center}

Baseline ES10 is $0.251$ pooled and the baseline timing share on the index upside $0.155$. The envelope's trigger condition already holds at the pricing day ($x_0^2\ge b$ on an upper barrier)
on $8.6\%$ of these episodes ($21.7\%$ on the index upside), and the forward leg is then usually traded on
the first day of the window.
Over all $99{,}804$ envelope-triggered cells, the envelope triggers while the spot event does not occur
on $2.46\%$ ($2{,}457$ cells; $5.9\%$ of index-upside triggers), with a mean shortfall of $0.0006$ in
payoff units and a positive shortfall on $0.24\%$ of them. Reproduction gates: with the envelope
switched off the script reproduces the archived baseline on $97{,}155$ rows to $8.9\times10^{-16}$, and
the envelope premiums on $178{,}637$ rows to $4.4\times10^{-16}$.

\paragraph{S5.16 The carry at pricing and at the trigger (\Post).} For each touched episode the
annualized carry implied by the pricing-day parity forward, $c_0=-\ln x_0/\tau_0$, is compared with the
carry implied at the envelope trigger day, $c_s=\ln(F_s/S_c)/\tau_s$ (the trigger day and the touch day
differ when $x_0\ne1$). Difference $c_s-c_0$, per year:

\begin{center}
\footnotesize
\begin{tabular}{@{}lrrrr@{}}
\toprule
group & episodes & median & p10 / p90 & same sign \\
\midrule
all touched & 97{,}153 & $-0.0003$ & $-0.043$ / $+0.028$ & $0.797$ \\
ETF & 49{,}370 & $-0.0006$ & $-0.046$ / $+0.023$ & $0.765$ \\
index chains & 47{,}783 & $0.0000$ & $-0.040$ / $+0.033$ & $0.830$ \\
index upside & 24{,}614 & $+0.0018$ & $-0.021$ / $+0.037$ & $0.846$ \\
\bottomrule
\end{tabular}
\end{center}

The sign is stable but the level is not. On the same $97{,}153$ episodes the interquartile range of the
difference is $[-0.012,+0.009]$ a year against a median $|c_0|$ of $0.020$, and $38.0\%$ of the episodes
move by more than $|c_0|$; on the $91{,}308$ episodes not through at inception (the $91{,}117$ of the
benchmark sample and $191$ cells without a synthetic forward) the corresponding numbers are $[-0.013,+0.010]$, $0.018$ and $40.5\%$ (S4). When the residual life at the trigger is short,
$\ln(F_s/S_c)/\tau_s$ amplifies settlement-price noise, which is one reason to read the difference by
quantiles.

\paragraph{S5.17 The realized-volatility nulls (E12, \Post).} Rerun with the diffusion volatility set to a realized volatility, the M1 null of E3 takes W2, from the sixty trading days before the pricing
day (no look-ahead), or W1, from the unit's own window (look-ahead, since the window being tested
enters the estimate). Closes are split-adjusted, and the daily standard deviation is annualized by the
unit's simulation step $dt=\tau/n_{\rm d}$, so the simulated per-step variance equals the realized daily
variance. ``Full'' is the population of the pre-registered null; ``restricted'' keeps the units with at
least ten closes in the window, on which W1 is defined (ETF $75{,}690$ of $91{,}860$ cells, index
$72{,}020$ of $78{,}516$), and was adopted as a reported population only after its direction had been
seen (S1.3). Null columns are the $[2.5\%,97.5\%]$ quantiles of $500$ replicate panels; $\Pr$ is the
share of null panels at or above the realized value; a reading is ``below'' when $\Pr\ge0.975$ and
``above'' when $\Pr\le0.025$. Specification \path{P2E12_prereg_frozen_v3.md}; output
\path{results/p2e12/v3/summary.json}.

\begin{center}
\footnotesize
\setlength{\tabcolsep}{4pt}
\begin{tabular}{@{}llllrrl@{}}
\toprule
statistic & group & null & population & null $[2.5\%,97.5\%]$ & realized & $\Pr$ (reading) \\
\midrule
timing p90 & ETF & W2 (primary) & full & $[0.1648,0.1835]$ & 0.1600 & 0.998 (below) \\
with basis & ETF & W2 (primary) & full & $[0.1652,0.1885]$ & 0.1797 & 0.298 (inside) \\
timing p90 & index & W2 (primary) & full & $[0.1327,0.1514]$ & 0.1333 & 0.972 (inside) \\
with basis & index & W2 (primary) & full & $[0.1760,0.2254]$ & 0.1936 & 0.680 (inside) \\
\midrule
timing p90 & ETF & W2 & restricted & $[0.1378,0.1534]$ & 0.1439 & 0.686 (inside) \\
with basis & ETF & W2 & restricted & $[0.1440,0.1660]$ & 0.1681 & 0.006 (above) \\
timing p90 & index & W2 & restricted & $[0.1215,0.1384]$ & 0.1246 & 0.908 (inside) \\
with basis & index & W2 & restricted & $[0.1659,0.2133]$ & 0.1857 & 0.584 (inside) \\
\midrule
timing p90 & ETF & W1 (diagnostic) & restricted & $[0.1409,0.1599]$ & 0.1439 & 0.904 (inside) \\
with basis & ETF & W1 (diagnostic) & restricted & $[0.1427,0.1656]$ & 0.1681 & 0.010 (above) \\
timing p90 & index & W1 (diagnostic) & restricted & $[0.1230,0.1404]$ & 0.1246 & 0.942 (inside) \\
with basis & index & W1 (diagnostic) & restricted & $[0.1656,0.2090]$ & 0.1857 & 0.522 (inside) \\
\midrule
timing p90 & ETF & GBM, implied & restricted & $[0.1456,0.1607]$ & 0.1439 & 0.984 (below) \\
timing p90 & ETF & Merton, implied & restricted & $[0.1236,0.1380]$ & 0.1439 & 0.000 (above) \\
with basis & ETF & GBM, implied & restricted & $[0.1500,0.1729]$ & 0.1681 & 0.120 (inside) \\
with basis & ETF & Merton, implied & restricted & $[0.1332,0.1528]$ & 0.1681 & 0.000 (above) \\
timing p90 & index & GBM, implied & restricted & $[0.1316,0.1484]$ & 0.1246 & 1.000 (below) \\
timing p90 & index & Merton, implied & restricted & $[0.1096,0.1253]$ & 0.1246 & 0.042 (inside) \\
\bottomrule
\end{tabular}
\end{center}

A final block places the pre-registered implied-volatility nulls on the restricted population, so
that the population effect can be separated from the calibration effect: on the restricted cells the
ETF timing tail is below the GBM null and above the Merton null, inside neither. On the full
population the ETF timing tail is below the W2 null under every annualization convention, while the
index reading depends on the convention:

\begin{center}
\footnotesize
\begin{tabular}{@{}lrr@{}}
\toprule
W2, full population, timing p90: annualization & ETF $\Pr$ & index $\Pr$ \\
\midrule
unadjusted closes, $\sqrt{252}$ (the v1 specification) & 1.000 & 0.980 \\
split-adjusted, $\sqrt{252}$ & 1.000 & 0.980 \\
split-adjusted, trading-day density of the estimation window (v2) & 0.988 & 0.848 \\
split-adjusted, simulation step (v3, primary) & 0.998 & 0.972 \\
\bottomrule
\end{tabular}
\end{center}

\paragraph{S5.18 The smile-consistent benchmark (E13, \Post).} Here the classical arm is repriced and delta-hedged at the implied volatility of the listed option nearest each barrier. ES10 differences (smile arm minus model-free, payoff units) are on the nine held-out chains ($45{,}338$ episodes), with
paired calendar-expiry clustered $90\%$ intervals; the premium gap, bound minus classical price in
payoff units, is on the $91{,}119$ episodes of the benchmark sample. E13's script recomputes the flat-arm column with its own resampling, so its percentile intervals differ slightly from the
confirmatory ones of Table~5 of the paper, which are the reference.

\begin{center}
\footnotesize
\begin{tabular}{@{}L{6.6cm}L{3.6cm}L{3.9cm}@{}}
\toprule
quantity & flat at-the-money arm & barrier-strike arm \\
\midrule
$\sigma$ relative to the at-the-money one (median; share above) & 1.000 & 1.009; $66.0\%$ \\
premium gap, median & 0.0722 & 0.0639 \\
share of the pooled median gap removed & --- & $11.5\%$ (per-cell median $1.7\%$) \\
ES10 difference, equal premium, percentile & $-0.0252$ $[-0.0497,-0.0001]$ & $-0.0370$ $[-0.0583,-0.0156]$ \\
ES10 difference, equal premium, studentized & $-0.0252$ $[-0.0490,0.0019]$ & $-0.0370$ $[-0.0581,-0.0133]$ \\
ES10 difference, own model price, percentile & $+0.0372$ $[0.0109,0.0632]$ & $+0.0080$ $[-0.0155,0.0307]$ \\
ES10 difference, own model price, studentized & $+0.0372$ $[0.0119,0.0651]$ & $+0.0080$ $[-0.0156,0.0321]$ \\
ES10 level, own model price (model-free arm $0.264$) & 0.301 & 0.272 \\
ES10 level, equal premium & 0.238 & 0.227 \\
\bottomrule
\end{tabular}
\end{center}

At a barrier the strike used is the nearest listed one on the required side; when no strike is listed
beyond the barrier, the fallback is the nearest listed strike anywhere, which lies inside the barrier.
This happens on $1{,}196$ cells ($1.3\%$, of which $1{,}020$ on 510050), where $|K/B-1|$ has median
$1.1\%$, p90 $2.7\%$ and maximum $11.9\%$. That arm moves the premium and the delta together, so the
movement of the model-price difference from $0.037$ to $0.008$ is not decomposed and has no paired
interval.

\paragraph{S5.19 Influential expiry months (\Post).} Share of the episodes above the pooled p90 that
each month carries, against $0.7\%$ under perfect balance: December 2023 $4.3\%$, July 2025 $3.9\%$,
September 2025 $3.7\%$, September 2023 $3.7\%$, August 2025 $3.3\%$. The three heaviest months hold
$7.4\%$ of the episodes, and removing them moves the pooled p90 from $0.192$ to $0.186$. 2015 months are not among the heaviest, because most of the panel post-dates them.

\paragraph{S5.20 Clustering alternatives and the screen's thresholds.} The pooled one-touch p90 is
$0.1924$ under every clustering; what changes is the interval (percentile, premium units).

\begin{center}
\footnotesize
\begin{tabular}{@{}lrrr@{}}
\toprule
cluster unit & clusters & $90\%$ interval & width \\
\midrule
calendar expiry month (primary) & 136 & $[0.1785,\,0.2108]$ & 0.032 \\
touch month & 139 & $[0.1749,\,0.2128]$ & 0.038 \\
three consecutive expiry months & 47 & $[0.1764,\,0.2141]$ & 0.038 \\
pricing-day/expiry unit & 17{,}353 & $[0.1897,\,0.1954]$ & 0.006 \\
\bottomrule
\end{tabular}
\end{center}

Resampling the unit instead of the month narrows the interval about $5.6$-fold. Applying the recorded
screen diagnostics under other thresholds (\Post) gives a pooled pass rate of $10.4\%$ at a parity
residual of ten ticks, $27.9\%$ at twenty (the screen used) and $49.9\%$ at forty, while widening the
discount-factor band to $[0.90,1.05]$ changes the rate by less than $0.1$ point: the residual is the
binding constraint.

\paragraph{S5.21 Settlement prices that are closing prices (\Post).} Share of traded contract-days
(volume at least one) whose settlement price equals the closing price within half a tick, over
$2{,}098{,}263$ contract-days: 000016 $33.3\%$, 000300 $39.2\%$, 000852 $41.5\%$, 159901 $41.0\%$, 159922
$41.8\%$, 159919 $42.9\%$, 159915 $54.2\%$, 510500 $54.9\%$, 588080 $50.6\%$, 510300 $60.6\%$, 510050
$63.6\%$, 588000 $63.7\%$; pooled $48.9\%$. The remainder are the exchange's formula prices.

\paragraph{S5.22 The continuity premise and the second dynamic leg.} The DNT upper bound needs the
path not to jump across a barrier; the source's argument is informal and written for the all-strikes
bound. Daily bars show a gap day (open beyond a barrier, previous close inside) on $29.3\%$ of (A)
cells pooled ($16.7\%$ on 000016, $36.7\%$ on 000300). The premise fails often but matters rarely: $T_1$, which needs no path hypothesis, is the smallest of
the three upper terms on $76$--$98\%$ of (A) cells. Replacing the bound by $T_1$ on the cells with an
observed gap day raises it on only $0.00$--$1.57\%$ of (A) cells by chain ($0.27\%$ pooled). The linear program
selects the static family $H^{I}$ on $88.9\%$ of cells. The Lean counterexamples of S3 localize what continuity
does: the discrete static inequalities fail exactly on a jump term, while the lower bound survives a
discrete crossing, which matches the per-direction map of Table~3 of the paper. The path audit covers
both dynamic families. On the $643$ cells where a dynamic leg is exercised and can be valued, the
closure inequality $\text{shortfall}\le\max(0,\text{gap}+\text{carry})$ holds on every cell, which is
an algebraic consequence of the definitions. On the $611$ cells where the $\overline H^{III}$ buy leg
fires, $31.9\%$ carry a positive shortfall with a p90 of $0.307$ of the premium, almost all of it a
negative timing term (the buy leg fires on $635$ cells, of which $611$ can be valued; the p90 is computed on
$609$ of them, two having a negative premium). Those $643$ cells are $1.2\%$ of the $53{,}592$-cell panel (\Post).

\paragraph{S5.23 Execution, cost and selection sensitivities.} The timing and selection rows are post
hoc (E6, E5); the cost rows are pre-registered descriptive readings of E7. The timing block
is a shift in ES10 in payoff units; the cost block reports the pooled p90 in premium units; the
selection block reports a proportion and a payoff-unit p90. S5.24 carries the cost arm of the linear program.

\begin{center}
\scriptsize
\setlength{\tabcolsep}{3.2pt}
\begin{tabular}{@{}L{1.1cm}L{4.4cm}L{3.4cm}L{2.6cm}L{3.6cm}@{}}
\toprule
block & variant & point & 90\% interval & reading \\
\midrule
timing & next-day settlement & $+0.0747$ & $[0.0605,\,0.0892]$ & beyond $+\delta$ ($\delta=0.05$) \\
       & next-day open with basis ratio & $+0.0266$ & $[0.0196,\,0.0338]$ & equivalent and nonzero \\
       & touch-day spot close & $-0.0604$ & $[-0.0732,\,-0.0474]$ & nonzero, not beyond $\delta$ \\
       & next-day spot open (upper bound) & $-0.0330$ & $[-0.0462,\,-0.0199]$ & equivalent and nonzero \\
\midrule
cost & pooled p90, $h=0$ / $0.5$ / $1$ / $2$ ticks & 0.1924 / 0.1939 / 0.1956 / 0.1989 & & flat in $h$ \\
     & ticks to move the p90 by $0.02$ & $6.5$ & & CNY 6.5 (ETF) / 130 (index) \\
     & pooled p90 at the venue price quantiles & $0.1976$ (p50) / $0.2610$ (p75) & & the price matters more than the cost \\
\midrule
dropped & share of filled episodes above the kept p90 & $0.287$ & $[0.211,\,0.359]$ & beyond $\delta$; $1.8\%$ of episodes \\
        & pooled payoff-unit p90 after filling them in & $0.1482\to0.1512$ & & small aggregate effect \\
\bottomrule
\end{tabular}
\end{center}

\paragraph{S5.24 The repair stratification and the cost residual.} The first block separates the
theorem from the measurement: on chains whose instruments carry no static arbitrage the nesting is
required by weak duality. ``No static arbitrage'' is a sufficient condition checked on the instrument
set (the convex envelope equals the raw chain, the first slope is at least $-1$, and the parity
residual at the forward is zero); the stratification by it is post hoc. The second block is the
confirmatory association (J9-a$'$). A third block is descriptive because the anomalies concentrate in
a few expiry months.

\begin{center}
\scriptsize
\setlength{\tabcolsep}{3.2pt}
\begin{tabular}{@{}L{5.4cm}rrrL{4.4cm}@{}}
\toprule
\multicolumn{5}{@{}l@{}}{\emph{nesting of the two finite-strike routes, common cells ($38{,}926$)}}\\
stratification & cells & nested & $>10^{-2}$ & reading \\
\midrule
all common cells & 38{,}926 & 54.3\% & 14{,}088 & the measurement \\
chains passing the regularity screen & 26{,}253 & 79.2\% & 2{,}492 & \\
$\wedge$ no static arbitrage in the instrument set & 19{,}868 & 100.0\% & 0 & weak duality, numerically \\
$\wedge$ not free of static arbitrage & 6{,}385 & 14.3\% & 2{,}492 & \\
repaired chains (three methods) & 38{,}919 & 100.0\% & 0 & weak duality, as required \\
\midrule
\multicolumn{5}{@{}l@{}}{\emph{repair size and the association with the raw violation}}\\
method & median & p90 & maximum & units \\
\midrule
support function & 0.80 & 4.55 & 127.3 & ticks \\
$L^{1}$ & 0.97 & 4.74 & 123.7 & ticks \\
$L^{\infty}$ & 0.50 & 2.50 & 63.7 & ticks \\
\midrule
Spearman(violation, repair) & \multicolumn{2}{r}{0.864} & \multicolumn{2}{l}{$19{,}007$ cells, $109$ clusters, \Preg} \\
median repair difference & \multicolumn{2}{r}{$4.62\times10^{-5}$} & \multicolumn{2}{l}{$\approx0.97$ tick, $90\%$ CI $[4.11,4.93]\times10^{-5}$} \\
\midrule
\multicolumn{5}{@{}l@{}}{\emph{the same comparison under one tick of cost, ten chains, $30{,}483$ cells}}\\
negative upper bounds & 96 & & & one tick does not remove them \\
inversions $\overline P<\underline P$ & 133 & & & $0.44\%$; all on chains with repair $>1$ tick \\
effective clusters & 1.5 & & & top-three share $0.91$; downgraded to \Desc \\
\midrule
\multicolumn{5}{@{}l@{}}{\emph{closing against settlement prices, 510050, one tick of cost, $9{,}087$ cells (\Desc)}}\\
negative upper bounds & 123 & & & $31$ at settlement prices \\
inversions $\overline P<\underline P$ & 293 & & & $125$ at settlement prices \\
\bottomrule
\end{tabular}
\end{center}

\paragraph{S5.25 Computation.} Linear programs are one per cell and per repair, over the listed
strikes, the barrier knots and the $1.5K_{\max}$ column. They were solved by Gurobi in dual simplex at
feasibility and optimality tolerances of $10^{-9}$, single-threaded: version 13.0.3 on a workstation
and 11.0.0 on the Imperial College cluster, whose readings agree at the verdict level on the gate runs
(\path{docs/EXP2.md}, appendix; \path{docs/EXP4C.md}). A failed or infeasible solve is re-solved
under HiGHS; a cell is called infeasible only when both solvers agree. The simulated arm of E3 draws
five hundred replicate panels under each of two models, with jump times simulated exactly and the
within-day extremes of the jump model taken from the Brownian bridge in closed form.

\section*{S6. The atom-jump experiment}

Remark~4.3(i) of \citet{CoxObloj2015SPA} observes, without proof and by analogy with $p$, that the
sharp upper bound on $q$ can jump only if the marginal has an atom at the lower barrier and case~I
holds.
We pre-registered a detector: on a barrier grid with step one quarter of the strike spacing, flag a
jump of the sharp bound between adjacent grid points, then test whether the jump positions match the
atoms. The detector passes its positive control, finding every jump of an atomic synthetic marginal,
and fails its negative control: on a marginal with a genuine density, where the theory predicts no
jump, it flags $18$ of $18$ sampled regions at the frozen threshold and $14$ of $18$ at a recalibrated
one. With a detector that fails its negative control, the panel match rate $0.807$ is indistinguishable
from the null base rate $0.810$, and the reading is \emph{no finding}. The cause is a design defect: on
a grid of step one quarter of the strike spacing, ``some atom within one step'' is almost always true.
A post hoc squeeze check, evaluating the sharp bound on both sides of an atom, moves in the predicted
directions --- no jump above $10^{-5}$ at the $6{,}863$ sampled non-atomic points, and a lower-bound jump
above $10^{-5}$ in $6{,}959$ of $6{,}962$ crossings of an atom at the upper barrier --- but its random
points are not reproducible across runs. It is therefore reported for direction only. The prediction is not
tested, not rejected.

\section*{S7. The premise screen}

The screen is applied per pricing day and expiry to the whole chain, before any structural work. It uses
the two legs' settlement prices of the day and nothing else; no barrier, bound or estimator of the paper
enters it. The implementation is \texttt{exp1\_scan.l0\_fit}. For a pricing day $t$ and expiry month:

\begin{enumerate}\setlength{\itemsep}{1pt}
\item keep the strikes at which \emph{both} a call and a put traded at least ten contracts that day;
\item require at least three such strikes, otherwise exclude the unit (reason \texttt{pairs});
\item form $y_i=C(K_i)-P(K_i)$ and estimate the parity line by Theil--Sen: $\hat D$ is minus the median
of the pairwise slopes $(y_j-y_i)/(K_j-K_i)$, $\hat D\hat F$ is the median of $y_i+\hat D K_i$, and
$\hat F=\hat D\hat F/\hat D$;
\item exclude the unit if the largest absolute residual $\max_i|y_i-(\hat D\hat F-\hat D K_i)|$ exceeds
twenty minimum ticks, or if $\hat D\notin[0.95,1.02]$ (reasons \texttt{resid}, \texttt{carry}).
\end{enumerate}

Units that fail are dropped before any barrier is chosen, so the screen cannot be tuned to a barrier. It
has no monotonicity, convexity or butterfly clause: the screened chain carries no guarantee of shape,
and the size of the repair it needs (Section~6 of the paper) is the relevant measure. Counts by chain
(\path{results/p2e14/summary.json}, \texttt{l0\_per\_chain}):

\begin{center}
\footnotesize
\setlength{\tabcolsep}{4pt}
\begin{tabular}{@{}lrrr@{\qquad}lrrr@{}}
\toprule
chain & screened & passed & rate & chain & screened & passed & rate \\
\midrule
510050 & 11{,}284 & 3{,}143 & 27.9\% & 159915 & 3{,}876 & 834 & 21.5\% \\
510300 & 6{,}536 & 790 & 12.1\% & 159922 & 3{,}876 & 206 & 5.3\% \\
159919 & 6{,}512 & 1{,}194 & 18.3\% & 159901 & 3{,}656 & 1{,}144 & 31.3\% \\
000300 & 9{,}804 & 4{,}981 & 50.8\% & 000016 & 5{,}454 & 2{,}436 & 44.7\% \\
000852 & 6{,}054 & 1{,}576 & 26.0\% & 588000 & 3{,}196 & 1{,}020 & 31.9\% \\
510500 & 3{,}876 & 194 & 5.0\% & 588080 & 3{,}196 & 1{,}256 & 39.3\% \\
\midrule
pooled & 67{,}320 & 18{,}774 & 27.9\% & & & & \\
\bottomrule
\end{tabular}
\end{center}

\section*{S8. Coverage of the inference}

The interval methods were chosen on a simulation (\path{docs/lit/P2_EXP_LIT_CHECK_2.md}, \S1.2--1.4).
We resampled clusters from the pseudo-population of $97{,}155$ episodes in $136$ expiry-month clusters,
$1{,}000$ outer replications with $2{,}000$ bootstrap draws each, an iterated bootstrap \citep{Hall1992},
and measured the coverage of nominal $90\%$ intervals (Monte Carlo standard error about $0.01$). The methods measured were the percentile bootstrap for
quantiles, the
percentile and studentized bootstraps for expected shortfall and for a difference in expected
shortfall, and the percentile and wild cluster bootstraps for a proportion. In payoff units the
percentile interval covers $0.896$ for the p90 and $0.890$ for the p95 (the median was not simulated),
and $0.904$ for ES10. For a difference in ES10 the percentile interval covers $0.891$ but leaks $0.068$
on the upper side, against $0.050$ and $0.052$ on the two sides for the studentized one (coverage
$0.898$). The percentile bootstrap undercovers a proportion ($0.870$, with $0.084$ on the lower side; a
second run gave $0.888$), while the wild cluster restriction bootstrap gives $0.910$. Hence the
percentile bootstrap for quantiles, the studentized interval as primary for differences, and a wild
cluster restriction bootstrap for proportions, with the six-point weights of \citet{Webb2023} below
twelve clusters. The coverage of the percentile interval for expected shortfall in premium units is
$0.860$, with $0.114$ on the upper side, which is why those carry point estimates only. The sample
expected shortfall is negatively biased in finite samples \citep[pp.~369--370]{KimHardy2007}; here the
bias is a small fraction of the spread of the estimate, so no bias correction is applied.

The rule of three --- with $n$ observations and zero events, the one-sided $95\%$ upper bound on the rate
is $3/n$ --- is stated and derived by \citet[p.~1744]{HanleyLippmanHand1983}, who call it ``of unknown
origin''. For clustered data we apply it at the effective number of observations, combining it with the
design-effect algebra of \citet{Kish1965}, the design effect being estimated from the data. That
combination is ours and has not been validated by simulation here, so the paper reports it beside the
worst case that counts each expiry month as one observation.

\section*{S9. Proofs}

The proofs of weak duality (Proposition~1), of Proposition~2 at finitely many strikes, and of the equality
between the closed form and the linear program are in Appendix~A of the paper. The two arguments below
give the meaning of the marginal term $T_1$ and the reason a measured anomaly cannot survive a spread at
least as large as the chain's distance from no arbitrage.

\paragraph{S9.1 The marginal term $T_1$.}
Fix $\mu\in\mathcal M(c)$ with call function $C_\mu$. It is convex, it agrees with the chain at the
listed strikes, and its one-sided derivatives are $C_\mu'(k+)=-\mu((k,\infty))$ and
$C_\mu'(k-)=-\mu([k,\infty))$. Let $K_i<\underline b<K_{i+1}$ and $K_j<\bar b<K_{j+1}$. Assumption~(A)
gives $j\ge i+2$ (two listed strikes between the barriers), and guarantees that $K_{i-1}$ and $K_{j+2}$
exist ($\underline b>k_2$, $\bar b<k_{N-1}$). Our over- and underlines mark the largest and smallest admissible digital values; the source uses its
decorations to separate strict from weak digitals ((2.4)--(2.5); Lemma~A.1), so its (4.13) is printed with an
underline where we write $\overline D(\underline b)$. Following \citet[pp.~592--593]{CoxObloj2011DNT}, let
$\underline C(\underline b)$ be the larger of the two \emph{adjacent} chord extensions at
$\underline b$ --- the line through $K_{i-1},K_i$ and the line through $K_{i+1},K_{i+2}$ --- which is
(4.12), and $\underline C(\bar b)$ the analogous value (4.14). By convexity $C_\mu$ lies above both
lines, so $C_\mu(\underline b)\ge\underline C(\underline b)$ and $C_\mu(\bar b)\ge\underline C(\bar b)$:
$\underline C$ is the smallest value convexity permits. Define, as in (4.13) and (4.15),
\[
  \overline D(\underline b)=-\frac{\underline C(\underline b)-c(K_i)}{\underline b-K_i},\qquad
  \underline D(\bar b)=-\frac{c(K_{j+1})-\underline C(\bar b)}{K_{j+1}-\bar b},\qquad
  T_1=\overline D(\underline b)-\underline D(\bar b).
\]

\emph{Upper bound.} By convexity, the right derivative at $\underline b$ is at least the slope of the
chord from $K_i$ to $\underline b$, so
$C_\mu'(\underline b+)\ge(C_\mu(\underline b)-c(K_i))/(\underline b-K_i)\ge(\underline C(\underline
b)-c(K_i))/(\underline b-K_i)$, that is $\mu((\underline b,\infty))\le\overline D(\underline b)$. Likewise
the left derivative at $\bar b$ is at most the slope of the chord from $\bar b$ to $K_{j+1}$, so
$C_\mu'(\bar b-)\le(c(K_{j+1})-C_\mu(\bar b))/(K_{j+1}-\bar b)\le(c(K_{j+1})-\underline C(\bar
b))/(K_{j+1}-\bar b)$, that is $\mu([\bar b,\infty))\ge\underline D(\bar b)$. Hence
$\mu((\underline b,\bar b))=\mu((\underline b,\infty))-\mu([\bar b,\infty))\le T_1$ for every
$\mu\in\mathcal M(c)$.

\emph{Approach.} Write $\underline C(x)$ for the larger of the two adjacent chord extensions at any $x$
in $(K_i,K_{i+1})$ or $(K_j,K_{j+1})$; it is continuous and lies below the chord between the two
surrounding strikes, because the listed chord slopes are non-decreasing. For small $\varepsilon>0$ start
from the call function $\hat C$ of A.2 (the chord interpolation with its tail) and change it on two
intervals only. On $[K_i,K_{i+1}]$, join $(K_i,c(K_i))$ linearly to $(\underline b+\varepsilon,\underline
C(\underline b+\varepsilon))$ and that point linearly to $(K_{i+1},c(K_{i+1}))$. On $[K_j,K_{j+1}]$, join
$(K_j,c(K_j))$ to $(\bar b-\varepsilon,\underline C(\bar b-\varepsilon))$ and that point to
$(K_{j+1},c(K_{j+1}))$. Each new kink point lies above both adjacent chord extensions and below the
surrounding chord, so the slopes stay non-decreasing at $K_i$, at the kink and at $K_{i+1}$ (and likewise
at the upper barrier), and the function remains convex; it agrees with the chain at every listed strike,
and its first slope and tail are those of $\hat C$. It is therefore the call function of some
$\mu_\varepsilon\in\mathcal M(c)$. The two intervals are disjoint because $j\ge i+2$, which is where (A)
is used. For this $\mu_\varepsilon$, $\mu_\varepsilon((\underline b,\infty))$ is minus the slope of the
first new segment, which tends to $\overline D(\underline b)$ as $\varepsilon\downarrow0$ by continuity of
$\underline C$, and $\mu_\varepsilon([\bar b,\infty))$ is minus the slope of the last new segment, which
tends to $\underline D(\bar b)$. Hence $\mu_\varepsilon((\underline b,\bar b))\to T_1$, and
\[
  T_1=\sup_{\mu\in\mathcal M(c)}\mu\bigl((\underline b,\bar b)\bigr).
\]
The supremum is attained when the extremal configuration can be taken at $\varepsilon=0$ at both
barriers, which depends on which chord extension is the larger one there; in general it is approached,
in line with \citet[p.~592 and Lemma~A.1]{CoxObloj2011DNT}. With no path hypothesis the DNT upper bound
collapses to this term.

\paragraph{S9.2 A spread at least as large as the repair removes the anomalies.}
Let $c$ be a raw chain and $c^{*}$ a chain with $\mathcal M(c^*)\neq\emptyset$ that differs from $c$ by
at most $\eta$ in every listed option price, with the same forward and discount factor. Charge the program
a cost of $\eta$ per contract on each option leg, so that a contract bought costs its price plus $\eta$ and
a contract sold earns its price minus $\eta$; forward legs entered at a barrier cost nothing. Each long
option position then pays at least its $c^{*}$ price and each short position receives at most its
$c^{*}$ price, so every portfolio costs at least as much at $c$ with the spread as at $c^{*}$ without it.
A portfolio that dominates a payoff $\Phi\ge0$ costs at least $\sup_Q\E_Q[\Phi]\ge0$ at $c^{*}$ by
Proposition~1, so the upper bound of the program with the spread is non-negative; and the
spread-adjusted value of any dominated portfolio, the most it can be sold for, is at most
$\inf_Q\E_Q[\Phi]$ under $c^{*}$ by the mirror argument, so no lower bound built from such a portfolio
(such as the explicit subhedge that gives the lower bound in the cost experiment) can exceed the
upper bound. The cap on
positions restricts both programs and does not affect the argument. Hence on any chain whose $L^{\infty}$
repair is at most the spread charged there can be neither a negative upper bound nor an inversion. With
one tick charged, the data show exactly this: every remaining anomaly sits on a chain whose $L^{\infty}$
repair exceeds one tick. The argument says nothing about chains whose repair exceeds the spread.

\paragraph{S9.3 What the cap does.}
On the repaired chains the cap is reached by some leg of the program's reported optimum on every one
of the $38{,}919$ compared cells, and on $99.8\%$ of all $53{,}592$ repaired cells, while the closed form and the capped program agree on $96.8$--$97.0\%$ of them
across the three repairs, and the nesting holds on all. A cap reached at the reported optimum does not
prevent the closed form's own superhedge from being feasible (the optimum need not be unique), so it is
not the condition for equality; that condition is that the closed form's portfolio respects the cap
(Appendix~A.3 of the paper). On the raw chains the cap is what keeps the program finite, since the
arbitrage it exploits would otherwise make it unbounded.

\section*{S10. Numbering of the quoted sources}

The working papers of \citet{CoxObloj2011DNT} and \citet{CoxObloj2011DT} are numbered differently from
the published versions, and the DNT theorem numbers shift by one. The paper uses the published
numbering throughout; the project's internal design documents use the working numbering, hence this
crosswalk.

{\footnotesize
\setlength{\tabcolsep}{5pt}
\begin{longtable}{@{}L{5.0cm}L{6.6cm}L{3.6cm}@{}}
\toprule
Object & Published numbering (used in the paper) & Working numbering \\
\midrule
\endfirsthead
\toprule
Object & Published numbering & Working numbering \\
\midrule
\endhead
\bottomrule
\endfoot
DNT lower bound & Thm.~4.6, eq.~(4.10), p.~590 & Thm.~4.7, (31) \\
DNT barrier digitals & Thm.~4.7, eq.~(4.11), p.~591 & Thm.~4.8, (32) \\
DNT all-strikes sharp bound & Thm.~4.4, eqs.~(4.8)--(4.9), p.~588 & Thm.~4.4, (27)--(28) \\
DNT Assumption (A) & (A), p.~589 (price clause inside (A)) & (A), same \\
DNT upper bound & Thm.~4.8, eq.~(4.16), p.~593 & Thm.~4.9, (33)--(37) \\
DNT (4.12)--(4.15) & eqs.~(4.12)--(4.15), pp.~592--593 & (33)--(36) \\
DNT Lemma 3.1 & Lemma~3.1, eq.~(3.5) & Lemma~3.1 \\
DNT dynamic legs & eq.~(3.2) and the display after it; subhedge (3.3) & (13), (14), (15) \\
DNT superhedges of (4.16) & proof of Thm.~4.8, pp.~601--602 & --- \\
Path hypothesis, informal & \S6, pp.~596--597 (no numbered remark) & Remark~4.6 \\
Non-zero carry, DNT & \S6, pp.~597--598 & --- \\
Double touch, upper/lower & Prop.~2.1/2.3, Thm.~2.2/2.4 & arXiv v1: Prop.~2.3.1/2.3.3, Thm.~2.3.2/2.3.4; 2010 revision: as published \\
Double touch, zero rates & \S3.2, p.~163 & --- \\
Double touch, daily monitoring & \S3.3, p.~167 & --- \\
BHR barrier-option paper & Lemma~2.4, eq.~(2.2), Cor.~2.6 (pp.~290--292); right-continuity hypothesis p.~289; \S6 pp.~305--308 & Lemma~2.3, (2), Cor.~2.5, p.~5 \\
\end{longtable}}

The one-touch upper bound of \citet{BrownHobsonRogers2001} (Lemma~2.4, Cor.~2.6) needs only the
right-continuity they assume on p.~289; they add continuity, and say so, for other results such as the
lower bound (2.5). The wording about a \emph{futures} price on the same page belongs to the zero-interest,
moving-barrier exception, not to the hypothesis. The finite-strike case of the double-touch construction
is treated informally by its authors, which is why the paper computes the double-touch sharp values only
for explicitly constructed marginals with a positive density and labels them ``sharp given $\mu$''.

\section*{S11. The design of each experiment}

The ten pre-registered experiments E1--E10 each have a design document frozen before their runs
(\path{docs/prereg/}). The post hoc analyses E11--E14 have specifications frozen before the runs that
produced the reported values, but written after earlier results had been seen; their versions and
history are in S1.3 and \path{docs/prereg/H_HISTORY.md}. This section summarizes each design so that a
reading can be checked against the design that produced it.

\begin{itemize}\setlength{\itemsep}{2pt}
\item \textbf{E1, the Black--Scholes benchmark.} Same touched paths and same synthetic-forward execution
for both arms; the Black--Scholes arm uses the pricing day's at-the-money implied volatility and the
carried drift in its hit probability, rebalances at every close and closes at the touch. Two pricing
conventions: its own model price, and the model-free premium. Statistic: the difference in ES10, payoff
units; $\delta=0.02$; studentized interval primary, percentile a sensitivity, disagreement read as
inconclusive. Confirmatory sample: the nine chains not inspected before the run. Episodes already
through at the pricing day are excluded.
\item \textbf{E2, intervals.} Cluster unit: calendar expiry month, $136$ of them. Percentile bootstrap for
quantiles, studentized for differences, wild cluster restriction bootstrap for shares, $B=2{,}000$, raised
to $10{,}000$ where an endpoint lies within three Monte Carlo standard errors of a decision boundary.
Sensitivity: touch month, three-month blocks, unit.
\item \textbf{E3, the discretization benchmark.} Geometric Brownian motion and a Merton jump diffusion
(intensity one, mean jump $-0.05$, jump volatility $0.08$, diffusion part recalibrated so that the
model's at-the-money implied volatility matches the market's); the same barrier grid and continuously monitored, daily executed rule; $500$ replications with
common random numbers. Statistics: the timing tail and the tail with basis, at the forward and at the
spot. Verdict: a realized value inside the Monte Carlo $[2.5,97.5]\%$ range is compatible with pure
discretization.
\item \textbf{E4, the dynamic-leg audit.} Both dynamic families are exercised. Gates: the static legs
reproduce the archive; the closure inequality $\text{shortfall}\le\max(0,\text{gap}+\text{carry})$ holds
on every auditable triggered cell.
\item \textbf{E5, the dropped touches.} The $1{,}781$ touches without an admissible call/put pair are
filled at the exact forward where the touch day is the expiry day, and the panel is re-read. Five-state
reading of the share of filled episodes above the kept p90, against $0.10$.
\item \textbf{E6, execution timing.} Five variants of the moment at which the forward leg is executed,
with the identity between them and the baseline checked; $\delta=0.05$ in payoff units, $0.02$ alongside.
\item \textbf{E7, costs.} Symmetric $h$ ticks per leg on the one-touch tail and on the linear program,
where the frozen question is whether one tick removes the negative upper bounds; that reading was
downgraded to descriptive.
\item \textbf{E8, the panel arm.} The sharp-value readings were first computed on each chain's earliest
clean units; the panel arm repeats them on the whole panel, and the difference between the two arms is a
verdict, gated by a re-centered pseudo-split on which an injected difference of $0.05$ must be recovered
and a zero injection must not be detected.
\item \textbf{E9, repair and nesting.} Three minimal repairs of the settlement chain; the nesting of the
two finite-strike routes on the repaired chains is a gate, and the association between the raw
violation and the repair size is the confirmatory verdict, with the seen region removed.
\item \textbf{E10, period and volatility.} Period split between 2019-12-31 and 2020-01-01, with clusters shared across the split
handled by a joint resampling; within-cell realized-volatility quartiles with the slope weighted by
episode counts. The volatility estimator was replaced after the frozen one was seen to be poorly scaled.
\item \textbf{E11, the spot envelope (\Post).} Specification \path{P2E11_prereg_frozen_v2.md}. The bound
and the hedge are repriced at the worst-case constant barrier $\beta_{\pm}=b\max/\min(1,1/x_0)$ ($\beta_-$
on an upper barrier, $\beta_+$ on a lower barrier, the choices that keep the bound an upper bound); the
trigger is the first day the spot crosses that barrier, and the payoff remains the spot event. Domain,
execution convention and ratio units are those of E1; the baseline is recomputed on the same episodes.
Gates: with the envelope switched off, the script reproduces the archived baseline on $97{,}155$ rows to
$8.9\times10^{-16}$, and the envelope premiums on $178{,}637$ rows to $4.4\times10^{-16}$.
\item \textbf{E12, realized-volatility nulls (\Post).} Specification \path{P2E12_prereg_frozen_v3.md}
(earlier versions v1, v2; S1.3). The M1 arm of E3 with its diffusion volatility replaced by W2, the
realized volatility of the sixty trading days before the pricing day (primary), or W1, that of the unit's
own window (diagnostic, look-ahead); split-adjusted closes; daily volatility annualized by the unit's
simulation step; drift $\nu=c-\sigma^2/2$; the grid, execution rule, pooling and common random numbers of
M1; $500$ replicate panels. Population: that of the pre-registered null (primary); the cells on which W1
is defined (sensitivity). Reported beside it: three other annualization conventions and the
implied-volatility nulls of E3 on both populations. No confirmatory reading changes.
\item \textbf{E13, the smile-consistent classical benchmark (\Post).} Specification
\path{P2E13_prereg_frozen_v2.md}. Same paths, execution and rebalancing as the E1 classical arm, with
the diffusion volatility taken from the listed option nearest each barrier and the same carried drift;
both pricing conventions; domain and confirmatory sample those of E1; percentile and studentized
intervals. The arm reads one volatility per barrier rather than a local-volatility or vanna--volga delta.
\item \textbf{E14, provenance (\Post).} Specification \path{P2E14_prereg_frozen_v2.md}. Recomputes from
existing result files the screen counts by chain, the 510050 premise rate by period, the unit-level carry,
the cells where the envelope triggers without the spot event, and the dispersion of the carry.
\item \textbf{MS2, size-dependent impact (\Desc).} Specification \path{docs/prereg/MS2_prereg_frozen.md};
summarized in S12.1, registration in S1.5.
\item \textbf{EXP17, one-touch arm (\Desc).} Specification \path{docs/prereg/EXP17_prereg_frozen.md},
\S1.2 and \S3 (row K-OT), with the implementation record in \path{docs/EXP17.md} \S13; summarized in
S12.2, registration in S1.5.
\end{itemize}

\section*{S12. Two experiments added after the confirmatory program}

Both experiments were designed after the paper's confirmatory program, each with its own frozen
design (S1.5), and both are descriptive under the paper's tags. S12.1 adds what the paper's cost model
lacks, an impact that grows with the size traded. S12.2 asks how far the one-touch upper bound falls
when the option prices are joined by a belief about volatility; its recorded answer is corrected there.

\paragraph{S12.1 Size-dependent impact on the forward leg (MS2, \Desc).}
\emph{Question.} The paper charges fixed costs per leg (S5.23), and none of them grows with the size
traded. The forward leg is a single trade at the touch, and executing a large one at once moves the
price; spreading it over several days moves the price less but leaves the position open while the
price moves. We ask how large this trade-off is on the paper's episodes.

\emph{Sample.} The touched ETF episodes of E1's main arm that are not through at inception, with the
touch day between 2024-01-01 and 2026-06-30 and the execution window and expiry no later than
2026-06-30: $23{,}678$ episodes on the nine ETF chains, in $30$ touch-month clusters ($11{,}759$ upper
and $11{,}919$ lower barriers). The $23{,}732$ episodes with the touch day up to 2023-12-31 and the
execution window ending by 2023-12-29 form the development sample, on which every tuning choice was
made; $680$ episodes belong to neither.

\emph{Hedge and fills.} The paper's forward leg is a synthetic forward in options. Here it is
executed in the ETF, and each fill is converted to a forward price with the day's ratio of the
synthetic forward to the close; where the synthetic forward is missing, the last available ratio is
carried ($2{,}379$ episodes). A fill at the close times this ratio is the settlement-implied forward,
so with no impact the whole leg at the touch-day close is the paper's own execution, not the spot-close
variant of S5.23; the code reproduces the paper's hedge value bit for bit on all $23{,}732$ development
episodes. The first day
fills at the touch-day close, because that day's volume-weighted average price includes trades made
before the touch; later days fill at the day's volume-weighted average price. An upper-barrier hedge
sells the ETF short, which needs a borrow that is not always available in China, so a lower-barrier-only
reading is reported.

\emph{Impact.} The leg is $q=s\,\overline V$ shares, where $\overline V$ is the twenty-day average
volume before the touch; verdicts are at $s=0.1\%$ and $1\%$, with $0.3\%$ and $10\%$ descriptive. The
square-root law of impact (peak impact $Y\sigma_D$ times the order's share of daily volume to a power of one half; $0.5$--$0.7$ in their futures data) is observed in the data of \citet[eq.~(1.1) and \S3.2]{HeyNeumanTuschmann2025} up to
about $1\%$ of daily volume, which sets the verdict range. The propagator
$G_{i,j}=\kappa e^{-\rho(i-j)}$ ($j\le i$) has a half-life of one trading day, and $\kappa$ is set so
that executing $q$ at once moves the price by $Y\sigma_DP\sqrt{s}$, with $Y=1$, $\sigma_D$ the
twenty-day daily volatility and $P$ the previous close. Outcomes are evaluated under this linear model
and under a concave one (the square root of each day's trade, with the same decay). A verdict needs the
same reading under both, because a linear model calibrated at $q$ favors splitting.

\emph{Strategies.}
\begin{itemize}\setlength{\itemsep}{0pt}
\item IMM executes everything at the touch-day close.
\item TWAP$_K$ splits the leg equally over $K\in\{2,3,5\}$ days, truncated at expiry.
\item OPT minimizes the discrete propagator cost $u^\top Gu$ of \citet[eqs.~(2.3)--(2.4)]{NeumanStockingerZhang2023}
plus an inventory penalty $A\sigma_D^2P^2\sum_iX_i^2$ in the manner of \citet{AlmgrenChriss2001}, over
$u\ge0$ with $\sum_iu_i=q$ and at most five days. Without the penalty and the sign constraint its
solution is the closed form of their Remark~2.2, against which the solver was checked.
\item OPT-S adds a deterministic price drift in the hedger's favor after a touch, estimated on the
development sample: the signal term of their (2.3). With a signal, round trips become possible
\citep[Remark~2.1 of arXiv v2]{AbiJaberNeuman2025}, which is why trades are kept one-signed.
\end{itemize}
The penalty $A$ ($10^{-5}$ at $0.1\%$, $10^{-6}$ at $1\%$) and the equal-split horizon (TWAP$^\dagger$
$=$ TWAP$_2$) were chosen on the development sample. A related execution problem tied to a barrier,
\citet{NeumanSchied2016}, trades only while a reflected price sits at the barrier; here the barrier
triggers a single hedge trade.

\emph{Statistic and inference.} The statistic is the difference in ES10 of the shortfall between two
strategies, in payoff units, read with the paper's rules: studentized touch-month cluster bootstrap
with the percentile interval as a check, the five-state reading, and the downgrade rule. The threshold
is $\delta=0.02$, the paper's primary one; the paper used $0.05$ for execution variants, and the
readings at $0.05$ are in the result file.

\begin{center}
\scriptsize
\setlength{\tabcolsep}{3pt}
\begin{tabular}{@{}lL{3.0cm}ccL{2.9cm}@{}}
\toprule
verdict & comparison (size) & linear & concave & reading \\
\midrule
J-MS2-1 & IMM $-$ OPT ($0.1\%$) & $+0.0087$ $[0.0027,0.0181]$ & $+0.0081$ $[0.0020,0.0176]$ & equivalent and nonzero \\
J-MS2-2 & IMM $-$ OPT ($1\%$) & $+0.0153$ $[0.0042,0.0300]$ & $+0.0118$ $[0.0008,0.0265]$ & depends on the impact model (nonzero, not beyond $\delta$ / inconclusive) \\
J-MS2-3 & TWAP$^\dagger$ $-$ OPT ($1\%$) & $+0.0046$ $[-0.0019,0.0112]$ & $+0.0069$ $[0.0002,0.0137]$ & equivalent \\
J-MS2-4 & OPT $-$ OPT-S ($1\%$) & $-0.0370$ $[-0.0567,-0.0200]$ & $-0.0380$ $[-0.0577,-0.0211]$ & beyond $-\delta$: OPT better \\
\bottomrule
\end{tabular}
\end{center}

\noindent Points and studentized $90\%$ intervals are differences in ES10 in payoff units; a positive
value favors the second strategy. All four readings are \Desc: the three largest touch-month clusters
carry $0.59$--$0.69$ of the score; the score-based effective count is $4.5$--$7.1$ of $30$ clusters,
the Kish count $21.2$. A Holm correction
over the four verdicts rejects J-MS2-4 and J-MS2-1 under the linear model and J-MS2-4 alone under the
concave one.

\begin{center}
\scriptsize
\setlength{\tabcolsep}{4pt}
\begin{tabular}{@{}lcccccc@{}}
\toprule
& \multicolumn{4}{c}{linear} & \multicolumn{2}{c}{concave} \\
\cmidrule(lr){2-5}\cmidrule(l){6-7}
strategy & $0.1\%$ & $0.3\%$ & $1\%$ & $10\%$ & $1\%$ & $10\%$ \\
\midrule
IMM & 0.240 & 0.245 & 0.256 & 0.309 & 0.256 & 0.309 \\
TWAP$_2$ & 0.236 & 0.239 & 0.245 & 0.276 & 0.251 & 0.296 \\
TWAP$_5$ & 0.281 & 0.282 & 0.286 & 0.302 & 0.293 & 0.327 \\
OPT & 0.232 & 0.236 & 0.241 & 0.270 & 0.244 & 0.287 \\
OPT-S & 0.273 & 0.321 & 0.278 & 0.293 & 0.282 & 0.312 \\
\bottomrule
\end{tabular}
\end{center}

\noindent ES10 of the shortfall in payoff units by strategy and size; $10\%$ lies beyond the range in which
\citet{HeyNeumanTuschmann2025} observe the square-root law.

\emph{Readings.}
\begin{enumerate}\setlength{\itemsep}{1pt}
\item \emph{Size costs little up to $1\%$.} Raising the leg from $0.1\%$ to $1\%$ of average volume
raises the ES10 of immediate execution from $0.240$ to $0.256$. An optimized split lowers it by
$0.008$--$0.015$. The point estimates are below $\delta$, but at $1\%$ both intervals reach above it,
and whether that gain is distinguishable from zero depends on the impact model. At $10\%$, beyond the range observed by
\citet{HeyNeumanTuschmann2025}, immediate execution costs $0.309$ against $0.270$ (linear) and $0.287$
(concave) for OPT. That gap is beyond $+\delta$ under the linear model and inconclusive under the
concave one.
\item \emph{Part of the gain at $0.1\%$ is timing (an interpretation).} At $0.1\%$ the impact of
executing at once is $Y\sigma_D\sqrt{0.001}\approx0.03\,\sigma_D$ of the price. On the development
sample the price moved back in the hedger's favor by $0.17$--$0.27\%$ of its level by the third and
fourth day after a touch, the drift OPT-S uses. That mean retracement exceeds the impact unless the
daily volatility is above about $5\%$. The gain also grows with the impact scale ($+0.006$, $+0.009$,
$+0.012$ at $Y=\tfrac12,1,2$), so impact contributes as well; the data do not apportion the tail gain
between the two.
\item \emph{Waiting costs more than impact.} An equal split over five days is worse than immediate
execution at every size up to $1\%$ ($0.281$ against $0.240$ at $0.1\%$), consistent with the price risk an open position carries, which E6 measures: delaying the whole leg to the next day's settlement raises
ES10 by $0.075$ (S5.23). The OPT-S variant is worse than OPT by $0.037$--$0.038$ at $1\%$ (beyond
$-\delta$) and by $0.085$ at $0.3\%$: chasing the average retracement pushes trades to the third and
fourth days, which adds tail risk.
\item \emph{The touch-day fill decides the sign.} Filling the touch day at the barrier (idealized;
the open where the price gaps through) makes immediate execution the better strategy: J-MS2-1 becomes
$-0.011$ to $-0.012$ and J-MS2-2 $-0.027$ to $-0.031$. Filling at the touch-day volume-weighted average
price, which is not executable, gives $+0.025$ and $+0.032$ to $+0.036$. Within the frozen fill, the
other parameters ($Y\in\{0.5,2\}$, half-life $\frac12$ or $2$ days, $K\in\{3,10\}$, a penalty chosen
per ETF) keep J-MS2-1 and J-MS2-2 between $+0.006$ and $+0.025$, and none of those readings is beyond
$+\delta$. On lower-barrier episodes only, where no short sale is needed, J-MS2-1 is equivalent
($+0.004$) and J-MS2-2 inconclusive.
\item \emph{Index chains.} With the leg executed in front-month index futures ($20{,}404$ episodes, each
fill converted with the ratio of the synthetic forward to the futures close), OPT gains nothing over immediate
execution: $-0.003$ $[-0.012,0.016]$ at $0.1\%$ (equivalent) and $-0.005$ $[-0.017,0.019]$ (linear) and
$-0.009$ $[-0.021,0.014]$ (concave) at $1\%$.
\item \emph{Crowding.} The pre-registered book arm merges all episodes of the same ETF, touch day and
side into one order of the same total size. Under the frozen definition this changes only the
truncation of the execution window ($3{,}111$ groups, mean $7.6$ and at most $152$ episodes), and it
moves no ES10 by more than $0.002$. Weighting each touch day equally raises every ES10 (IMM $0.289$ at
$0.1\%$). Up to $1\%$, OPT and IMM then stay within $0.006$ of each other (OPT lower at $0.1\%$ and
$1\%$, IMM at $0.3\%$), and the two-day split falls behind both.
\end{enumerate}

\emph{What it does not cover.} The option legs' own impact is ignored, although at $1\%$ the median
static leg is $1.47$ times the strike's daily volume (\path{docs/MS2.md} \S5). The impact parameters
are borrowed from the literature rather than estimated on these ETFs. Prices are daily, so the
intraday path of execution is not seen. The sizes are hypothetical. Read with S5.23, the experiment
says that at sizes where the impact law is observed, the tail of the one-touch hedge depends more on
when the leg is executed than on how much it moves the price.

\paragraph{S12.2 A volatility band on the one-touch bound (EXP17, one-touch arm, \Desc; correction \Post).}
\emph{Question.} Proposition~2 of the paper bounds the one-touch price using the call prices alone.
How much lower is the upper bound if one also believes that the volatility stays within a band
estimated from history?

\emph{Model.} The uncertain-volatility model \citep{AvellanedaLevyParas1995} with the listed options
as constraints is the Lagrangian model of \citet{AvellanedaParas1996}. We adapt \citet[Example~2.5]{PfeifferTanZhou2021}, whose numbering we cite from arXiv v2, where one
option may be bought or sold and another only bought. In our version the forward-normalized price
satisfies $dX=\sigma_tX\,dW$ with $\sigma_t\in[\underline\sigma,\overline\sigma]$, and each listed
option at the expiry $T$ is constrained to its half-tick settlement box (two inequality constraints per
option). The bound is the supremum (and infimum) of the one-touch price over this set. It is computed
through the Lagrangian dual, whose value equals the constrained one under Robinson's condition
\citep[Thm.~3.5, Prop.~3.15]{PfeifferTanZhou2021}. For each multiplier the inner control problem is
solved by an implicit monotone finite-difference scheme with policy iteration, on a grid of step $0.005$ in $\ln x\in[-2.5,2.5]$ (see below for $b=1.10$) and with time step $h$; the multipliers are optimized by a proximal
bundle method.

\emph{Cells and band.} There are $1{,}246$ cells on all twelve chains, with pricing days from
2016-03-28 to 2026-09-16. The pricing day of a cell is the first trading day, in each Wednesday-to-Tuesday
week, on which the experiment has a two-expiry cell (it is a Wednesday in $696$ cells; the frozen text
says Wednesday, moved to the next trading day over holidays). The expiry is the nearest one at least
fourteen calendar days away whose chain passes the screen (median $35$ days), and the barriers are
$b\in\{1.05,1.10\}$ times the forward. The band runs from the $1$st to the $99$th percentile of
five-day realized volatility over the $500$ trading days before the pricing day (at least $120$); its
median is $[0.062,0.530]$. The comparator is the model-free upper bound of Proposition~2 at the box
midpoints. It equals the paper's archived bound on all $1{,}226$ cells where both exist (largest
difference $3.1\times10^{-15}$); the other $20$ cells expire after the paper's panel ends. Every cell
is solved at $h=1/252$ (daily) and $h=1/2016$; a $10\%$ subsample ($135$ cells) also at $1/504$ and
$1/1008$.

\emph{What the theory covers.} The duality theorem applies to this problem. The convergence of the
discrete problem as $h\to0$ \citep[Thm.~3.11]{PfeifferTanZhou2021} requires a continuous payoff
(their Assumption~3.3) and does not cover the one-touch. The discrete problem also checks the barrier
only at the time steps, so its one-touch price lies below the continuously monitored one by an amount
of order $\sqrt h$ \citep{BroadieGlassermanKou1997}.

\emph{Where the barrier sits on the grid (\Post).} The solver absorbs at the first grid point at or
above $\ln b$. For $b=1.05$ that point is $0.050$, $0.0012$ above $\ln b$; for $b=1.10$ it is $0.100$,
$0.0047$ above $\ln b=0.0953$. In an unconstrained Black--Scholes check ($\sigma=0.2$, one month), the
grid for $b=1.05$ gives prices within $1.6\%$ (daily) and $0.4\%$ ($h=1/2016$) of the
Broadie--Glasserman--Kou corrected price at $b$. The grid for $b=1.10$ gives prices $10\%$ and $12\%$
below the corrected price at $b$ ($0.064$ against $0.072$ daily; $0.075$ against $0.086$), so its
barrier sits too high. We therefore re-solved the $135$ subsample cells at $b=1.10$ on a grid whose
step ($0.00508$) puts a grid point $0.0012$ above $\ln b$, as for $b=1.05$, keeping $x=1$ on the grid.
Nothing else changed. On that grid the Black--Scholes check is within $2.4\%$ (daily) and $0.2\%$
($h=1/2016$) of the corrected price at $b$. The design's check was run at $b=1.05$ only and could not
show the offset at $b=1.10$. The readings recorded in \path{docs/EXP17.md} \S13 for $b=1.10$ come
from the misplaced grid.

\begin{center}
\scriptsize
\setlength{\tabcolsep}{4pt}
\begin{tabular}{@{}L{8.6cm}cc@{}}
\toprule
reading (medians over cells) & $b=1.05$ & $b=1.10$ \\
\midrule
model-free upper bound (Proposition~2) & 0.453 & 0.139 \\
band upper bound, daily step (full sample; $b=1.10$ on the misplaced grid) & 0.432 & 0.119 \\
band width (upper $-$ lower), daily step (same) & 0.281 & 0.089 \\
\midrule
\multicolumn{3}{@{}l@{}}{\emph{narrowing of the upper bound, full sample ($1{,}246$ cells)}} \\
daily / $h=1/2016$, as recorded & $5.0$ / $3.1\%$ & $13.3$ / $11.2\%$ (misplaced grid) \\
\midrule
\multicolumn{3}{@{}l@{}}{\emph{narrowing of the upper bound, subsample ($135$ cells); $b=1.10$ on the corrected grid (\Post)}} \\
daily / $h=1/2016$ & $4.8$ / $3.0\%$ & $4.9$ / $2.7\%$ \\
\quad the same cells at $b=1.10$ on the misplaced grid & & $12.7$ / $10.6\%$ \\
extrapolated to $h=0$, assumed order $\tfrac12$ / $\tfrac34$ / $1$ in $h$ (\Post) & $1.8$ / $2.4$ / $2.7\%$ & $1.5$ / $2.1$ / $2.5\%$ \\
\quad cells whose extrapolated bound exceeds the model-free bound (order $\tfrac12$ / $1$) & $1$ / $1$ & $8$ / $5$ \\
change from $h=1/2016$ to daily, as a share of the band width (subsample) & $5.6\%$ & $3.9\%$ \\
\bottomrule
\end{tabular}
\end{center}

\noindent The narrowing is $1-\overline V^{\rm band}/\overline V^{\rm MF}$, where
$\overline V^{\rm MF}$ is the model-free upper bound of Proposition~2 at $b$. All values are prices
of a unit one-touch payoff. The frozen design's width narrowing (K2) is adapted here to the upper bound,
because Proposition~2 supplies no lower bound to compare with.

\emph{Readings.}
\begin{enumerate}\setlength{\itemsep}{1pt}
\item \emph{Feasibility.} At the daily step, the band is compatible with the listed prices
(Robinson's condition with a margin above $0.01$ tick) on $1{,}240$ of the $1{,}246$ cells. The six
failures are on the two STAR~50 ETF chains (588000, 588080). Three of them miss by about half a tick,
which is the order of the daily step's pricing error, so discretization cannot be excluded as their
cause.
\item \emph{The band lowers the bound by about two percent.} With the barrier placed consistently on the
solver's grid and extrapolated to continuous monitoring on the subsample, the band lowers the one-touch
upper bound by $1.5$--$2.7\%$, depending on the assumed order; this is the reading the paper reports. Two
earlier readings of the same quantity are superseded, and both corrections are \Post. The recorded $13.3\%$
at $b=1.10$ came mostly from the grid placement of the barrier: the same cells give $12.7\%$ on the
misplaced grid and $4.9\%$ on the corrected one. With the barrier placed consistently, the median
narrowing is about $5\%$ at the daily step and $3\%$ at $h=1/2016$, at both barriers, but both check the
barrier only at the solver's time steps; about half of the daily-step reading is therefore what daily
monitoring misses. The recorded readings are kept as computed, with the implementation record in
\path{docs/EXP17.md} \S15. The extrapolation assumes an order the data do not identify (next item),
and on $1$--$8$ of the $135$ cells the extrapolated bound exceeds the model-free one, which an exact
solution cannot do. The figure is therefore approximate; it is small either way.
\item \emph{Convergence rate.} The fitted slopes of $\log|V_h-V_{1/2016}|$ on $\log h$ (full sample,
original grids) have medians $1.23$ and $1.27$. An error proportional to $h^{\rho}$, measured against
$h=1/2016$, gives slopes of $1.07$ for $\rho=\tfrac12$ and $1.40$ for $\rho=1$ on this grid, so the
slopes do not identify the order, and we claim no rate. On the full sample the daily-step change at
$b=1.05$ is $5.7\%$ of the band width, above the $5\%$ line the design set for its main payoff.
\item \emph{Solver failures (\Post).} On $10$ of the $2{,}492$ full-sample rows ($7$ at $b=1.05$, $3$
at $1.10$) the computed daily-step band bound exceeds the comparator. On one row the excess is within
what the half-tick boxes allow, since the comparator uses box midpoints. The other nine exceed even the
model-free bound at the upper ends of the boxes, by up to $0.59$. That excess is far beyond the
scheme's discretization error, so these are numerical failures, although the solver flagged all ten as
converged. A smaller failure of the same kind on other rows would not be detected and would bias the
narrowing downwards. Removing the ten rows and the six infeasible cells moves the recorded daily
medians by less than $0.0002$.
\item \emph{The belief is often wrong.} On the experiment's two-expiry cells, realized five-day
volatility leaves this band before the second expiry in $657$ of $1{,}187$ cells ($55.3\%$;
\path{docs/EXP17.md} \S14). That horizon is longer than the one-touch's (median $35$ days), so the
rate overstates the violations over a one-touch horizon.
\end{enumerate}

\emph{Reading.} For the one-touch, a historically calibrated volatility band lowers the model-free
upper bound by about two percent once the barrier is placed consistently and discrete monitoring is
allowed for. The band is also violated out of sample in about half of the experiment's cells. On the
same experiment's main payoff, a forward-start straddle, the same band narrowed the model-free width
by a median $21.3\%$, passing its pre-registered $20\%$ threshold (\path{docs/EXP17.md} \S14). That
payoff has no barrier, so the grid placement does not arise there.

\bibliography{p2_refs}